\documentclass[prb,aps,reprint,twocolumn,showpacs,amsmath,amsfonts,superscriptaddress]{revtex4-2}
\usepackage{graphicx,color,bm}

\usepackage{amsmath,amssymb}
\usepackage{stmaryrd,dsfont,txfonts}
\usepackage[sort&compress]{natbib}
\usepackage{subfigure}
\usepackage{colordvi}
\usepackage{epstopdf}
\usepackage{float}
\usepackage{dcolumn}
\usepackage{ifpdf}
\usepackage{physics}
\usepackage{bbold}
\usepackage{hyperref}
\usepackage{ulem}
\usepackage{booktabs}
\usepackage{booktabs}  
\usepackage{threeparttable}

\hypersetup{
	colorlinks,
	citecolor=blue,%
	filecolor=blue,%
	linkcolor=blue,%
	urlcolor=blue
}
\usepackage{bm} 
\AtBeginDocument{%
}

\renewcommand{\arraystretch}{1.5} 

\newcommand{\wqx}[1]{{\color{black}#1}}
\begin{document}

\title{Simultaneous magnetic brightening and coupled magneto-valley dynamics of dark excitons and trions in monolayer WSe$_2$: A unified theory}
\author{Qingxuan Wang}
\thanks{These authors contributed equally to this work.}
\affiliation{Jinan Preschool Education College,  Jinan 250307, Shandong, China}
\author{Wen Liu}
\thanks{These authors contributed equally to this work.}
\affiliation{Department of Physics, Qufu Normal University,  Qufu 273165, Shandong, China}
\affiliation{Department of Physics, Jining University,  Qufu 273155, Shandong, China}

\author{Xue Li}
\affiliation{Jinan Preschool Education College,  Jinan 250307, Shandong, China}

\author{Fanyao Qu}
\affiliation{Instituto de F\'{\i}sica, Universidade de Bras\'{\i}lia, Bras\'{\i}lia-DF 70919-970, Brazil}
\author{Jiyong Fu}
\thanks{yongjf@qfnu.edu.cn}
\affiliation{Department of Physics, Qufu Normal University,  Qufu 273165, Shandong, China}
\affiliation{Instituto de F\'{\i}sica, Universidade de Bras\'{\i}lia, Bras\'{\i}lia-DF 70919-970, Brazil}
\begin{abstract} 
Nearly a decade after the first experimental observation of the magnetic brightening of neutral and charged dark excitonic states in monolayer WSe$_2$ under an in-plane (IP) magnetic field [Zhang \textit{et al.}, Nat. Nanotechnol. \textbf{12}, 883 (2017)], a unified theoretical description of their coupled magneto-valley dynamics across different magnetic-field geometries is still lacking. Here we develop a comprehensive theoretical framework for excitons and trions in monolayer WSe$_2$, incorporating both bright and dark species, together with intra- and intervalley relaxation pathways among the relevant multiexcitonic configurations. Our model further includes the three essential magnetic effects: (i) valley Zeeman shifts induced by the out-of-plane (OP) magnetic field in the Faraday geometry, (ii) bright-dark mixing induced by the IP magnetic field in the Voigt geometry, and (iii) their combined action in the general tilted magnetic field with finite OP and IP components.
In the Faraday geometry, only emission of bright state is allowed, and the valley polarization of excitons exhibits dependence of the magnetic field qualitatively distinct from that of trions. In the Voigt geometry, the IP field not only mixes bright and dark excitons, but also hybridizes dark trions with bright triplet trions, thereby enabling the simultaneous brightening of neutral dark excitons and dark trions, whereas mixing with bright singlet trions remains forbidden. The calculated photoluminescence intensities of the brightened dark exciton and dark trion reproduce the experimentally observed trends. We further show that the photoluminescence and valley polarization of bright states are comparatively insensitive to IP magnetic field, whereas the corresponding magneto-valley response of brightened dark states depends strongly on IP component, providing a route toward selective control of excitonic complexes.
Under tilted magnetic fields, the emissions of both bright and dark states become strongly dependent on the helicity of the excitation laser, while excitons and trions display strikingly different valley polarization responses. In addition, opposite circularly polarized excitations lead to clear splittings of both emission of bright and dark state peaks. For excitons, the dark-state splitting is much larger than that of the bright state; for trions, however, the trend is reversed because of the singlet-triplet fine structure. 
Our results establish a unified theoretical picture of the simultaneous magnetic brightening and coupled magneto-valley dynamics of neutral and charged dark excitonic states in monolayer WSe$_2$, providing a practical framework for engineering long-lived hybrid excitonic states for valleytronic and spintronic applications.
\end{abstract}
\maketitle
\section{Introduction}
\label{intro}
Following the discovery of graphene, atomically thin transition metal dichalcogenides (TMDs) like MoSe$_2$, MoS$_2$, WS$_2$ and  WSe$_2$ have drawn intense attention~\cite{Jones.2013,2015.Srivastava,Aivazian.2015,2013.Tonndorf,2023.Cong}. In contrast to their bulk counterparts, monolayer TMDs feature a direct band gap at the two inequivalent $K$ and $K'$ valleys of the Brillouin zone~\cite{Wu.2015,Mak.2014,Qu.2017,2010.Mak,2013.Zhao,2010.Splendiani,2012.Cheiwchanchamnangij,2012.Ramasubramaniam}. Benefiting from the reduced dielectric screening in two dimensions and large electron (and hole) effective masses, TMDs embrace exceptionally strong Coulomb interactions, and thus host tightly bound excitons (electron-hole pairs) with the binding energy up to hundreds of millielectronvolt~\cite{Chernikov.2014,Ye.2014,He.2014,Ugeda.2014}.
Further, in the presence of residual charges, neutral exciton may capture an extra charge forming a three-particle complex called trion (charged exciton) with the binding energy of tens of millielectronvolt~\cite{Robert.2016,Plechinger.2016,Godde.2016,Gao.2016,He.2014}.
Neutral and charged excitons in general dominate the optical properties of monolayer TMDs, especially at low temperatures.
\begin{figure*}[btp]
\includegraphics[width=16.0cm]{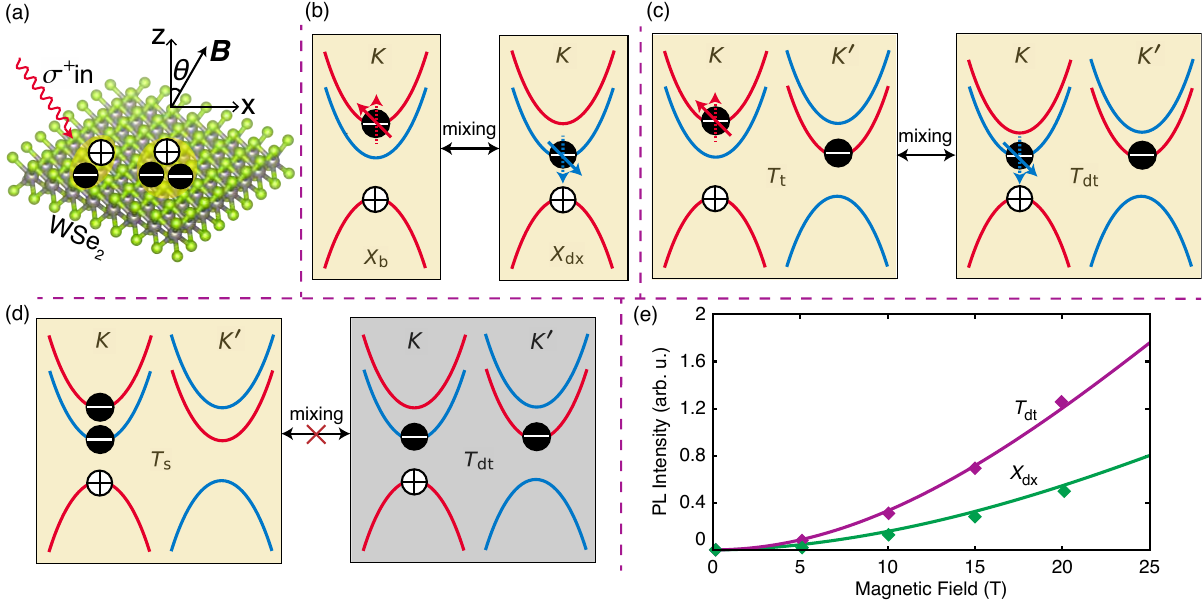}
\caption{(Color online) (a) Schematic of monolayer WSe$_2$ hosting excitons and trions subjected to the tilted magnetic field $B$,  with the tilt angle $\theta$ determining the magnitudes of $B_{\bot}$ (OP) and $B_{\parallel}$ (IP) components.
(b) The tilted spin state (solid arrows) of conduction bands induced by the  IP component of magnetic field, indicating mixing of spin-up and spin-down states, i.e., mixing of bright (left panel, $X_{\rm b}$) and dark (right panel, $X_{\rm dx}$)  excitons,  as compared to that (dotted arrows) when $B_{\parallel}=0$.  The red and blue bands denote spin up and spin down states, respectively. The background with yellow color (right panel) means the brightening of dark exciton.
(c) An analogue to (b)  but for mixing between bright (left panel, triplet $T_{\rm t}$) and dark (right panel, $T_{\rm dt}$ ) trions,  with $T_{\rm dt}$ being brightened. 
(d) An analogue to (c) while with the mixing between bright (left panel, singlet $T_{\rm s}$) and dark (right panel, $T_{\rm dt}$) trions being prohibited. The corresponding background of $T_{\rm dt}$ with grey color indicates that it is optically forbidden.
 (e) PL intensity of brightened dark $X_{\rm dx}$ and $T_{\rm dt}$ versus $B_\parallel$, under $\sigma^+$ circularly polarized light at $T=30$ K.
The markers refer to experimental data of Ref.~\cite{Zhang.2017} and the curves are obtained from our simulation.}
\label{fig1}
\end{figure*}

The lattice inversion asymmetry and spin-orbit interaction in TMDs \wqx{lead} to  \textit{spin-valley} \textit{locked} band structure, endowing excitons and trions with rich spin-valley configurations, of not only bright states but also optically inaccessible dark ones~\cite{Xiao.2012,2013.Liu,2014.Kormanyos}. 
Bright $X_{\rm b}$ and dark $X_{\rm dx}$ excitons are distinguished primarily by the spin-orbit splitting of the conduction band, with the lowest-lying excitonic states being optically dark in W-based monolayer TMDs [Fig.~\ref{fig1}(b) right panel] but optically bright in Mo-based ones.  Due to the presence of extra charges, trions possess spin and valley configurations more than excitons.
The trion emission depends on the configuration of its constituent excitons; that is, when the excess electron is bound to the bright (dark) exciton, the negative trion is bright (dark). 
More specifically, a dark trion $T_{\rm dt}$ is composed of a dark exciton $ X_{\rm dx}$ in one valley and an extra electron in the other valley shown in Fig.~\ref{fig1}(c) right panel, while for a bright trion the extra electron may reside in the opposite valley or in  the same valley as compared with the photoexcited electron-hole pair, referring to the intervalley triplet $T_{\rm t}$ and intravalley singlet states $T_{\rm s}$ [Fig.~\ref{fig1}(c) left panel and Fig.\ref{fig1}(d) left panel], respectively.
\wqx{In monolayer WSe$_2$, the exchange interaction lifts the degeneracy between $T_{\rm t}$ and $T_{\rm s}$, resulting in a fine structure splitting of about 6 meV, with the triplet state at higher energy~\cite{Zhang.2017,Yu.2014a,Aivazian.2015,Li.2019,Mak.2016,Berkelbach.2013}. 
}

As the intervalley scattering of the extra charge involves both the large momentum transfer and spin flip, trions in general have long spin and valley lifetimes, which is highly advantageous for valley control in spin-valleytronic applications.
Additionally, the lifetime of dark states is significantly longer than that of bright states, further facilitating the encoding, storage, and manipulation of valley  information~\cite{Zhou.2017}. 
The evidence of dark excitons and trions in monolayer WSe$_2$ has been experimentally confirmed  under the in-plane (IP) magnetic field~\cite{Zhang.2017,Molas.2017,Mapara:2022,Jindal:2025}, infrared spectroscopy~\cite{Berghaeuser.2018,Malic.2018} and time-resolved \wqx{photoluminescence (PL)} spectroscopy~\cite{Cong:2023,Zhang.2015,Shan:2022,Chowdhury:2024}.  
Many magneto-optical phenomena in monolayer TMDs are governed by the hidden dark states~\cite{Arora:2020}, making the emission and valley dynamics of dark excitons and dark trions central to understanding and controlling spin-valley physics.
Because the spin forbidden dark exciton and dark trion lie below the bright resonances in tungsten-based monolayers, they serve as efficient relaxation channels and strongly reshape the \wqx{PL} intensity, valley polarization (VP) of bright exciton and trion under magnetic fields~\cite{Ma.2021}.
Magneto-PL experiments \wqx{show} that the IP magnetic field tilts the spin quantization axis, mixes bright and spin-forbidden states, and transfers oscillator strength to dark excitons and dark trions, thereby rendering their emission directly visible~\cite{Zhang.2017,Molas.2017,Robert.2020,2025.Jindal}. More recent measurements further demonstrated that this brightening is strongly temperature dependent and can be markedly quenched with increasing temperature, and that its efficiency is tuned asymmetrically by gate-controlled doping for dark neutral and charged species~\cite{2024.Kipcza,2026.krasucki}.  Our recent theory further indicates that bright-dark coupling allows out-of-plane (OP) and IP fields to suppress  coherence of dark state decay and enable optical readout, respectively~\cite{2026.Lan}. \wqx{Other studies have investigated charge control of dark state emission, brightening at zero field induced by the ferroelectric proximity effect, and negatively charged trions involving the $Q$ valley in WSe$_2$~\cite{2026.Wang,2025.Nielsen,Cong:2023}. Despite these advances, a unified state-resolved theory that simultaneously describes the magnetic brightening and valley dynamics of neutral and charged dark excitonic states remains lacking. This gap motivates us to develop the theoretical framework presented in this work. In particular, under the IP magnetic field, it is unclear how the bright-state admixture that activates dark-state emission modifies the intra- and intervalley population dynamics, and how this effect differs between neutral excitons and trions with an additional singlet-triplet fine structure. These questions become especially important under a tilted magnetic field, where the OP and IP components control the valley Zeeman shifts and bright-dark hybridization, respectively.}

In this work, we develop a unified theoretical framework that simultaneously describes the valley dynamics of neutral excitons ($X_{\rm b},X_{\rm dx}$) and trions ($T_{\rm s},T_{\rm t},T_{\rm dt}$) in monolayer WSe$_2$ under circularly polarized excitation and a tilted magnetic field [Fig.~\ref{fig1}(a)]. Such a unified treatment is essential because the magneto-optical response of WSe$_2$ is governed not only by optically bright states, but also by dark excitons and dark trions, which serve as long-lived population reservoirs and important scattering channels for the redistribution of PL intensity and VP. We first determine the valley Zeeman shifts induced by the OP field and then identify the bright-dark mixing induced by the IP field. In particular, the IP field mixes $X_{\rm b}$ with $X_{\rm dx}$ and couples $T_{\rm t}$ to $T_{\rm dt}$, leading to the simultaneous magnetic brightening of the neutral dark exciton and the dark trion, whereas $T_{\rm s}$ remains unmixed. Based on these ingredients, we investigate the PL intensity and VP of all relevant excitonic complexes under a general tilted magnetic field with finite OP and IP components. For a purely OP field, the exciton and trion exhibit distinct magnetic responses: their PL intensities and VPs show X-shaped and V-shaped field dependences, respectively, in agreement with reported magneto-PL measurements in monolayer WSe$_2$~\cite{Ma.2021,Aivazian.2015}. By contrast, in a purely IP field, the valley Zeeman splitting vanishes and the X- and V-shaped responses disappear, while spin mixing activates the radiative emission of the dark exciton and dark trion. Their emission peaks therefore emerge progressively with increasing $B_{\parallel}$ and can become comparable to, or even stronger than, the corresponding bright-state emission.
\wqx{Figure~\ref{fig1}(e) illustrates the magnetic brightening predicted by our model. The calculated PL intensities of $X_{\rm dx}$ (solid green line) and $T_{\rm dt}$ (solid purple line) increase approximately quadratically with $B_\parallel$, in quantitative agreement with the measurements (green and purple markers) of Zhang \textit{et al.}~\cite{Zhang.2017}.}
These results establish a unified picture of the simultaneous magnetic brightening and coupled magneto-valley dynamics of dark excitons and trions in monolayer WSe$_2$, providing a practical framework for controlling their optical emission and valley polarization in valleytronic and spintronic applications.

This paper is organized as follows. In Sec.~\ref{theortical}, we introduce the theoretical framework. We first consider the effective Hamiltonian for the exciton and trion manifolds in the absence of the magnetic field, and then include the effects of the OP and IP magnetic fields, which give rise to valley Zeeman shifts and bright-dark mixing, respectively. The field-dressed eigenstates, PL intensities, and VP definitions are also presented. We further establish coupled rate equations to describe the population dynamics among all excitonic complexes considered, including radiative decay, nonradiative relaxation and trion formation. In Sec.~\ref{results}, we discuss calculated magneto-optical responses under OP, IP and tilted magnetic fields, with emphasis on PL intensity, VP, angle-dependent response and PL spectra of bright and brightened dark excitonic states. Finally, the main conclusions are summarized in Sec.~\ref{conclusion}.

\section{THEORETICAL FRAMEWORK}
\label{theortical}
The external magnetic field provides a direct way to control spin and valley degrees of freedom in monolayer TMDs. In the presence of the OP magnetic field, the valley degeneracy between $K$ and $K^\prime$ valleys is lifted through the valley Zeeman effect, leading to opposite energy shift for excitonic states residing in the two time reversal related valleys. 
By contrast, the IP magnetic field does not primarily induce large energy splitting but couples excitonic configuration with different characters. In particular, IP magnetic field hybrids optically active excitons with spin forbidden dark excitons through the spin Zeeman term, thereby activating otherwise optically dark states. Therefore, the IP magnetic field controls the mixing of the bright and dark states. Both field components explicitly break time reversal symmetry and provide complementary handles for manipulating the excitonic spectrum and population dynamics.

In this section, to describe both excitons and trions in the presence of the magnetic field including OP and IP components in monolayer TMDs, we introduce the effective excitonic Hamiltonian that captures Zeeman effect and emission from dark states. Then, we construct a set of coupled rate equations to model the population dynamics among bright and dark excitonic states, including intravalley relaxation, intervalley scattering and nonradiative relaxation processes.

\subsection{Zero field exciton and trion effective Hamiltonians}
The energy differences between excitonic states play a key role
in determining the PL and VP of TMDs. Therefore, we focus on the local band extrema located at $K$ and $K^\prime$ at the edge of the hexagonal Brillouin [Figs.~\ref{fig1}(b)-(d)]. \wqx{Throughout this work, we restrict our discussion to
the regime of low excitation density, in which the
densities of photoexcited excitons and trions are
sufficiently low that collective many-body effects
can be neglected.} Under this condition, excitons and trions remain well defined few-body quasiparticles, and the optical or magnetic responses are governed by discrete excitonic and charged-excitonic transitions. In the absence of an external magnetic field, the excitons and trions can be described by the noninteraction quasiparticle Hamiltonian,
\begin{align}
 H_0 = H^{X}_0 \oplus H^{T}_0
     = 
    \sum_{\textbf{Q},i} \varepsilon_{\textbf{Q}}^{X, i} { X}_{\textbf{Q}}^{i,\dagger}X_{\textbf{Q}}^{i} 
    +
    \sum_{\textbf{K},m} \varepsilon_{\textbf{K}}^{T, m} T_{\textbf{K}}^{{ m},\dagger}T_{\textbf{K}}^{m}.
    \label{equation1:H0}
\end{align}
Since excitons and trions belong to different subspace, their total  effective Hamiltonian $H_0$ can therefore be written as a direct sum of the exciton $H_0^X$ and trion Hamiltonians $H_0^T$. Here, $X^{\dagger,i}_{\textbf{Q}}$ ($T^{\dagger,{m}}_\textbf{K}$) creates an exciton (trion) in the state $i$ ($m$). The corresponding dispersion is denoted by $\varepsilon^{X,i}_{\textbf{Q}}$ ($\varepsilon^{ T,m}_{\textbf{K}}$), where the index $i= (s_{i}, \eta_{i})$ labels both the spin and valley configurations. Following Katsch $et~al.$ and Combescot $et~al.$~\cite{2022.Katsch,2003.Combescot}, the exciton and trion operators are written as
\begin{align}
    X_{\textbf{Q}}^\dagger = \sum_{\textbf{q}} \phi^*_{\textbf{q}} a_{\textbf{q}-\alpha \textbf{Q}}^{\rm c,\dagger} a_{\textbf{q}+\beta\textbf{Q}}^{\rm v},
    \label{equation2:exciton operator}
\end{align}

\begin{align}
    T_{\textbf{K}}^\dagger
    =
    \sum_{\textbf{k},\textbf{p}}
    \psi_{\textbf{k},\textbf{p}}^{*}
    a_{{\textbf{p}} + \beta_{e}{\textbf{K}}}^{{\rm c_1},\dagger}
    a_{{\mathbf k} - \alpha_{e}{\textbf{p}}+\beta_e {\textbf{K}}}^{{\rm c_2},\dagger}
    a_{-{\textbf{k}}-\alpha_{h}{\textbf{p}} + \beta_{h}{\textbf{K}} }^{\rm v},
    \label{equqtion3:trion operator}
\end{align}
with $a^{\rm c(v)}_{\textbf{q}-\alpha \textbf{Q}}$ as the annihilation operator for an electron in the conduction (valence) band. We also have introduced the relative $\mathbf {q,k,p}$ and the center of mass $\mathbf{Q,K}$ momenta, combined by the electron and hole momenta with the mass dependent coefficients $\alpha$ and $\beta$. The exciton and trion wavefunctions are denoted by $\phi_{\textbf{q}}$ and $\psi_{\textbf{k},\textbf{p}}$, respectively.

In the general excitonic basis, the spin basis of the exciton is given by $s_{i} = (\uparrow\uparrow, \uparrow\downarrow, \downarrow\uparrow, \downarrow\downarrow)$ and the valley configuration can include $\eta_{i} = (KK,KK^\prime, K\Lambda, \Gamma K)$. The first and second arrows in $s_{i}$ denote the spin states of the hole in the valence band and the electron in the conduction band, respectively.
 Since the present work focuses on the optical response associated with A excitons and trions as shown in Figs.~\ref{fig1} (b)-(d) \cite{2018.Wang}, we restrict the excitonic Hilbert subspace to the two spin configurations $\uparrow\uparrow$ (denoted by $X_{\rm b}$ in Fig.~\ref{fig1}(b) left panel) and $\uparrow\downarrow$ [denoted by $X_{\rm dx}$ in Fig.~\ref{fig1}(b) right panel] with $Q\approx 0$, corresponding to the bright and spin-forbidden dark  excitons, respectively. 
 \wqx{This choice reflects our focus on magnetic brightening through spin mixing, which does not supply the momentum required for intervalley recombination~\cite{2020.Feierabend}. Although phonons can enable radiative recombination of momentum-indirect excitons~\cite{2020.Brem,2019.Li,2018.Lindlau}, the reported $K$--$\Lambda$ emission feature in monolayer WSe$_2$ is relatively weak~\cite{2020.Rosati,2021.Wagner}. We therefore restrict the model to bright states and the spin-forbidden dark states coupled to them by the magnetic field, omitting momentum-indirect excitons and their phonon-assisted emission as a simplifying approximation.
 In the following matrix representation, the center of mass momenta are treated as fixed parameters and are therefore omitted from the notation.}
Similarly, for charged excitons, the internal states contain one hole in the valence band and two electrons in the conduction bands. Therefore, the spin and valley configurations can be simplified to $s_{m} = (\uparrow\uparrow\uparrow, \uparrow\uparrow\downarrow,\uparrow\downarrow\uparrow)$ and $\eta_{m} = (KKK,KKK^\prime)$, representing  $T_{\rm s}$, $T_{\rm t}$ and $T_{\rm dt}$. Here, the three arrows in $s_{m}$ are the spin states of the hole in the valence band, the electron that forms the excitonic pair, and the additional electron, respectively. 
This notation labels the effective trion branches used in the reduced model. The full antisymmetrized wave functions of two electrons are not explicitly resolved. 
With these approximations, the basis is taken to be 
\begin{align}
    \begin{split}
    |X_{\rm b}\rangle & = |X_{\uparrow\uparrow}^{KK}\rangle,\\
    |X_{\rm d}\rangle & = |X_{\uparrow\downarrow}^{KK}\rangle;\\
    |T_{\rm s} \rangle & = |T_{\uparrow\uparrow\downarrow}^{KKK} \rangle,\\
    |T_{\rm t} \rangle & = |T_{\uparrow\uparrow\uparrow}^{KKK^\prime}\rangle,\\
    |T_{\rm dt}\rangle & = |T_{\uparrow\downarrow\uparrow}^{KKK^\prime}\rangle.
    \end{split}
    \label{equation4:basis}
\end{align}
Unless otherwise specified, the basis states written below refer to the $K$ valley. The corresponding states of $K^\prime$ valley are obtained by time reversal operation and are denoted by primed symbols in the rate equation analysis.
These magnetic field effects are introduced in the following subsection. 
The block diagonalized effective Hamiltonian can be written as 
\begin{align}
    H_0 =
    \begin{pmatrix}
        H^{X}_0 & 0 \\
        0 & H^{T}_0
    \end{pmatrix}.
    \label{equation9:block diagonal matrix}
\end{align}
The neutral exciton block is
\begin{align}
    H^{X}_0 =
    \begin{pmatrix}
        \varepsilon^{X_{\rm b}}_0 & 0 \\
        0 & \varepsilon^{X_{\rm dx}}_0
    \end{pmatrix},
\end{align}
and the charged exciton block is
\begin{align}
    H^{T}_0 =
    \begin{pmatrix}
        \varepsilon^{T_{\rm s}}_0 & 0 & 0 \\
        0 & \varepsilon^{T_{\rm t}}_0 & 0 \\
        0 & 0 & \varepsilon^{T_{\rm dt}}_0
    \end{pmatrix}.
\end{align}
The off-diagonal matrix elements vanish in Eqs.~\eqref{equation9:block diagonal matrix} because the transition between exciton and trion is treated as an incoherent electron capture process in the rate equations introduced below, rather than as a coherent coupling in the Hamiltonian. Starting from this zero field effective Hamiltonian, we next discuss the effect of the tilted magnetic field.
 The reduced basis above captures the essential bright-dark mixing induced by IP magnetic field and excitonic energy shift by OP magnetic field while keeping the optical response in the spectral region close to the A exciton resonance.

\subsection{Effective Hamiltonian under the tilted magnetic field}

The interaction part between the excitonic spin states and the magnetic field is projected onto  the reduced basis [see Eq.~\eqref{equation4:basis}]
\begin{align}
    H_{\rm magn}
    = &
    \sum_{{i,j}}
    \frac{\mu_{\rm B}}{2}
    \left(
    G_{ij}^{X,\perp}B_\perp
    +
    G_{ij}^{X,\parallel}B_{\parallel}
    \right)
    X^{\dagger, i}X^{j}\notag \\
    & +
    \sum_{{m,n}}
    \frac{\mu_{\rm B}}{2}
    \left(
    G_{mn}^{T,\perp}B_\perp
    +
    G_{mn}^{T,\parallel}B_{\parallel}
    \right)
    T^{\dagger, m}T^{n}.
    \label{equation8:H_magn}
\end{align}
Here, we emphasize that $G_{ ij}^{X,\perp}$ and $G_{ij}^{X,\parallel}$ are not bare $g$ factors, but the Zeeman matrix elements projected on the reduced exciton and trion basis.  And $\mu_{\rm B}$ is the Bohr magneton. Since the perpendicular  $B_\perp$ and parallel components $B_\parallel$ of magnetic field strength act on  different internal degrees of freedom, we discuss them separately in the following.

\subsubsection{Perpendicular magnetic field}

\wqx{Because time reversal interchanges the two valleys, which carry opposite magnetic moments, $B_\perp$ lifts their degeneracy.}
\wqx{Following Ref.~\cite{Aivazian.2015}, we describe the OP Zeeman response of the band edge Bloch states in terms of three magnetic moment contributions: spin, atomic orbital, and valley contributions, characterized by $g_{\rm s}$, $g_{\rm a}$, and $g_{\rm v}$, respectively.}

\wqx{The spin contribution arises from the direct coupling of the electron spin to the magnetic field, which is approximated by the free electron value because the band edge states are nearly pure spin states~\cite{Aivazian.2015}. The atomic orbital contribution $g_{\rm a}$ is associated with the transition metal $d$ orbitals. This term is absent at the conduction band edge, which is mainly composed of $d_{z^2}$ orbitals with zero OP orbital angular momentum, but it is finite at the valence band edge, whose dominant $d_{x^2-y^2}\pm i d_{xy}$ character gives opposite orbital magnetic moments in the $K$ and $K^\prime$ valleys~\cite{Aivazian.2015}. We adopt $g_{\rm a}=4$, with the opposite signs accounted for by the valley index. The valley magnetic moment contribution $g_{\rm v}$ originates from the self-rotation of Bloch electron wave packets and is related to the Berry curvature of the bands. Within the leading-order two-band $\mathbf{k}\cdot\mathbf{p}$ approximation, the band edge carriers are described as massive Dirac fermions with equal electron and hole effective masses. In this approximation, we adopt $g_{\rm v}=2m_0/m^\ast$ for both the conduction and valence bands~\cite{Aivazian.2015,2016.Stier}, where $m_0$ and $m^\ast$ are the free electron mass and the carrier effective mass, respectively. The effective band $g$ factors are therefore written as}
\begin{equation}
\wqx{g_i^{\gamma,\perp}
=
\sigma g_{\rm s}
+\tau\left(g_{\rm v}+\delta_{\gamma \rm v}g_{\rm a}\right).}
\label{equation10:g factor}
\end{equation}
\wqx{Here, $i$ labels the exciton or trion configuration, while $\gamma$ identifies the energy band branch. For a neutral exciton, $\gamma=\rm c,v$ refers to the conduction and valence band states, respectively. For a trion, $\rm c_1$ and $\rm c_2$ distinguish the photoexcited electron and the additional electron.
The labels $\sigma=+1(-1)$ and $\tau=+1(-1)$ specify spin up (spin down) and the $K$ ($K^\prime$) valley, respectively. Their values are determined by the spin and valley of the electron in band state $\gamma$ within configuration $i$.
For example, the photoexcited and additional electrons have $\sigma=+1$ and $\sigma=-1$ for singlet trion $T_{\rm s}$ in the $K$ valley, respectively, while both have $\tau=+1$.
The Kronecker delta $\delta_{\gamma v}$ restricts
the atomic orbital contribution to the valence band.}

\wqx{In addition to the OP Zeeman contributions of the band edge states, we also need to take into account the additional orbital magnetic moment associated with the Berry curvature of bright trions. The bright trion states with center-of-mass momentum $\pm K$ carry a large Berry curvature due to the exchange interaction induced modification of the trion dispersion~\cite{Lyons.2019,Yu.2014}. This Berry curvature contributes to the magnetic moment $\mu(k)=(e/2\hbar)\Omega(k)\delta_{\rm ex}$, with  $\Omega(k)\sim10^{4}~\text{\AA}^2$~\cite{Lyons.2019}. We account for this contribution through an extra $g$ factor for the bright trions $T_{\rm s}$ and $T_{\rm t}$. In the reduced basis, the perpendicular Zeeman interaction is diagonal because it conserves the spin and valley configurations. Therefore, the Zeeman matrix elements are written as}
\begin{align}
\wqx{G_{ij}^{X,\perp}}
&\wqx{=
\left(
g_i^{\rm c,\perp}-g_i^{\rm v,\perp}
\right)\delta_{ij},}
\notag\\
\wqx{G_{mn}^{T,\perp}}
&\wqx{=
\left(
g_m^{\rm c_1,\perp}+g_m^{\rm c_2,\perp}
-g_m^{\rm v,\perp}-\tau_m^v g_{{\rm b},m}
\right)\delta_{mn},}
\label{equation:G_perp}
\end{align}
\wqx{where $g_i^{\rm c(v),\perp}$ is the effective Land\'e $g$ factor for the electron (hole) with spin $s_i$ of the conduction (valence) band in the valley $\eta_i$. The minus sign in the valence band contribution originates from the hole representation. The coefficient $g_{{\rm b},m}$ accounts for the additional orbital magnetic moment arising from the trion Berry curvature discussed above. This contribution is retained for the bright trions, and neglected for the dark trion~\cite{Lyons.2019}.} 

\begin{table}[htbp]
\centering
\wqx{%
\begin{minipage}{\columnwidth}
\centering
\hypersetup{hidelinks}

\caption{$g$ factors describing the spin ($g_{\rm s}$),
valley ($g_{\rm v}$), atomic orbital ($g_{\rm a}$),
and trion Berry curvature ($g_{\rm b}$) contributions
to the valley Zeeman effect. The latter arises from
the trion fine structure induced by electron-hole exchange.}
\label{tab:gfactors}
\renewcommand{\arraystretch}{1.4}
\setlength{\tabcolsep}{5pt}
\begin{ruledtabular}
\begin{tabular}{@{}lcccr@{}}
& $g_{\rm s}$
& $g_{\rm v}$
& $g_{\rm a}$
& $g_{\rm b}$ \\
\hline
$g$ factor
& $2$\textsuperscript{a}
& $4$\textsuperscript{b}
& $4$\textsuperscript{b}
& $4$\textsuperscript{c} \\
\end{tabular}
\end{ruledtabular}
\parbox{\linewidth}{%
\footnotesize
\raggedright
\textsuperscript{a}From Refs.~\cite{Aivazian.2015,Vasconcelos.2018,2019.Lu,2020.Robert,2021.Xuan}\par
\textsuperscript{b}From Refs.~\cite{Aivazian.2015,2016.Stier}.\par
\textsuperscript{c}From Refs.~\cite{Lyons.2019,Yu.2014}.\par
}
\end{minipage}%
}
\end{table}

Combining Eqs.~\eqref{equation9:block diagonal matrix}-\eqref{equation:G_perp}, the field dependent energy levels are given by
\begin{align}
\varepsilon^{X_{\rm b}}(B_{\perp}) &= \varepsilon_0^{X_{\rm b}} - \Delta_{\rm a} ,
\label{eq:11}
\\
\varepsilon^{X_{\rm dx}} (B_{\perp})&= \varepsilon_0^{X_{\rm dx}} -2\Delta_{\rm s}  -\Delta_{\rm a},
\label{eq:12}
\\
\varepsilon^{T_{\rm s}}(B_{\perp}) &= \varepsilon_0^{T_{\rm s}} -\Delta_{\rm s} -\Delta_{\rm a} +\Delta_{\rm v} -\Delta_{\rm b} ,
\label{eq:13}
\\
\varepsilon^{T_{\rm t}}(B_{\perp})&= \varepsilon_0^{T_{\rm t}} +\Delta_{\rm s} -\Delta_{\rm a} -\Delta_{\rm v}-\Delta_{\rm b} ,
\label{eq:14}
\\
\varepsilon^{T_{\rm dt}}(B_{\perp}) &= \varepsilon_0^{T_{\rm dt}} -\Delta_{\rm s} -\Delta_{\rm a} -\Delta_{\rm v}.
\label{eq:15}
\end{align}
For each exciton and trion branch, we define the corresponding Zeeman shift as $\Delta_{i} = g_{i}\mu_{\rm B}B_{\perp}/2$, where $i= \rm s,a,v,b$. \wqx{The values of these $g$ factors adopted in our calculations are summarized in Table~\ref{tab:gfactors}.} \wqx{The energies in Eqs.~\eqref{eq:11}-\eqref{eq:15} refer to the initial exciton and trion states. Their differences determine the thermal activation factors for transitions between states in the coupled rate equations below. For trions, the emitted photon energy depends on the energy of the electron remaining after recombination, whose magnetic response must therefore be included when comparing with PL peak shifts. The individual magnetic contributions to these energies and the resulting energy separations are derived in  Supplemental Material (SM).}

\subsubsection{Parallel magnetic field}

The matrix elements induced by the IP magnetic field are obtained by projecting the single-particle spin Zeeman interaction onto the reduced excitonic and trionic basis. These elements describe the mixing between quasiparticle states with different spin configurations. 
The matrix element under $B_{\parallel}$ could be written as 
\begin{align}
G_{ij}^{X ,\parallel} &= (g_{ij}^{\rm c,\wqx{\parallel}} \delta_{\sigma_i^{\rm v},\sigma_j^{\rm v}} - g_{ij}^{\rm v, \wqx{\parallel} } \delta_{\sigma_i^{\rm c},\sigma_{j}^{\rm c}} ),
\label{equation16:G_X^IP}
\\
G_{ij}^{T,\parallel} &= \left[
\sum_{\gamma=c_1,c_2}
g_{ij}^{\gamma,\parallel}
\delta_{\bar{\sigma}_{i}^{\gamma},\bar{\sigma}_{j}^{\gamma}}
-
g_{ij}^{\rm v,\parallel}
\delta_{\bar{\sigma}_{i}^{\rm v},\bar{\sigma}_{j}^{\rm v}}
\right].
\label{equation17:G_T^IP}
\end{align}
For trions, the IP field can act on either of the two electrons in the conduction band or the hole in the valence band. To keep the notation compact, we define
\begin{align}
    \delta_{\bar{\sigma}_i^{\gamma},\bar{\sigma}_j^{\gamma}}
    \equiv
    \prod_{\gamma^\prime \neq \gamma}
    \delta_{\sigma_i^{\gamma^\prime},\sigma_j^{\gamma^\prime}},
    \qquad
    \gamma,\gamma^\prime \in\{\rm v,c_1,c_2\}.
\end{align}
The parameters 
$g_{ij}^{\gamma,\parallel} = g_{\rm s}\delta_{\tau_i^\gamma,\tau_j^\gamma} \left(
    1-\delta_{\sigma_i^\gamma,\sigma_j^\gamma} \right)$
    are nonzero only when the two reduced basis states differ by the spin of the corresponding constituent while the valley configuration is unchanged. 
    By diagonalizing the effective Hamiltonian blocks of the exciton and the trion using Eqs.~\eqref{equation1:H0}, \eqref{equation8:H_magn}, \eqref{equation16:G_X^IP}-\eqref{equation17:G_T^IP} under IP magnetic field, we can obtain the eigenvalues and eigenvectors as 
    \begin{align}
            |\bar{X}_{\rm b}\rangle & = |c_{\rm bb}^{X}| |{X}_{\rm b}\rangle + |c_{\rm bd}^{X}| |X_{\rm dx}\rangle,
         \label{equation19}   \\
    |\bar{X}_{\rm dx}\rangle & = -|c_{\rm db}^{X}| |{X}_{\rm b}\rangle + |c_{\rm dd}^{X}||X_{\rm dx}\rangle;
    \label{equation20}
    \\
    |\bar{T}_{\rm s} \rangle & = |T_{\rm s} \rangle, \label{equation21:non-mixed state}
    \\
    |\bar{T}_{\rm t} \rangle & = |c_{\rm bb}^{T}||T_{\rm t} \rangle + |c_{\rm bd}^{T}||T_{\rm dt}\rangle,
    \label{dressed bss of triptrion}
    \\
    |\bar{T}_{\rm dt}\rangle & = -|c_{\rm db}^{T}||T_{\rm t} \rangle + |c_{\rm dd}^{T}||T_{\rm dt}\rangle.\label{equation23}
    \end{align}

\begin{table}[htbp]
\centering
\wqx{%
\begin{minipage}{\columnwidth}
\centering
\hypersetup{hidelinks}
\caption{Zero-field energy splittings of excitons
and trions adopted in the model (in $\mathrm{meV}$).}
\label{tab:energy_splittings}

\renewcommand{\arraystretch}{1.4}
\setlength{\tabcolsep}{3pt}

\begin{ruledtabular}
\begin{tabular}{@{}lcccr@{}}
& $\Delta_1^0$
& $\Delta_4^0$
& $\Delta_5^0$
& $\Delta_8^0$ \\
\hline
Splitting
& $46$\textsuperscript{a}
& $33$\textsuperscript{b}
& $39$\textsuperscript{a}
& $6$\textsuperscript{c} \\
\end{tabular}
\end{ruledtabular}

\parbox{\linewidth}{%
\footnotesize
\raggedright
\textsuperscript{a}From Ref.~\cite{Zhang.2017}.\par
\textsuperscript{b}Calculated from
$\Delta_4^0=\Delta_5^0-\Delta_8^0$.\par
\textsuperscript{c}From Refs.~\cite{Zhang.2017,He.2014,Li.2019,Mak.2016,Berkelbach.2013}.\par
}
\end{minipage}%
}
\end{table}

    In the weak field regime, the IP magnetic field hybrids the majority bright and dark states (i.e. $X_{\rm b}$ and $X_{\rm dx}$) through the parameter $W^{ X(T)}=g_{\rm s}\mu_{\rm B}B_{\parallel}/2\wqx{\Delta^0_{1(5)}}$ where the subscript \wqx{``1 (5)''} means the energy separation between $X_{\rm b}$ ($T_{\rm t}$) and $X_{\rm dx}$ ($T_{\rm dt}$). \wqx{The zero-field values of these energy splittings, together with the singlet--triplet trion splitting, are summarized in Table~\ref{tab:energy_splittings}.} The corresponding  spin-conserving amplitudes are $|c^{X(T)}_{\rm bb}|=|c^{X(T)}_{\rm dd}|=1/\sqrt{1+(W^{X(T)})^2}$, whereas the spin-flipping components are  $|c^{X(T)}_{\rm bd}|=|c^{X(T)}_{\rm db}|=W^{X(T)}/\sqrt{1+(W^{X(T)})^2}$. 
    Moreover, we also determine the modification of the energy difference between ${X_{\rm b}}$ and ${X_{\rm dx}}$: $\wqx{\Delta_1^0}+g_{\rm s}^2\mu_{\rm B}^2B_{\parallel}^2/2\wqx{\Delta_1}$.
 In the Eq.~(\ref{equation21:non-mixed state}), the state of singlet trion $|\bar{T}_{\rm s}\rangle$ is not directly mixed by the IP magnetic field because $B_\parallel$ couples states through the single spin-flip process while preserving the valley configuration. 
    The spin-valley configuration of ${T}_{\rm s}$ does not satisfy these selection conditions due to  electrons and hole in same valley exhibiting same spin direction. 
    Therefore, $T_{\rm s}$ remains diagonal matrix elements, whereas the IP magnetic field hybridization is mainly associated with the $T_{\rm t}$-$T_{\rm dt}$ channel. \wqx{The detail of Hamiltonian matrix, eigenenergies and mixing coefficients are provided in SM.}

\subsubsection{Tilted magnetic field}
Finally, in the tilted field geometry, the system can also be described by the effective Hamiltonian $H$ = $H_{\rm 0}$ + $H_{\rm magn}$. 
The eigenstates and eigenvalues take the same general form as those  in Eqs.~(\ref{equation19})-(\ref{equation23}), with $\Delta_1^0$ replaced by the $B_\perp$-dependent bright-dark energy separation, $\Delta_1(B_\perp)=\varepsilon^{X_{\rm b}}(B_\perp)-\varepsilon^{X_{\rm dx}}(B_\perp)$. The same treatment is used for $\Delta_5$.
The two field components, $B_\perp =  B {\rm cos}\theta$ and $B_\parallel  = B{\rm sin}\theta$, play distinct roles. The OP component shifts the diagonal energies and tunes the enenrgy \wqx{separations} between the valley resolved excitons and trions, whereas the IP component generates off-diagonal spin mixing and transforms the original reduced basis [Eqs.~\eqref{equation4:basis}] into a dressed eigenbasis [Eqs.~\eqref{equation19}-\eqref{equation23}]. 
Consequently, dark states acquire finite bright components and become optically active.
In the limit $B_\parallel=0$, the mixing coefficients satisfy $|c_{\rm bd}^{X(T)}|=|c_{\rm db}^{X(T)}|=0$ and $|c_{\rm bb}^{X(T)}|=|c_{\rm dd}^{X(T)}|=1$, recovering the unmixed OP field case.
The $B_\perp$ therefore lifts the degeneracy of the excitons (trions) in $K$ and $K^\prime$ valley. 
Specifically, in the case of $B_{\bot}>0$, the energies of  excitonic states in $K^\prime$ valley are larger than their counterparts in  $K$ valley while $B_\parallel$ mediates the mixing amplitude of the excitonic states. 
This separation of roles allows us to treat valley polarization degrees and magnetic brightening within $H$, whose field-dependent eigenvalues and eigenstates provide microscopic input for the subsequent valley dynamic model. \wqx{Explicit expressions for the eigenenergies, energy separations, and dressed states under the tilted magnetic field are given in SM.}
\begin{figure*}[btp]
\centering
\includegraphics[width=17.6cm]{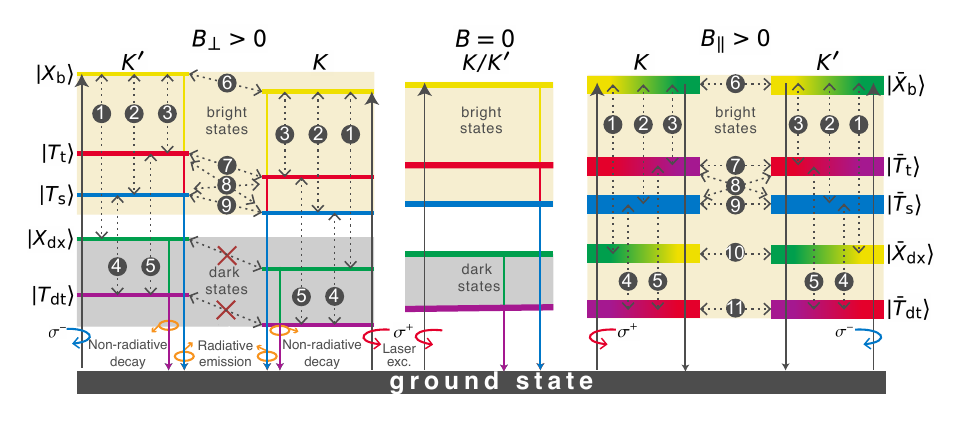}
\caption{(Color online) Left panel ($B=B_{\bot}>0$):  schematic of the intra- and intervalley relaxation and scattering channels involving the bright states ($|X_{\rm b}\rangle$, $|T_{\rm t}\rangle$, and $|T_{\rm s}\rangle$) and  dark states ($|X_{\rm dx}\rangle$ and $|T_{\rm dt}\rangle$) in monolayer WSe$_2$, under the pumping field of $\sigma^+$($\sigma^-$) circularly polarized light for the  excitation of the $K$ ($K^\prime$) valley in the presence of $B_{\bot}$.  When $B_{\bot}>0$,  the energies of excitonic states in the $K$ valley are less  than counterparts in the  $K'$ valley,
  as a result of  valley Zeeman shifts.  The solid up arrows (black color) denote the generation of excitons under $\sigma^+$($\sigma^-$) laser excitation, 
while the solid down arrows (color lines) indicate the radiative emission and non-radiative decay.
  The dotted double-headed arrows indicate non-radiative intravalley (intervalley) $reversible$ relaxation  channels.   Middle panel ($B=0$):  An analogue to that in the left panel,  which the excitonic states in the $K$ valley are energetically degenerate with their counterparts in the $K^\prime$ valley.  
  Right panel ($B=B_{\parallel}>0$): 
  The $B_{\parallel}$ field induces bright-dark mixing in the $X_{\rm b}$-$X_{\rm dx}$ and $T_{\rm t}$-$T_{\rm dt}$ channels. The mixed states  $|\bar{X}_{\rm b}\rangle$, $|\bar{X}_{\rm dx}\rangle$, $|\bar{T}_{\rm t}\rangle$, and $ |\bar{T}_{\rm dt}\rangle$ are shown with color gradients, whereas $|\bar{T}_{\rm s}\rangle=|T_{\rm s}\rangle$ remains unmixed and is shown in the blue color.
 }
\label{fig2}
\end{figure*}
\subsection{Transition of excitons and trions under magnetic field}
\subsubsection{Exciton and trion valley dynamics model}
\label{secB1}
Within the tilted magnetic field framework,  Fig.~\ref{fig2} illustrates three cases of the valley dynamics model: $B_{\bot}>0$, $B=0$, and $B_{\parallel}>0$, shown in the left, middle, and right panels, respectively. This geometry allows us to study combined effects on the PL intensities and VP degrees of these newly-formed mixed excitonic states. Owing to the time reversal symmetry, the excitonic states and the scattering channels in the $K$ valley have counterparts in the $K^\prime$ valley. We therefore focus on the $K$ valley for simplicity.

According to their energy ordering, all excitonic states involved are schematically presented in Fig.~\ref{fig2}. 
$X_{\rm b}$ are generated by  circularly polarized light excitation $\sigma^+$ with a generation rate $g$, indicated by the red counterclockwise arrow. In the absence of $B_\parallel$, $X_{\rm b}$ decays radiatively, whereas the spin forbidden dark exciton $X_{\rm dx}$ mainly relaxes through nonradiative channels. The decay rates are denoted as $\Gamma_{\rm b}$ and $\Gamma_{\rm dx}$, respectively. For $B_\parallel >0$, the eigenstates become mixed states. The state $|\bar{X}_{\rm b}\rangle$ contains both bright and dark components, so its decay includes radiative recombination through bright component and nonradiative decay through the dark one. Conversely, the mixed dark state $|\bar{X}_{\rm dx}\rangle$ acquires a finite bright component and becomes optically active, as indicated by the mixed colors in the right panel of Fig.~\ref{fig2}.

Process 2, 3 describe trion formation through the capture of a resident electron by an exciton, where the additional electron is supplied by doping, defects and impurities, and its spin-valley configuration determines the resulting trion species.
The corresponding formation rate $f$ depends on the electron density $n_{\rm e}$ and the temperature $T$~\cite{Riche.2020}. The reverse process is thermal trion dissociation, in which the additional electron is  released and returned to the corresponding neutral exciton state~\cite{Riche.2020}.
\wqx{The dissociation rate $d_{\rm i}$ is therefore} sensitive to the trion binding energy and temperature~\cite{Riche.2020}, and is included to ensure a detailed balance between the exciton and trion populations.
They are optically accessible bright states and  decay radiatively with rates $\Gamma_{\rm t}$, $\Gamma_{\rm s}$, and $\Gamma_{\rm dt}$, respectively. The corresponding processes between the excitonic and ground states are indicated by the solid black down arrows. Similar to the exciton case, $B_\parallel$ mixes $|T_{\rm t}\rangle$ and $|T_{\rm dt}\rangle$, so that the dressed trion decay contains radiative contribution from the bright component and nonradiative contribution from the dark component, while $|\bar{T}_{\rm s}\rangle$ remains unmixed [see right panel of Fig.~\ref{fig2}]. \wqx{The radiative decay rates of the bright states and the nonradiative decay rates of the dark states used in the calculations are summarized in Table~\ref{tab:decay_rates}.}

\begin{table}[htbp]
\centering
\wqx{%
\begin{minipage}{\columnwidth}
\centering
\hypersetup{hidelinks}
\caption{Radiative decay rates of bright states (in $\mathrm{ps}^{-1}$) and nonradiative decay rates of dark states (in $\mathrm{ns}^{-1}$) adopted at $T=30~\mathrm{K}$.}
\label{tab:decay_rates}
\renewcommand{\arraystretch}{1.4}
\setlength{\tabcolsep}{3pt}
\begin{ruledtabular}
\begin{tabular}{@{}lccccr@{}}
& $\Gamma_{\rm b}$
& $\Gamma_{\rm s}$
& $\Gamma_{\rm t}$
& $\Gamma_{\rm dx}$
& $\Gamma_{\rm dt}$ \\
\hline
Rate
& $1/14$\textsuperscript{a}
& $1/10$\textsuperscript{b}
& $1/10$\textsuperscript{b}
& $1/28$\textsuperscript{c}
& $1/25$\textsuperscript{c} \\
\end{tabular}
\end{ruledtabular}
\parbox{\linewidth}{%
\footnotesize
\raggedright
\textsuperscript{a}From Refs.~\cite{Vasconcelos.2018,You.2015}.\par
\textsuperscript{b}From Refs.~\cite{Zhang.2017,Liu.2019}.\par
\textsuperscript{c}From Refs.~\cite{Zhang.2017,Volmer.2017,Vasconcelos.2018}\par
}
\end{minipage}%
}
\end{table}

In addition, there exist intravalley and intervalley scattering channels among these excitonic states bearing distinct spin and valley configurations. 
First,  we clarify the intravalley channels. \wqx{The scatterings are reversible  up- and down-conversions, as marked by the double-headed arrow in processes 1 and 5. The bright states $|X_{\rm b}\rangle$ and $|T_{\rm t}\rangle$ relax to the corresponding dark states $|X_{\rm dx}\rangle$, $|T_{\rm dt}\rangle$ through spin flips, with relaxation rates $\Gamma_1$ and $\Gamma_5$, respectively~\cite{He.2020,Yang.2022}.} \wqx{In turn, a system initially in the lower energy state can undergo a thermally induced transition to the higher energy state at a rate $\Gamma_i u_i$ ($i=1,5$), where $u_i=\exp[-\Delta_i(\mathbf{B})/(k_{\mathrm{B}}T)]$ is the Boltzmann factor and $\Delta_i(\mathbf{B})>0$ is the energy separation between the two states.} \wqx{The adopted intravalley relaxation rates $\Gamma_1$
and $\Gamma_5$, together with the trion formation rate $f$
and dissociation rates $d_i$, are summarized
in Table~\ref{tab:intravalley_rates}.}

\wqx{Second, we discuss the intervalley channels. Process 4 connects $T_{\rm s}$ and $T_{\rm dt}$ through intervalley electron scattering without a spin flip, while the hole remains in the same valley. This process can be mediated by electron-phonon interactions, but requires a phonon that carries the momentum needed for intervalley transfer~\cite{He.2020,Yang.2022}.
It therefore differs from the intervalley relaxation driven by electron--hole exchange discussed below. The relaxation rate is $\Gamma_4$, and the reverse transition is thermally activated with a rate $\Gamma_4u_4$.} 
Processes 6-9 correspond to intervalley scattering channels, which are mainly due to the long-range electron-hole exchange interaction via  the Maialle-Silva-Sham mechanism~\cite{Yu.2014a,Maialle.1993,Vinattieri.1994}. 
Process 6 indicates the scattering between bright excitons  in $K$ and  $K^\prime$  valleys ($X_{\rm b}$-$X_{\rm b}^\prime$ scattering), which can be viewed  as the virtual recombination of bright excitons in $K$ ($K^\prime$) valley and the simultaneous generation in
$K^\prime$ ($K$) valley with the scattering rate $\Gamma_6$.  
Similarly, bright trions $T_{\rm t}$ and $T_{\rm s}$ can also scatter between opposite valleys, with scattering rates $\Gamma_7$ and $\Gamma_{9}$, respectively~\cite{Singh.2016}.
 However, due to the requirement of the large momentum exchange  and spin flip in the intervalley scatterings for the three particles (one hole and two electrons), their scattering rates are much smaller than $\Gamma_6$. 
In contrast, the intervalley scattering between trion states of different types, i.e., between singlet trions $T_{\rm s}$ in  $K$ \wqx{valley} and triplet trions ${T_{\rm t}}^\prime$ in $K^\prime$ valley is much easier because spin flip is not involved in this process and the scattering rate $\Gamma_8$ is comparable to that of  process 6.
The important difference is that this process connects two different trion branches separated by the singlet-triplet energy splitting. Therefore, the downhill transfer can occur without thermal activation, whereas the reverse process requires thermal excitation to overcome the energy detuning and is weighted by a Boltzmann factor. This treatment ensures detailed balance between the two branches. By contrast, $X_{\rm b}$-$X_{\rm b}^{\prime}$ scattering involves the same exciton species with same energy, so an extra Boltzmann factor is not included. \wqx{We have also added Table~\ref{tab:intervalley_rates} to summarize the intervalley scattering rates used in our calculations.}
\begin{table}[htbp]
\centering
\wqx{%
\begin{minipage}{\columnwidth}
\centering
\hypersetup{hidelinks}
\caption{Intravalley relaxation and trion formation
and dissociation rates (in $\mathrm{ps}^{-1}$).}
\label{tab:intravalley_rates}
\renewcommand{\arraystretch}{1.4}
\setlength{\tabcolsep}{3pt}
\begin{ruledtabular}
\begin{tabular}{@{}lcccr@{}}
& $\Gamma_1$
& $f$
& $d_i$
& $\Gamma_5$ \\
\hline
Rate
& $1$\textsuperscript{a}
& $2.45\times10^3 n_{\rm e}/T$\textsuperscript{b}
& $5\times10^{-4}u_i/n_{\rm e}$\textsuperscript{b}
& $1$\textsuperscript{a} \\
\end{tabular}
\end{ruledtabular}
\parbox{\linewidth}{%
\footnotesize
\raggedright
\textsuperscript{a}From Ref.~\cite{fu2018}.\par
\textsuperscript{b}From Ref.~\cite{Riche.2020}.\par
}
\end{minipage}%
}
\end{table}

Finally, direct scattering between the dark states is forbidden in our reduced basis [Eqs.~\eqref{equation4:basis}]. The intervalley process retains spin conserving, whereas $X_{\rm dx}-X_{\rm dx}^\prime$ would require an additional  spin-mixing mechanism. Any possible high order corrections and extrinsic perturbations are not introduced as the dependent dark-dark transition in this model. Therefore we set to zero at pure OP magnetic field~\cite{baranowski:2017}. 
However, for $B_\parallel\neq 0$, the IP-field-induced spin hybridization also makes the forbidden dark-dark intervalley channel weakly allowed in the dressed basis [Eqs.~\eqref{equation20} and \eqref{equation23}], with a strength $|c_{\rm db}^{X(T)}|^2$ and disappears in the $B_{\parallel}=0$ limit. $\wqx{\bar{\Gamma}}_{10}$ and $\wqx{\bar{\Gamma}}_{11}$ are weighted by the bright and dark coefficients of each eigenstate .
Although both $\bar{X}_{\rm b}-\bar{X}_{\rm dx}$ and $\bar{T}_{\rm t}-\bar{T}_{\rm dt}$ contain bright components, we neglect their interbranch intervalley scattering in the valley dynamics model. 
This channel is strongly off resonant because the two dressed branches remain separated by the large bright-dark splitting in WSe$_2$. 
Thus, only near-resonant intervalley scattering within the same dressed branch, $\bar{X}_{\rm b}$-$\bar{X}_{\rm b}^{\prime}$ and 
$\bar{X}_{\rm dx}$-$\bar{X}_{\rm dx}^{\prime}$, is retained.
\subsubsection{Coupled rate equations under tilted magnetic field}

The population dynamics is described by the coupled rate equations for the excitonic states in the two valleys. Since the $K$ and $K^\prime$ valleys are related by time reversal symmetry, it is sufficient to display explicitly the equations for the $K$ valley,
\begin{equation}
    \label{rate}
\begin{aligned} 
		\wqx{\dot{\bar{n}}_{\rm b}
         = }&\wqx{ g - 
		\bar{n}_{\rm b}
        \left(
        \bar{\Gamma}_{\rm b} 
        + \Gamma_1 
        + \bar{\Gamma}_6 
        + 2\bar{f}
        \right)
        +                             
        \bar{n}_{\rm b}^\prime\bar{\Gamma}_6
        +           
        \bar{n}_{\rm dx}\Gamma_1 u_1 
        +                
        n_{\rm s}d_2 
        +
        \bar{n}_{\rm t}\bar{d}_3  ,}
        \\[3pt]
	    \wqx{\dot{\bar{n}}_{\rm dx}  =} & 
        \wqx{- \bar{n}_{\rm dx}
        \left(
        \bar{\Gamma}_{\rm dx} 
        +                      
	      \Gamma_1 u_1 
        +             
	    \bar{\Gamma}_{\rm 10} 
        \right)
        +                   
	    \bar{n}_{\rm b}\Gamma_1 
        +             
	    \bar{n}_{\rm dx}^\prime\bar{\Gamma}_{10},}
        \\[3pt]              
	    \wqx{\dot{n}_{\rm s}  =} & \wqx{-                
	        n_{\rm s}
            \left(
            \Gamma_{\rm s} 
            +                          
	        \Gamma_4 
            + 
		      \Gamma_8 u_8^\prime
            + 
		    \Gamma_9
            +
		    d_2
            \right)
            + 
		    \bar{f}\bar{n}_{\rm b}
            + 
		    n_{\rm s}^\prime \Gamma_9}
            \\
            & \wqx{+ 
		    \bar{n    }_{\rm t}^\prime \bar{\Gamma}_8
            +
		    \bar{n}_{\rm dt}\bar{\Gamma}_4 u_4 ,}
            \\[3pt]
		    \wqx{\dot{\bar{n}}_{\rm t}  =} & 
            \wqx{- \bar{n}_{\rm t}
            \left(
            \bar{\Gamma}_{\rm t} 
            + 
		    \Gamma_5
            + 
		    \bar{\Gamma}_7
            + 
		    \bar{\Gamma}_8 
            + 
		    \wqx{\bar{d}_3} 
            \right)
            + 
		    \bar{n}_{\rm t}^\prime\bar{\Gamma}_7
            + 
		    \bar{f}\bar{n}_{\rm b}} 
            \\
            & \wqx{+     
		    \bar{n}_{\rm dt}\Gamma_5 u_5  + 
		    n_{\rm s}^\prime\Gamma_8 u_8,}
            \\[3pt]
		    \wqx{\dot{\bar{n}}_{\rm dt}  =} &
		    \wqx{-\bar{n}_{\rm dt}
            \left(
            \bar{\Gamma}_{\rm dt}
            + 
		    \bar{\Gamma}_4 u_4
            + 
		    \Gamma_5 u_5 
            +
            \bar{\Gamma}_{11}
            \right)
            + 
		    n_{\rm s}\Gamma_4
            + 
		    \bar{n}_{\rm t}\Gamma_5
            +\bar{n}_{\rm dt}^\prime\bar{\Gamma}_{11}.}
	\end{aligned}
    \end{equation}

Here, primed quantities denote the corresponding populations $n$ in the $K^\prime$ valley. 
\wqx{These} terms proportional to primed populations describe intervalley scattering from $K^\prime$ to $K$, while the reverse channels are included in the loss terms of the unprimed populations. \wqx{The complete set of ten coupled population equations for both valleys is presented in SM.}
In the rate equations, the parameter with an overbar symbol denotes the population of mixed state or transition rate induced by the IP magnetic field, e.g., the population of the mixed bright exciton $\bar{n}_{\rm b}$, except for $n_{\rm s}$, which is not involved in mixing. 
The transition rates, such as  ${\Gamma}_{\rm 1}$ in Eq.~\eqref{rate}, are obtained by projecting the relevant bare process (when $B_\parallel =0$) onto the components of the dressed states. Meanwhile, for a total decay channel, both bright and dark components contribute according to their weights. For example, the decay rate of the mixed bright exciton is written as $\bar{\Gamma}_{\rm b}=|c_{\rm bb}^{X}|^2\Gamma_{\rm b}^{X}+|c_{\rm bd}^{X}|^2\Gamma_{\rm dx}^{X}$. In contrast, for the specific scattering or formation channel, only the component that is allowed to participate in that process is retained. Thus, the bright-exciton intervalley channel gives $\bar{\Gamma}_{6}=|c_{\rm bb}^{X}|^2\Gamma_6$, and the trion formation rate from the mixed bright exciton is $\bar f=|c_{\rm bb}^{X}|^2 f$. The remaining effective rates are defined in the same way: decay processes are weighted by all decay-active components, whereas channel-specific scattering rates are weighted only by the component selected according to the corresponding spin-valley selection rule. \wqx{In SM, we explain how the bright and dark components enter the effective decay and scattering rates, together with the approximations used for each process.}

\begin{table}[htbp]
\centering
\wqx{%
\begin{minipage}{\columnwidth}
\centering
\hypersetup{hidelinks}

\caption{Intervalley scattering rate parameters
(in $\mathrm{ps}^{-1}$).
The field-dependent rates $\Gamma_6$ and $\Gamma_8$
are specified for $\sigma^+$ excitation.}
\label{tab:intervalley_rates}

\renewcommand{\arraystretch}{1.4}
\setlength{\tabcolsep}{3pt}

\begin{ruledtabular}
\begin{tabular}{@{}lccccr@{}}
& $\Gamma_4$
& $\Gamma_6(B_\perp)$
& $\Gamma_8(B_\perp)$
& $\Gamma_7$
& $\Gamma_9$ \\
\hline
Rate
& $1/0.8$\textsuperscript{a}
& Eq.~\eqref{Gamma_skx}\textsuperscript{b}
& Eq.~\eqref{Gamma_st}\textsuperscript{b}
& $1/30$\textsuperscript{c}
& $1/30$\textsuperscript{c} \\
\end{tabular}
\end{ruledtabular}

\parbox{\linewidth}{%
\footnotesize
\raggedright
\textsuperscript{a}From Ref.~\cite{fu2018}.\par

\textsuperscript{b}Obtained by fitting the measured valley polarization~\cite{Aivazian.2015}.\par

\textsuperscript{c}From Ref.~\cite{Singh.2016}.\par
}

\end{minipage}%
}
\end{table}

The transition rate $\Gamma_1$ characterizes the intravalley relaxation from $X_{\rm b}$ to $X_{\rm dx}$. The $T_{\rm t}- T_{\rm dt}$ relaxation involves the analogous spin-flip process of the electron in the same valley. We therefore set $\Gamma_5=\Gamma_1$ in this channel. By contrast, the $T_{\rm s}-T_{\rm dt}$ relaxation requires the momentum transfer between $K$ and $K^\prime$ valley, while maintaining spin conserving, and is described by the distinct rate $\Gamma_4$~\cite{Riche.2020}. Meanwhile, singlet and triplet trions have comparable binding energies, suggesting similar efficiencies for electron capture formation. We therefore use the same formation rate $f$ for the two channels, while their fine structure splitting is retained in the energy dependent relaxation channels.

\wqx{The dark exciton and dark trion emit through their bright components, giving the PL intensities $I_{\rm dx}=|c_{\rm db}^{X}|^2\bar n_{\rm dx}\Gamma_{\rm b}$ and $I_{\rm dt}=|c_{\rm db}^{T}|^2\bar n_{\rm dt}\Gamma_{\rm t}$, where $\Gamma_{\rm b}$ and $\Gamma_{\rm t}$ are the radiative decay rates of the bright exciton and trion, respectively.}
Conversely, the emission from the bright one is reduced by the corresponding weight factor of bright state, $I_{\rm b}={|c^{X}_{\rm bb}|^2}\bar{n}_{\rm b}\Gamma_{\rm b}$ and $I_{\rm t}=|c^{T}_{\rm bb}|^2\bar{n}_{\rm  t}\Gamma_{\rm t}$. If the singlet state is included explicitly in the optical readout, its PL intensity is written as $I_{\rm s}=\wqx{{n}}_{\rm s}\Gamma_{\rm s}$. Using the steady state solutions of the rate equations [Eqs.~(\ref{rate})], we evaluate the steady state PL intensities of all relevant states. In the weak-mixing regime, $|c_{\rm db}|^2\propto B_\parallel^2$, \wqx{consistent} with the experimentally observed quadratic brightening of dark excitons and trions in monolayer WSe$_2$. 
The VP degree $\eta$ of a given excitonic state is defined as $\eta_{\rm v}$=$(I_{\rm v}-I_{\rm v}^\prime)/(I_{\rm v}+I_{\rm v}^\prime)$, where $I_{\rm v}$ ($I_{\rm v}^\prime$) is the PL intensity of excitonic state $\rm v$  in $K$ ($K^\prime$) valley. In the present model, ${\rm v}\in \{X_{\rm b}, X_{\rm dx}$, $T_{\rm t}$,  $T_{\rm t}$, $T_{\rm dt}\}$. Because the emission of dark state originates from the oscillator strength borrowed from the bright manifold, the field dependent of the PL generally reflects both the magnetic-field-induced change in the matrix element and the redistribution of the populations of steady states among the coupled bright and dark branches. \wqx{The SM shows the calculation of stationary populations and their conversion into PL intensities through the optical weights and bright state radiative rates. It also gives the definitions of valley polarization for individual emission branches and the combined bright trion emission.}
\section{RESULTS AND DISCUSSION}
\label{results}
In this work, we focus on the case of monolayer WSe$_2$. By presenting the system considered and all parameters used in our calculation, including the decay rates and material parameters, we  present our numerical results about the valley dynamics of the excitons and trions in the presence of the OP magnetic field, the IP magnetic field, and the tilted magnetic field, respectively. From the OP magnetic field to the IP case, we mainly discuss magnetic manipulation of polarization due to valley Zeeman splitting and demonstrate light emission directly from the inaccessible states. We further analyze the evolution of the PL intensity and VP with the tilt angle of the magnetic field, which controls the relative weights of the OP and IP components. Finally, we calculate the angle-dependent PL spectra to directly visualize the combined effects of valley splitting and magnetic brightening on bright and brightened dark excitonic states.  
\begin{figure}[btp]
\includegraphics[width=8.7cm]{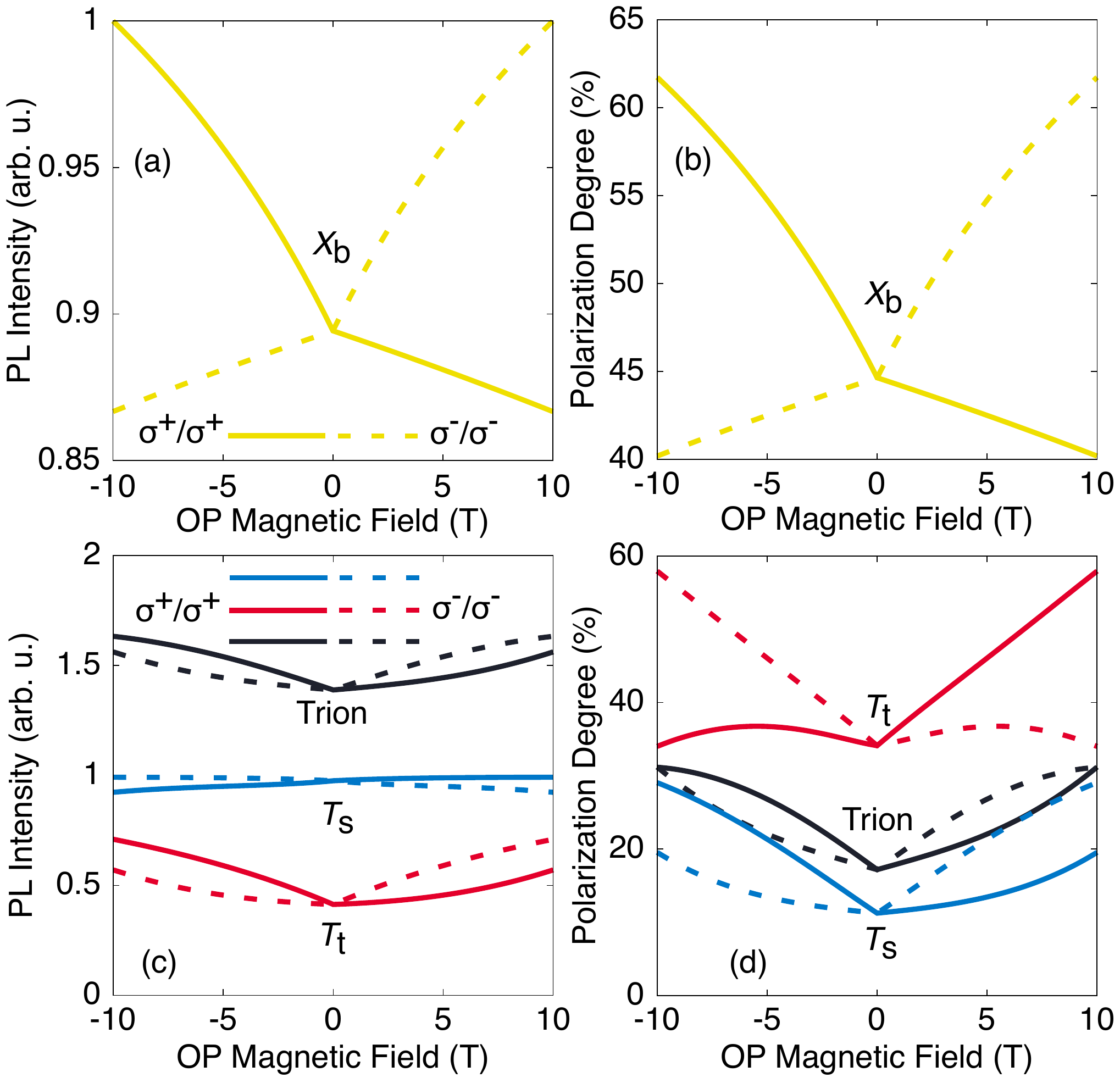}
\caption{(Color online) (a), (c) PL intensities of bright excitons $X  _{\rm b}$ and trions (singlet $T_{\rm s}$ and triplet $T_{\rm t}$ )  as functions of 
  OP magnetic field ($B=B_\bot$)  for both $\sigma^+$ and $\sigma^-$ excitations, with the detection being performed in co-polarized configurations, i.e.,  $\sigma^+$/$\sigma^+$ and  $\sigma^-$/$\sigma^-$.  The black (solid and dashed) lines refer to the total PL of $T_{\rm s}$ and $T_{\rm t}$. (b), (d) The corresponding VPs for excitons and trions versus OP magnetic field.}
\label{fig3}
\end{figure}
\subsection{System and relevant parameters}

We start by considering the formation of neutral excitons  after photogeneration at a rate $g\approx 1.87\times 10^{-6}$ nm$^{-2}$ps$^{-1}$.
The wavelength of the excitation laser is 400 nm with the light spot of about 1 $\mu$m~\cite{Zhang.2015,Zhang.2018}.  
The Gaussian pulse $P=P_0 {\rm exp}[-4 {\rm ln}(2)(t^2/\sigma^2)]$ is adopted with the duration time $\sigma=44$ ps and the excitation influence $P_0$.

\wqx{The energy splittings, $g$ factors, scattering rates, and radiative and nonradiative decay rates are summarized in Tables~\ref{tab:gfactors}--\ref{tab:intervalley_rates}.
The energy separations determine the thermal activation factors for transitions from lower to higher energy states, while the scattering and decay rates govern the redistribution and loss of populations.}
As intervalley scattering provides a major depolarization channel, the OP magnetic field can further influence the valley dynamics by modifying the intervalley scattering rates. Recently, the magnetic field dependence of VP in monolayer WSe$_2$ has been measured by polarization-resolved PL spectroscopy~\cite{Aivazian.2015}. Following this experimental observation, we extract the intervalley rates with the OP magnetic field by fitting the measured VP of excitons and trion under $\sigma^+$ excitation. 
The resulting intervalley scattering rates are written as the inverse of the fitted intervalley times,
\begin{align}
\Gamma_6^{-1}(B_\perp)
=
\begin{cases}
-0.01 B_\perp~{\rm ps\,T^{-1}} + 0.6~{\rm ps}, & B_\perp\geq 0,\\
-0.06 B_\perp~{\rm ps\,T^{-1}} + 0.6~{\rm ps}, & B_\perp<0,
\end{cases}
\label{Gamma_skx}
\end{align}
and
\begin{align}
\Gamma_8^{-1}(B_\perp)
=
\begin{cases}
-0.01 B_\perp~{\rm ps\,T^{-1}} + 0.6~{\rm ps}, & B_\perp\geq 0,\\
-0.14 B_\perp~{\rm ps\,T^{-1}} + 0.6~{\rm ps}, & B_\perp<0.
\end{cases}
\label{Gamma_st}
\end{align}

Here the valley scattering time ($\sim 0.6$ ps) at zero field  is extracted by fitting experimental data with our theory ~\cite{Singh.2016}. 
Due to the spin-valley locked band structure, in the case of $\sigma^-$ excitation, 
the B-field-dependence of the intervalley times take opposite slopes to those expressed in Eqs.~\eqref{Gamma_skx}-\eqref{Gamma_st} for $\sigma^+$ excitation.
\wqx{Intervalley scattering between trions of the same type, namely $T_{\rm s}\leftrightarrow T_{\rm s}^{\prime}$ and $T_{\rm t}\leftrightarrow T_{\rm t}^{\prime}$, requires both spin flips and large momentum transfer and is therefore comparatively slow.}

\subsection{Out-of-plane magnetic field}
For the $B=B_\perp$ case, the PL intensity of $X_{\rm b}$ decreases as the field strength changes from negative to positive as illustrated in Fig.~\ref{fig3}(a). This suppression originates from two effects. First, the OP Zeeman shift increases the bright-dark energy separation $\Delta_1$, which promotes relaxation from $X_{\rm b}$ to the lower lying dark state $X_{\rm dx}$ and reduces the $X_{\rm b}$ populations in the $K$ valley. Second, the field dependent intervalley scattering rate increases over the same field range, accelerating population transfer from $X_{\rm b}$ to $X_{\rm b}^\prime$. Both mechanisms reduce $n_{\rm b}$ in the optically pumped valley and therefore suppress its PL intensity. By time reversal symmetry, the response under $\sigma^+$ excitation at $B_\perp>0$ is mapped onto that under $\sigma^-$ excitation at $B_\perp <0$, leading to the characteristic X pattern in the PL intensity of the bright exciton. 

The corresponding VP of $X_{\rm b}$, shown in Fig.~\ref{fig3}(b), exhibits the same crossing behavior. For $\sigma^+$ excitation, the VP degree decreases as $B_\perp$ increases, reflecting the enhanced intervalley depolarization. 
When the intervalley scattering favors from $K$ valley to the $K^\prime$ valley, the population imbalance between two valleys is reduced, leading to the small VP. For the opposite field direction, the scattering process 6 is reversed, so the depolarization is weakened and the VP is enhanced.
The asymmetry between $B_\perp>0$ and $B_\perp<0$ thus arises from the field-dependent intervalley scattering process. 
Reversing either the magnetic field or the excitation helicity exchanges the role of the two valleys, which explains the crossing of VP curves in $\sigma^+$ and $\sigma^-$ excitations.

\begin{figure}[btp]
\includegraphics[width=8.7cm]{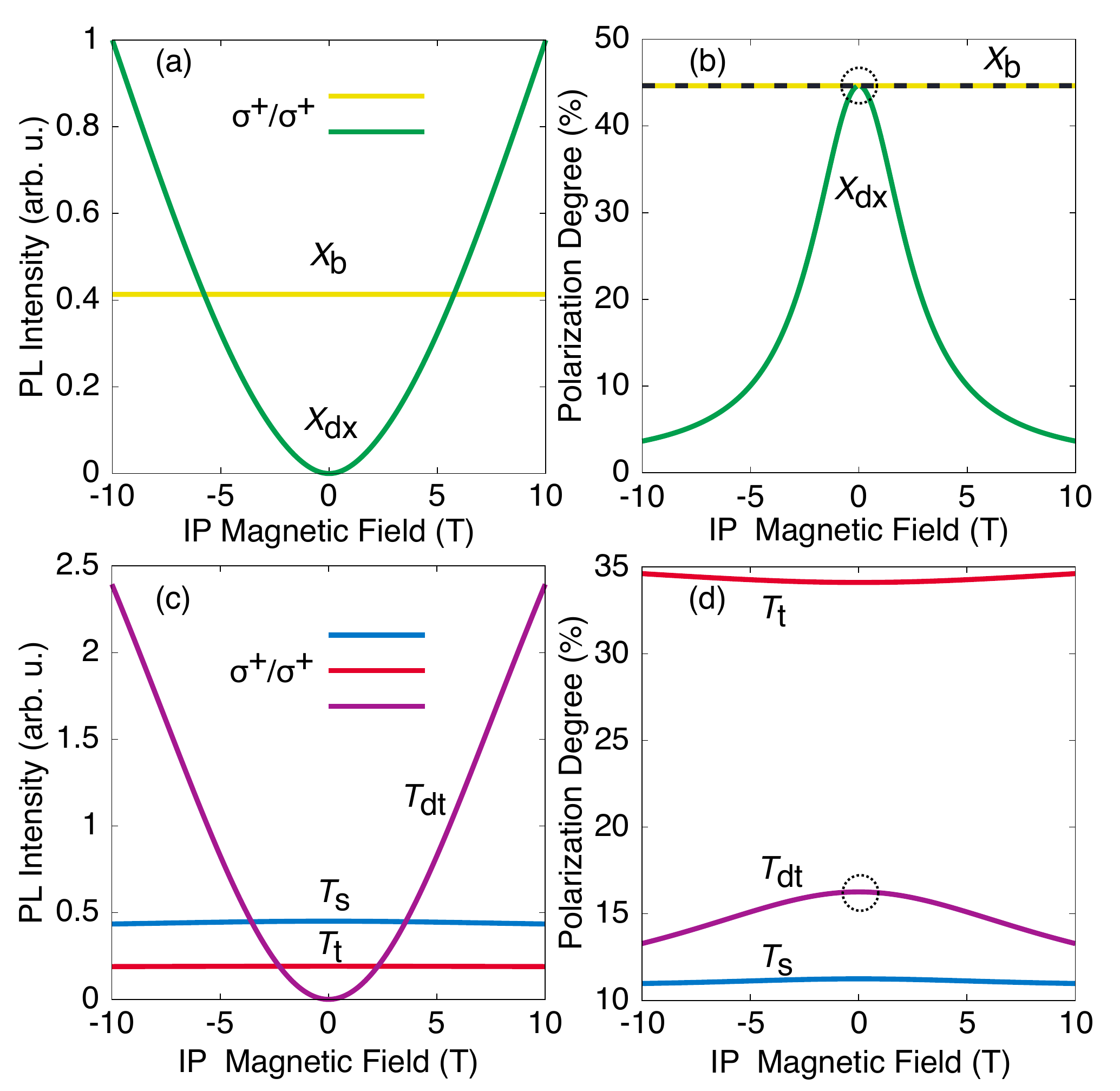}
\caption{(Color online) (a), (c) PL intensities of excitons (bright $X_{\rm b}$;  brightened dark $X_{\rm dx}$) and  trions (bright $T_{\rm s}$ and  $T_{\rm t}$; 
  brightened dark $T_{\rm dt}$ ) as functions of the IP magnetic field  under the  $\sigma^+$  excitation, with the detection performed in co-polarized configuration, i.e.,  $\sigma^+$/$\sigma^+$.
 (b), (d) The corresponding valley polarizations for excitons and trions against the IP magnetic field.
\wqx{The dotted black line denotes the case in which the intervalley scattering channel for the \textit{bright} component of $\bar{X}_{\mathrm{dx}}$ is switched off [see Fig.~\ref{fig2}]. At zero IP magnetic field strength, the PL intensities of $X_{\mathrm{dx}}$ and $T_{\mathrm{dt}}$ vanish, so their polarization degrees are undefined. The dotted circles in (b) and (d) mark the corresponding limiting values.} }
\label{fig4}
 \end{figure}

We next turn to the relevant responses for trion. The singlet and triplet trions, are often not resolved experimentally because their fine structure splitting originating from exchange energy of electrons is only 6 meV. Here, their individual contributions can be well separated in the present model. As shown in Fig.~\ref{fig3}(c), the singlet trion with lower energy has the larger steady population and hence the stronger PL intensity than the triplet trion. 
The PL intensity of singlet trion  also shows the X-shaped magnetic-field dependence. This behavior originates mainly from the intervalley singlet-triplet conversion between $T_{\rm s}$ and $T_{\rm t}^{\prime}$. As follows from Eqs.~\eqref{eq:13}-\eqref{eq:15}, the energy separation between these two branches increases with $B_\perp$ in the field range considered. Thus, even though the scattering prefactor of Eq.~\eqref{Gamma_st} becomes larger at stronger fields, the net $T_{\rm s}\to T_{\rm t}^{\prime}$ transfer remains strongly limited by the increasing thermal activation energy. The population loss from $T_{\rm s}$ is therefore reduced, allowing $n_{\rm s}$ to accumulate and improving the PL intensity of $T_{\rm s}$. At the same time, the reverse relaxation $T_{\rm t}^{\prime}\to T_{\rm s}$ becomes progressively more efficient, which depletes $n_{\rm t}^{\prime}$.
The triplet branch $T_{\rm t}$ is governed by the same singlet-triplet intervalley channel, but the relevant level pair is $T_{\rm s}^{\prime}$ and $T_{\rm t}$. Due to the spin-valley locked structure, the valley Zeeman shifts reduce their energy separation as increased $B_\perp$, so the thermally activated transfer $T_{\rm s}^{\prime}\to T_{\rm t}$ is gradually promoted. This channel favors the accumulation of $n_{\rm t}$ and the depletion of $n_{\rm s}^{\prime}$ when $B_\perp>0$. On the side of the negative field, however, the competing $T_{\rm t}\to T_{\rm s}^{\prime}$ relaxation responds more strongly to the magnetic field and dominates the population redistribution. As a result, $n_{\rm t}$ is reduced while $n_{\rm s}^{\prime}$ increases. The dominant transfer pathway therefore changes across $B_\perp=0$: $T_{\rm t}\to T_{\rm s}^{\prime}$ controls the negative-field response, whereas $T_{\rm s}^{\prime}\to T_{\rm t}$ becomes more important for positive fields. This change in the dominant population-transfer pathway leads to the V-shaped magnetic-field dependence of the PL intensity.

The valley polarizations of $T_{\rm s}$, $T_{\rm t}$, and their total emission are shown in Fig.~\ref{fig3}(d). Both trion branches exhibit the V-shaped dependence on $B_\perp$, but two curves are not identical because their populations are coupled through the asymmetric intervalley singlet-triplet conversion channel (process 8). In our model, this cross-branch intervalley relaxation is also the main depolarization pathway for trions, whereas intervalley scattering within the same trion species (processes 7 and 9) is strongly suppressed.  
The V-shaped VP response of the singlet and triplet trions follows directly from the population evolution discussed above for the PL intensity in Fig.~\ref{fig3}(c). For $B_\perp>0$, the valley Zeeman shift continuously enlarges the population imbalance between the two valleys for both trion branches. As a result, the intensity contrast between $T_{\rm s}$ and $T_{\rm s}^{\prime}$, as well as that between $T_{\rm t}$ and $T_{\rm t}^{\prime}$, increases with $B_\perp$, leading to the enhanced VP for both singlet and triplet trions.

For $B_\perp<0$, the behavior governed by the imbalance between the forward and reverse singlet-triplet intervalley transfer processes is more complicated. The  scattering processes $T_{\rm t}^{\prime}\to T_{\rm s}$ and $T_{\rm t}\to T_{\rm s}^{\prime}$ have the same rate in our model and increase in the same way as the field approaches zero from the negative side. Their reverse processes, however, are thermally activated and are affected oppositely by the valley Zeeman shift: the rate of $T_{\rm s}\to T_{\rm t}^{\prime}$ decreases, whereas that of $T_{\rm s}^{\prime}\to T_{\rm t}$ increases. The two reverse rates become equal only at $B_\perp=0$, where the energy of two valleys are degenerate. Therefore, throughout the region of the negative field, the rate of $T_{\rm s}^{\prime}\to T_{\rm t}$ remains smaller than that of $T_{\rm s}\to T_{\rm t}^{\prime}$. Consequently, when $B_\perp$ is swept from -10 T to 0 T, $n_{\rm s}$ increases more slowly than $n_{\rm s}^{\prime}$, while $n_{\rm t}^{\prime}$ decreases more slowly than $n_{\rm t}$. Both effects reduce the valley population contrast of the corresponding trion branch, and therefore the VPs of $T_{\rm s}$ and $T_{\rm t}$ decrease on the negative-field side.
The total trion VP under the OP magnetic field is determined by the combined emission from the singlet and triplet trion branches. When the PL emissions of $T_{\rm s}$ and $T_{\rm t}$ are summed, these asymmetries partially compensate each other, leading to a nearly symmetric V-shaped total trion VP, as shown in Fig.~\ref{fig3}(d). This result indicates that the VP of trion  observed  is governed by the coupled valley dynamics of the singlet and triplet trions, rather than by either branch alone, in agreement with the experimentally observed magnetic response of unresolved trion emission in monolayer WSe$_2$~\cite{Aivazian.2015}.

\begin{figure}[hbtp!]
\includegraphics[width=8.7cm]{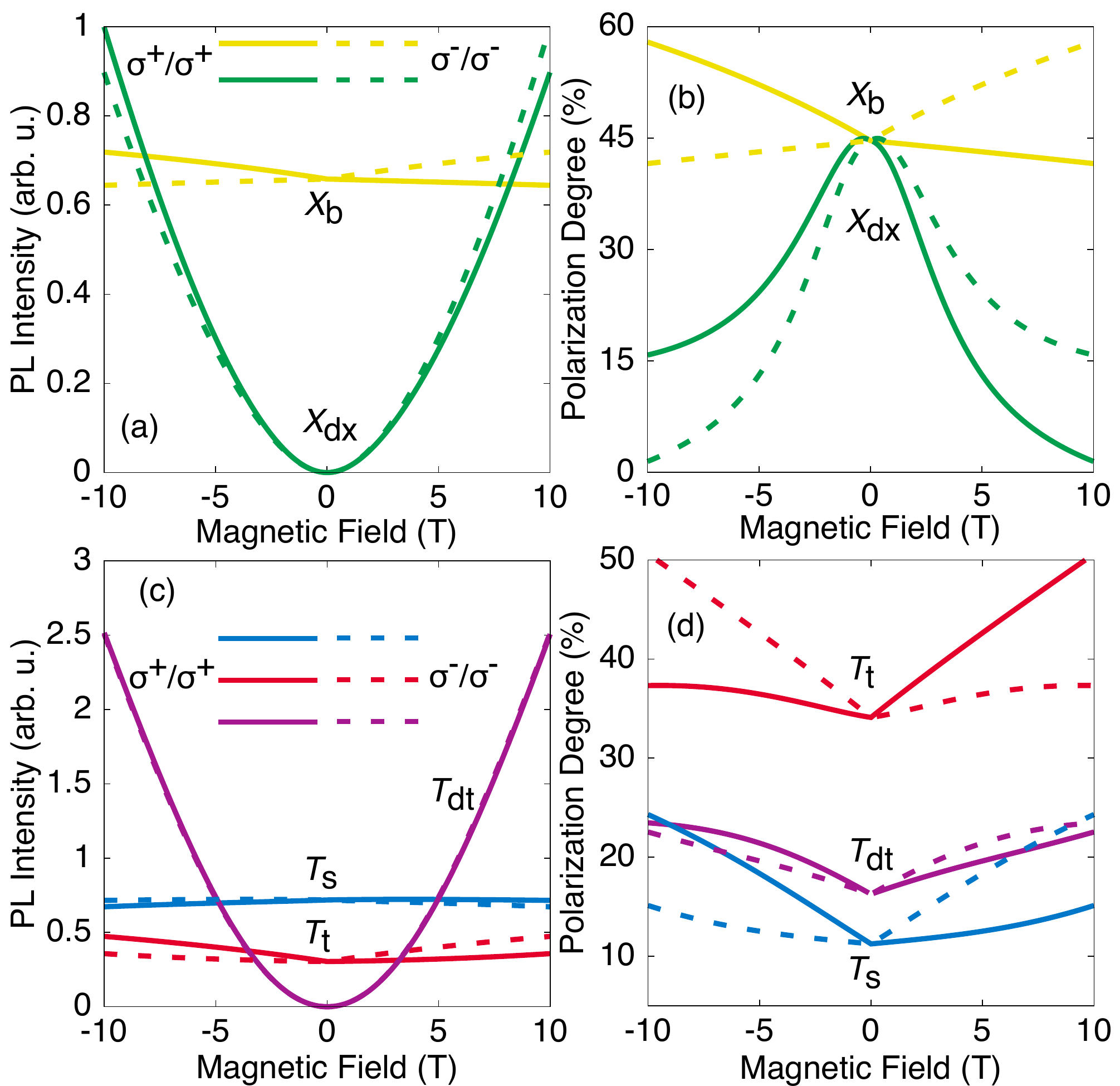}
\caption{(Color online) (a), (c) PL intensities of excitons and trions as functions of tilted magnetic field   with the tilt angle $\theta=\pi/4$ (i.e.,  $B_{\bot}=B_{\parallel}$),  for both $\sigma^+$ and $\sigma^-$ excitations.  The detection is performed in co-polarized configurations, i.e.,  $\sigma^+$/$\sigma^+$ and  $\sigma^-$/$\sigma^-$.  (b), (d) The corresponding valley polarization for excitons and trions versus  tilted magnetic fields.}
\label{fig5}
\end{figure}
  
\subsection{In-plane magnetic field}
\label{In-plane magnetic field}
 In this part, we show our results about the impact of the IP field on the optical response of the excitonic complex. 
Since the main effect of $B_{\parallel}$ is inducing the bright-dark mixture which enables the optical emission from the initially dark exciton or trion, in the following we concentrate on the $B_{\parallel}$-mediated PL intensities and VP degrees of both bright and brightened dark states.

In contrast to the situation of OP field, the PL intensities and VPs of $X_{\rm b}$, $T_{\rm s}$, and $T_{\rm t}$ become insensitive to the IP magnetic field due to the negligible energy shift of the bright states.
Fig.~\ref{fig4}\wqx{(a)} shows the PL intensities of bright exciton and brightened dark exciton as functions of $B_{\parallel}$. \wqx{The PL results for the $\sigma^-/\sigma^-$ and $\sigma^+/\sigma^+$ configurations essentially coincide, because the in-plane magnetic field lifts the valley degeneracy only negligibly. The $\sigma^-/\sigma^-$ results are therefore not shown.} Unlike the OP magnetic field case, the $X_{\rm b}$ emission does not exhibit the X-like pattern and remains only weakly dependent on the field. This behavior reflects the distinct role of the IP magnetic field: $B_\parallel$ mainly mixes the bright and dark spin configurations, but does not strongly modify the energy landscape or the population transfer between excitonic states. The observed PL intensity of $X_{\rm b}$ is therefore controlled primarily by the bright component of the dressed state [Eq.~\eqref{equation19}], $|c_{\rm bb}^{X}|^2\bar n_{\rm b}\Gamma_{\rm b}$. Since $|c_{\rm bb}^{X}|=1/\sqrt{1+(W^{X})^2}$, with $W^{X}=g_{\rm s}\mu_{\rm B}B_{\parallel}/(2\Delta_1)$, the bright-state weight decreases gradually with increasing $B_{\parallel}$, whereas $\bar n_{\rm b}$ is only weakly affected. As a result, the IP field slightly quenches the PL intensity of $X_{\rm b}$ by transferring part of its oscillator strength to the dark branch.

\wqx{By comparison, the emission of $X_{\rm dx}$ increases markedly with $|B_\parallel|$ and can even exceed that of $X_{\rm b}$.} This enhancement originates from the combined effect of magnetic brightening and population accumulation. Although the bright component is small, population accumulates in the dark exciton state and compensates for its reduced oscillator strength. The nearly quadratic increase of the PL intensity with $B_\parallel$, as shown in Fig.~\ref{fig4}(a) green solid line, is consistent with the experimental observation~\cite{Zhang.2017}. We also note that the mixing weights are independent with azimuthal angle of the IP magnetic field, reflecting the IP symmetry of the model.

The same mechanism also applies to the charged exciton branch, where IP magnetic field couples the bright triplet trion to the spin-forbidden dark trion in Eqs.~\eqref{dressed bss of triptrion}-\eqref{equation23}. \wqx{As shown in Fig.~\ref{fig4}(c), the $T_{\rm dt}$ emission increases approximately quadratically with $B_\parallel$, whereas the $T_{\rm t}$ emission changes only weakly. The calculated dark exciton and dark trion intensities quantitatively reproduce the measurements of Zhang \textit{et al.}~\cite{Zhang.2017} [green and purple dots in Fig.~\ref{fig1}(e)]. Notably, the emission of $T_{\rm dt}$ remains stronger than that of $X_{\rm dx}$ over the field range considered. The dark trion is populated through relaxation from both $T_{\rm s}$ and $T_{\rm t}$ [processes~4 and~5 in Fig.~\ref{fig2}], whereas the dark exciton is fed from $X_{\rm b}$ through process~1. For the parameters used here~\cite{Zhang.2017}, the two pathways feeding $T_{\rm dt}$ yield a higher steady state population and stronger emission than those of $X_{\rm dx}$, even after accounting for electron capture efficiencies. To examine how the relative emission intensities of the two dark states change with temperature, we also perform calculations at $B_\parallel=30~\mathrm{T}$, with  detailed results presented in the SM. At higher temperatures, the calculated dark trion PL intensity decreases with increasing temperature, in good agreement with the experimental trend. At low temperatures, however, the dark exciton emission initially increases in our calculations, whereas it decreases experimentally. This qualitative difference indicates that the treatment of temperature effects in the present model requires further improvement.}

Figures.~\ref{fig4}(b) and (d) display the VP degrees of the excitonic states as functions of $B_{\parallel}$. 
\wqx{At $B_\parallel=0$, there is no mixing between the bright and dark states, and the dark states have no emission through the magnetic brightening channel. Their valley polarization is therefore undefined because both valley emission intensities vanish. At zero IP magnetic field strength, the polarization degree of $X_{\rm dx}$ and $T_{\rm dt}$ is undefined, while the dark trion population remains continuous. The dotted circles in Fig.~\ref{fig4}(b) and (d) \wqx{mark} the limiting value of the polarization degree as the field strength approaches zero.}
The VP of $X_{\rm b}$ remains nearly unchanged over the field range -10-10 T. This is because $B_\parallel$ mainly \wqx{redistributes} the oscillator strength between the bright and dark branches, while leaving the population imbalance of bright excitons in the two valleys almost unaffected. By contrast, the VP of brightened dark exciton decreases rapidly with increasing $B_\parallel$, in sharp contrast to the enhancement of its PL intensity.
The reduction of the VP for the brightened dark exciton originates from the intervalley scattering channel (process 10 in Fig.~\ref{fig2}) opened by the IP magnetic field. In the absence of bright-dark mixing, the spin-forbidden dark excitons in the two valleys are effectively decoupled, so their valley polarization is preserved. Once the IP magnetic field is applied, each dark eigenstate acquires a finite bright-exciton component through magnetic mixing. While this bright component transfers oscillator strength to the dark state and enables its optical emission, it simultaneously inherits the intervalley scattering channel of the bright exciton. As the magnetic field increases, the weight of bright-state  $|c_{\rm db}^{\rm X}|^2$ grows continuously, leading to progressively stronger intervalley scattering between the mixed dark states and hence enhanced valley depolarization. Consequently, the VP of the brightened dark exciton decreases monotonically with $B_\parallel$. To verify this mechanism, we artificially switch off the intervalley scattering between the mixed dark states. As shown by the black dashed line in Fig.~\ref{fig4}(b), the VP then remains nearly independent of the magnetic field, confirming that the observed depolarization is entirely induced by the intervalley scattering  mediated by the bright component.
The behavior of the mixed trion branches $T_{\rm t}$ and $T_{\rm dt}$ closely parallel that of the neutral excitons, since both are governed by the same IP magnetic field induced hybridization mechanism. The singlet trion, however, remains the unmixed bright branch in the present model. Consequently, its PL and VP only show weak dependence on $B_\parallel$. This weak magnetic response arises because the redistribution channel involving $T_{\rm s}$ is the process 8, while the triplet branch itself is only weakly affected by $B_\parallel$. Thus, the singlet branch response is also nearly insensitive to the IP field. Finally, unlike the OP field case, the PL and VP under the purely IP field do not depend on the excitation helicity. This is because $B_\parallel$ mixes spin configuration without lifting the valley degeneracy, so that the responses under $\sigma^+$ and $\sigma^-$ excitations remain equivalent.


\begin{figure}[hbtp!]
\includegraphics[width=8.7cm]{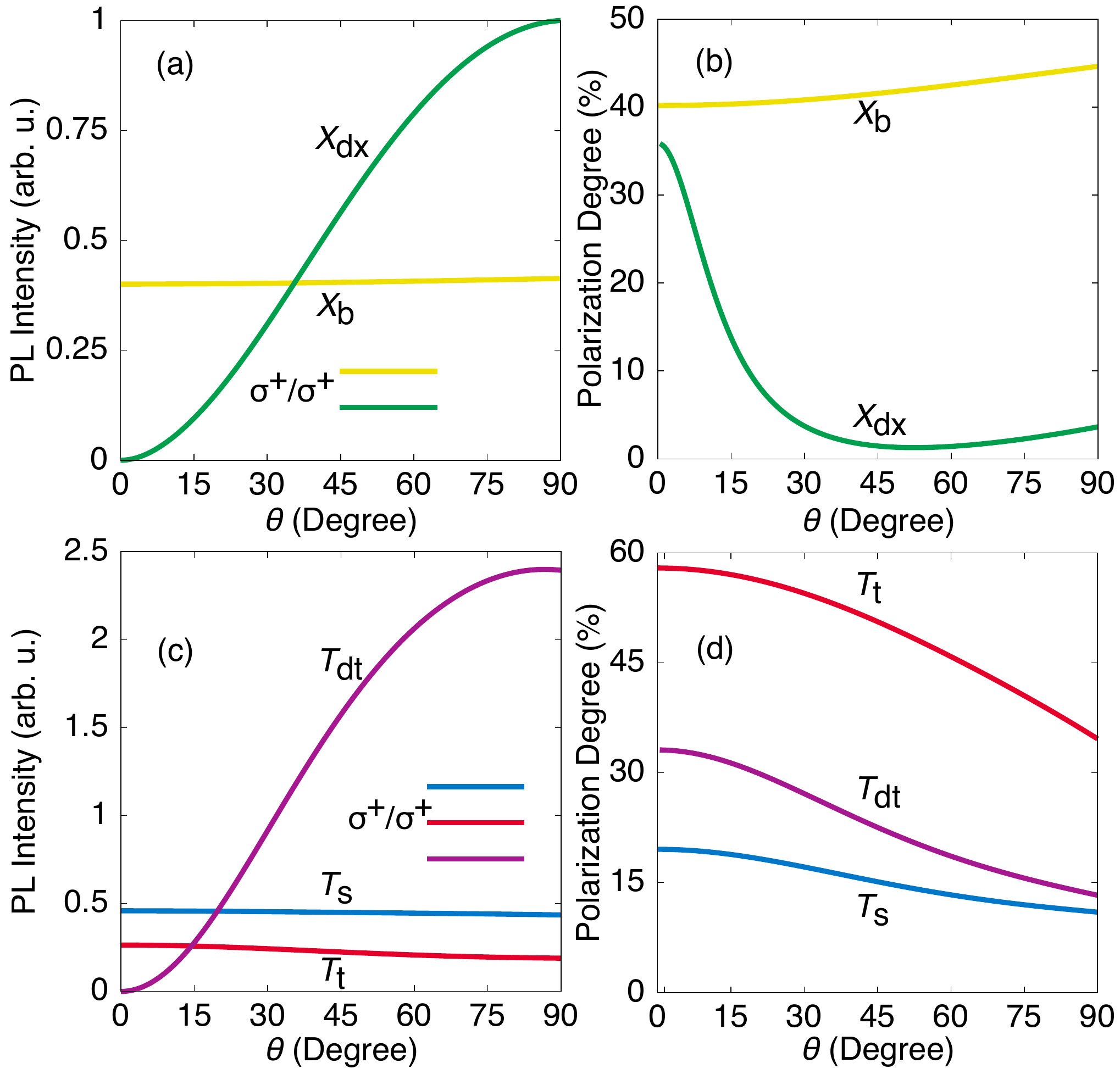}
\caption{(Color online) Tilt angle dependence of  PL intensities  of excitons ($X_{\rm b}$ and $X_{\rm dx}$) (a)  and trions ($T_{\rm t}$, $T_{\rm s}$, and $T_{\rm dt}$)  (c)  under $\sigma^+$  excitation at $B=10$ T.
  The detection is performed in the co-polarized configuration with  $\sigma^+$/$\sigma^+$.
   The corresponding valley polarizations of excitons (b) and trions (d) versus tilt angle of magnetic field. 
  }
\label{fig6}
\end{figure}

\subsection{Tilted magnetic field}

We now turn to the combined action of the OP and IP components, $B_\perp=B\cos\theta$ and $B_\parallel=B\sin\theta$, corresponding to the tilted magnetic field. This configuration allows the valley Zeenman effect and magnetic brightening to act simultaneously on the optical emission and valley dynamics of the quasiparticles discussed above. We first consider the representative tilt angle of $\theta=\pi/4$, for which $B_\parallel=B_\perp$. Figs.~\ref{fig5}(a) and (b) show the PL intensities and VPs of $X_{\rm b}$ and brightened $X_{\rm dx}$ as functions of total magnetic field, under $\sigma^+$ and $\sigma^-$ excitation/detection configurations. 
Both the PL intensity and VP recover the X-like field dependence, similar to the response in OP field shown in Fig.~\ref{fig3}. This feature originates from the $B_\perp$ component, which lifts the valley degeneracy and reverses the relative valley alignment when the magnetic field changes sign. The magnitude of the PL intensity of $X_{\rm b}$, however, is reduced compared to the purely OP field case. The reduction is caused by the $B_\parallel$ component, which hybridizes $|X_{\rm b}\rangle$ with $|X_{\rm dx}\rangle$ and transfers part of the oscillator strength of $X_{\rm b}$ to the dark branch. For $X_{\rm dx}$, the PL intensity is mainly governed by magnetic brightening through $B_\parallel$, and therefore follows the same overall trend as in the purely IP field case. 
The helicity independence found for the purely IP magnetic field is lost in the tilted geometry. Although $B_\parallel$ still controls the bright-dark hybridization, the finite $B_\perp$ component makes the two circularly polarized configurations no longer equivalent. This effect is more visible in the VP than in the PL intensity. The PL is governed by the total radiative weight of the dressed states, so its helicity dependence remains relatively weak. In contrast, the VP directly compares the emissions from the two valleys and is therefore highly sensitive to even a small helicity-dependent redistribution of population. This explains why the calculated VP exhibits a stronger magnetic-field dependence than the corresponding PL intensity.

Figures~\ref{fig5}(c) and (d) show the PL intensities and VPs of the trion states under a tilted magnetic field. The bright singlet and triplet trions, $T_{\rm s}$ and $T_{\rm t}$, recover the X- or V-like field dependence observed in the purely OP field case, indicating that their valley dynamics are still mainly dictated by the $B_{\perp}$ controlled singlet-triplet intervalley relaxation. The IP component does not qualitatively change this relaxation pathway, but only weakly modifies the optical weight of the bright trion branches through bright-dark mixing.
The dark trion $T_{\rm dt}$ shows a more distinctive response. In the absence of $B_{\perp}$, $B_{\parallel}$ only brightens $T_{\rm dt}$ by admixing the bright triplet component, leading to enhanced PL but a reduced VP. Once a finite $B_{\perp}$ is present, the bright component carried by $T_{\rm dt}$ also inherits the valley-selective intervalley relaxation of $T_{\rm t}$. As a result, the VP of the brightened dark trion no longer follows the simple depolarization trend of the purely IP-field case, but instead develops a clear V-like magnetic response. This contrast shows that $B_{\parallel}$ mainly controls the optical visibility of $T_{\rm dt}$, whereas $B_{\perp}$ determines how its population is redistributed between the two valleys. 

To obtain a more complete picture of the combined roles of $B_{\parallel}$ and $B_{\perp}$, we further vary the tilt angle $\theta$ at a fixed magnetic field strength of $B=10~{\rm T}$. With our convention, increasing $\theta$ enhances the IP component and reduces the OP component. Fig.~\ref{fig6} summarizes the resulting PL intensities and VPs of the relevant exciton and trion states.
The most pronounced angular dependence appears in the dark branches. As $\theta$ increases, the spin-flip weights of the mixed dark states, $X_{\rm dx}$ and $T_{\rm dt}$, grow with $B_{\parallel}$. Their PL intensities therefore increase markedly, as shown in Figs.~\ref{fig6}(a) and (c). By contrast, the bright states $X_{\rm b}$ and $T_{\rm t}$ vary only weakly with $\theta$. Their emission is mainly determined by the product of the bright state population and the spin-conserving weight, and these quantities change only moderately over the angle range considered. Thus, changing the field direction primarily turns on the dark state emission rather than strongly modifying PL intensity of the bright state.
The angular dependence of the VP, shown in Fig.~\ref{fig6}(b) and (d), reflects a different balance. Increasing $\theta$ weakens the OP component, and hence reduces the valley selective energy shift that drives the energetic imbalance between two valleys. At the same time, the growing IP component brightens both dark branches, increasing their total emission and further diluting the relative valley contrast. As a result, the VPs of the brightened dark exciton and dark trion decrease with increasing $\theta$. The bright exciton is less affected, but its VP remains smaller than in the purely OP field limit because the effective $B_{\perp}$ component is reduced. For the singlet trion $T_{\rm s}$, both PL and VP are nearly insensitive to $\theta$, since this state remains an unmixed bright trion branch and is not directly brightened by $B_{\parallel}$.

\begin{figure}[hbtp!]
\includegraphics[width=8cm]{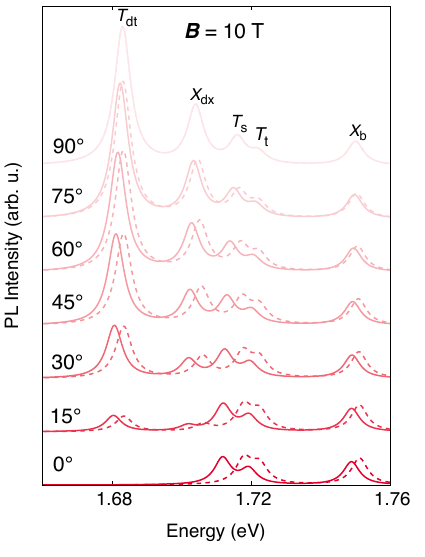}
\caption{(Color online) \wqx{Excitonic PL spectra of  monolayer $\rm {WSe}_2$ at T = 30 K  subjected to magnetic fields of $B=10$ T under different values of tilt angles $\theta$. 
  The solid (dashed) lines refer to the cases of $\sigma^+$/$\sigma^+$  and $\sigma^-$/$\sigma^-$.}}
\label{fig7}
\end{figure}

Finally, we examine the excitonic PL spectra of monolayer WSe$_2$ at a fixed magnetic-field strength of B=10  T for different tilt angles, as shown in Fig.~\ref{fig7}.  The total emission spectrum is constructed by summing the Lorentzian contributions from $X_{\rm b}$, $X_{\rm dx}$, $T_{\rm s}$, $T_{\rm t}$, and $T_{\rm dt}$. \wqx{For simplicity, the same broadening parameter $\gamma=5~\mathrm{meV}$ is used for all excitonic states, although their linewidths generally differ.} The evolution of the spectra provides a direct visualization of the distinct roles played by the OP and IP magnetic-field components.
At $\theta=0$, the field is purely OP, and no dark-state peaks appear because bright-dark mixing is absent. In this limit, the valley Zeeman effect produces a clear energy separation between the spectra under $\sigma^{+}$ and $\sigma^{-}$ excitation, as represented by the solid and dashed curves. As $\theta$ increases from 0 to $\pi/2$, the OP component $B_\perp=B\cos\theta$ gradually decreases. Consequently, the Zeeman shifts of the emission peaks are progressively reduced, and the spectral separation between the $K$-valley response under $\sigma^{+}$ excitation and the $K^\prime$-valley response under $\sigma^{-}$ excitation continuously decreases. In the purely IP-field limit, $\theta=\pi/2$, $B_\perp$ vanishes, so the valley Zeeman splitting disappears and the two circularly polarized spectra become degenerate.
At the same time, the IP component $B_{\parallel}=B\sin\theta$ increases with $\theta$, enhancing the $X_{\rm b}$-$X_{\rm dx}$ and $T_{\rm t}$-$T_{\rm dt}$ hybridizations and transferring oscillator strength to the spin-forbidden branches. The dark-exciton and dark-trion peaks therefore gradually emerge and become most pronounced near $\theta=\pi/2$, where the magnetic brightening is strongest. For intermediate tilt angles, both the bright and brightened dark peaks exhibit distinct energy separations between the $\sigma^{+}$- and $\sigma^{-}$-excited spectra. Interestingly, the magnitude of this helicity-dependent splitting strongly depends on the excitonic species. For the neutral excitons, the splitting of the brightened dark-exciton peak is considerably larger than that of the bright-exciton peak. By contrast, the trion shows the opposite tendency, with the bright-trion emission exhibiting a larger splitting than the brightened dark-trion emission. This contrasting behavior originates from the singlet-triplet fine structure of the trion manifold, which modifies the magnetic-field dependence of the corresponding transition energies relative to that of the neutral excitons.
These angle-dependent spectra therefore reveal three complementary effects of the tilted magnetic field: the progressive suppression of valley Zeeman splitting with decreasing $B_\perp$, the continuous magnetic brightening of dark excitonic states with increasing $B_{\parallel}$, and the distinct helicity-dependent peak splittings of neutral and charged excitonic complexes.

\section{Concluding remarks}
\label{conclusion}
We have developed a unified theoretical framework that simultaneously describes the magneto-optical response and valley dynamics of neutral excitons and charged trions in monolayer WSe$_2$ under magnetic fields of arbitrary orientation. Particular attention has been devoted to the dark trion, whose additional charge and singlet-triplet fine structure give rise to additional relaxation and bright-dark coupling channels beyond those of the neutral dark exciton. By combining the valley Zeeman effect,
field-induced bright-dark hybridization, and coupled population dynamics involving radiative recombination and intra- and intervalley relaxation, our theory treats bright and dark neutral and charged excitonic states within the same framework. \wqx{The framework can be extended to other semiconducting monolayer TMDs by adapting the exciton and trion configurations, energy separations, magnetic parameters, and scattering and decay rates. For materials with a different ordering of bright and dark states, the relaxation pathways and thermal activation factors must be adjusted accordingly.}

We find that the OP field produces qualitatively distinct magnetic responses for neutral excitons and trions, leading to the characteristic X-shaped and V-shaped dependences of their PL intensities and VPs, respectively. The IP field hybridizes the bright and dark neutral excitons and couples the bright triplet
trion to the dark trion, resulting in the simultaneous magnetic brightening of the neutral dark exciton and the dark trion, while the bright singlet trion remains uncoupled. The resulting
bright-state admixture not only activates dark-state emission but also introduces intervalley relaxation pathways into the brightened dark states, thereby linking magnetic brightening to valley depolarization. Under a tilted magnetic field, the IP component primarily controls the optical visibility and intervalley relaxation of the dark
states, whereas the OP component controls their valley energy splitting and population imbalance. The interplay of these two effects produces pronounced helicity-, angle-, and state-dependent
PL and VP responses that are absent in either the pure Faraday or Voigt geometry. 
Our results establish a unified theoretical picture of the simultaneous magnetic brightening and coupled
magneto-valley dynamics of dark excitons and trions in monolayer WSe$_2$, providing a practical framework for controlling their optical emission and valley polarization in valleytronic and spintronic applications. 
\wqx{This treatment may also be useful for studying the population control and optical detection of dark exciton condensates~\cite{2024.Wang,2026.Chen}. Extending the framework to include exciton interactions, coherence, and momentum-dependent dispersion could further help explore how magnetic fields influence relaxation and emission in systems hosting roton-like exciton states~\cite{2025.Chen}.}

\begin{acknowledgments}
This work was supported by the National Natural Science Foundation of China (Grants No. 12274256 and No. 11874236) and the Major Basic Program of Natural Science Foundation of Shandong Province (Grant No. ZR2021ZD01).
\end{acknowledgments}


\begin{thebibliography}{79}%
\makeatletter
\providecommand \@ifxundefined [1]{%
 \@ifx{#1\undefined}
}%
\providecommand \@ifnum [1]{%
 \ifnum #1\expandafter \@firstoftwo
 \else \expandafter \@secondoftwo
 \fi
}%
\providecommand \@ifx [1]{%
 \ifx #1\expandafter \@firstoftwo
 \else \expandafter \@secondoftwo
 \fi
}%
\providecommand \natexlab [1]{#1}%
\providecommand \enquote  [1]{``#1''}%
\providecommand \bibnamefont  [1]{#1}%
\providecommand \bibfnamefont [1]{#1}%
\providecommand \citenamefont [1]{#1}%
\providecommand \href@noop [0]{\@secondoftwo}%
\providecommand \href [0]{\begingroup \@sanitize@url \@href}%
\providecommand \@href[1]{\@@startlink{#1}\@@href}%
\providecommand \@@href[1]{\endgroup#1\@@endlink}%
\providecommand \@sanitize@url [0]{\catcode `\\12\catcode `\$12\catcode
  `\&12\catcode `\#12\catcode `\^12\catcode `\_12\catcode `\%12\relax}%
\providecommand \@@startlink[1]{}%
\providecommand \@@endlink[0]{}%
\providecommand \url  [0]{\begingroup\@sanitize@url \@url }%
\providecommand \@url [1]{\endgroup\@href {#1}{\urlprefix }}%
\providecommand \urlprefix  [0]{URL }%
\providecommand \Eprint [0]{\href }%
\providecommand \doibase [0]{https://doi.org/}%
\providecommand \selectlanguage [0]{\@gobble}%
\providecommand \bibinfo  [0]{\@secondoftwo}%
\providecommand \bibfield  [0]{\@secondoftwo}%
\providecommand \translation [1]{[#1]}%
\providecommand \BibitemOpen [0]{}%
\providecommand \bibitemStop [0]{}%
\providecommand \bibitemNoStop [0]{.\EOS\space}%
\providecommand \EOS [0]{\spacefactor3000\relax}%
\providecommand \BibitemShut  [1]{\csname bibitem#1\endcsname}%
\let\auto@bib@innerbib\@empty
\bibitem [{\citenamefont {Jones}\ \emph {et~al.}(2013)\citenamefont {Jones},
  \citenamefont {Yu}, \citenamefont {Ghimire}, \citenamefont {Wu},
  \citenamefont {Aivazian}, \citenamefont {Ross}, \citenamefont {Zhao},
  \citenamefont {Yan}, \citenamefont {Mandrus}, \citenamefont {Xiao},
  \citenamefont {Yao},\ and\ \citenamefont {Xu}}]{Jones.2013}%
  \BibitemOpen
  \bibfield  {author} {\bibinfo {author} {\bibfnamefont {A.~M.}\ \bibnamefont
  {Jones}}, \bibinfo {author} {\bibfnamefont {H.}~\bibnamefont {Yu}}, \bibinfo
  {author} {\bibfnamefont {N.~J.}\ \bibnamefont {Ghimire}}, \bibinfo {author}
  {\bibfnamefont {S.}~\bibnamefont {Wu}}, \bibinfo {author} {\bibfnamefont
  {G.}~\bibnamefont {Aivazian}}, \bibinfo {author} {\bibfnamefont {J.~S.}\
  \bibnamefont {Ross}}, \bibinfo {author} {\bibfnamefont {B.}~\bibnamefont
  {Zhao}}, \bibinfo {author} {\bibfnamefont {J.}~\bibnamefont {Yan}}, \bibinfo
  {author} {\bibfnamefont {D.~G.}\ \bibnamefont {Mandrus}}, \bibinfo {author}
  {\bibfnamefont {D.}~\bibnamefont {Xiao}}, \bibinfo {author} {\bibfnamefont
  {W.}~\bibnamefont {Yao}},\ and\ \bibinfo {author} {\bibfnamefont
  {X.}~\bibnamefont {Xu}},\ }\bibfield  {title} {\bibinfo {title} {Optical
  generation of excitonic valley coherence in monolayer {WSe$_2$}},\ }\href
  {https://doi.org/10.1038/nnano.2013.151} {\bibfield  {journal} {\bibinfo
  {journal} {Nat. Nanotechnol.}\ }\textbf {\bibinfo {volume} {8}},\ \bibinfo
  {pages} {634} (\bibinfo {year} {2013})}\BibitemShut {NoStop}%
\bibitem [{\citenamefont {Srivastava}\ \emph {et~al.}(2015)\citenamefont
  {Srivastava}, \citenamefont {Sidler}, \citenamefont {Allain}, \citenamefont
  {Lembke}, \citenamefont {Kis},\ and\ \citenamefont
  {Imamo{\u{g}}lu}}]{2015.Srivastava}%
  \BibitemOpen
  \bibfield  {author} {\bibinfo {author} {\bibfnamefont {A.}~\bibnamefont
  {Srivastava}}, \bibinfo {author} {\bibfnamefont {M.}~\bibnamefont {Sidler}},
  \bibinfo {author} {\bibfnamefont {A.~V.}\ \bibnamefont {Allain}}, \bibinfo
  {author} {\bibfnamefont {D.~S.}\ \bibnamefont {Lembke}}, \bibinfo {author}
  {\bibfnamefont {A.}~\bibnamefont {Kis}},\ and\ \bibinfo {author}
  {\bibfnamefont {A.}~\bibnamefont {Imamo{\u{g}}lu}},\ }\bibfield  {title}
  {\bibinfo {title} {Valley zeeman effect in elementary optical excitations of
  monolayer {WSe$_2$}},\ }\href {https://doi.org/10.1038/nphys3203} {\bibfield
  {journal} {\bibinfo  {journal} {Nat. Phys.}\ }\textbf {\bibinfo {volume}
  {11}},\ \bibinfo {pages} {141} (\bibinfo {year} {2015})}\BibitemShut
  {NoStop}%
\bibitem [{\citenamefont {Aivazian}\ \emph {et~al.}(2015)\citenamefont
  {Aivazian}, \citenamefont {Gong}, \citenamefont {Jones}, \citenamefont {Chu},
  \citenamefont {Yan}, \citenamefont {Mandrus}, \citenamefont {Zhang},
  \citenamefont {Cobden}, \citenamefont {Yao},\ and\ \citenamefont
  {Xu}}]{Aivazian.2015}%
  \BibitemOpen
  \bibfield  {author} {\bibinfo {author} {\bibfnamefont {G.}~\bibnamefont
  {Aivazian}}, \bibinfo {author} {\bibfnamefont {Z.}~\bibnamefont {Gong}},
  \bibinfo {author} {\bibfnamefont {A.~M.}\ \bibnamefont {Jones}}, \bibinfo
  {author} {\bibfnamefont {R.-L.}\ \bibnamefont {Chu}}, \bibinfo {author}
  {\bibfnamefont {J.}~\bibnamefont {Yan}}, \bibinfo {author} {\bibfnamefont
  {D.~G.}\ \bibnamefont {Mandrus}}, \bibinfo {author} {\bibfnamefont
  {C.}~\bibnamefont {Zhang}}, \bibinfo {author} {\bibfnamefont
  {D.}~\bibnamefont {Cobden}}, \bibinfo {author} {\bibfnamefont
  {W.}~\bibnamefont {Yao}},\ and\ \bibinfo {author} {\bibfnamefont
  {X.}~\bibnamefont {Xu}},\ }\bibfield  {title} {\bibinfo {title} {Magnetic
  control of valley pseudospin in monolayer {WSe$_2$}},\ }\href
  {https://doi.org/10.1038/nphys3201} {\bibfield  {journal} {\bibinfo
  {journal} {Nat. Phys.}\ }\textbf {\bibinfo {volume} {11}},\ \bibinfo {pages}
  {148} (\bibinfo {year} {2015})}\BibitemShut {NoStop}%
\bibitem [{\citenamefont {Tonndorf}\ \emph {et~al.}(2013)\citenamefont
  {Tonndorf}, \citenamefont {Schmidt}, \citenamefont {Bottger}, \citenamefont
  {Zhang}, \citenamefont {Borner}, \citenamefont {Liebig}, \citenamefont
  {Albrecht}, \citenamefont {Kloc}, \citenamefont {Gordan}, \citenamefont
  {Zahn}, \citenamefont {Michaelis~de Vasconcellos},\ and\ \citenamefont
  {Bratschitsch}}]{2013.Tonndorf}%
  \BibitemOpen
  \bibfield  {author} {\bibinfo {author} {\bibfnamefont {P.}~\bibnamefont
  {Tonndorf}}, \bibinfo {author} {\bibfnamefont {R.}~\bibnamefont {Schmidt}},
  \bibinfo {author} {\bibfnamefont {P.}~\bibnamefont {Bottger}}, \bibinfo
  {author} {\bibfnamefont {X.}~\bibnamefont {Zhang}}, \bibinfo {author}
  {\bibfnamefont {J.}~\bibnamefont {Borner}}, \bibinfo {author} {\bibfnamefont
  {A.}~\bibnamefont {Liebig}}, \bibinfo {author} {\bibfnamefont
  {M.}~\bibnamefont {Albrecht}}, \bibinfo {author} {\bibfnamefont
  {C.}~\bibnamefont {Kloc}}, \bibinfo {author} {\bibfnamefont {O.}~\bibnamefont
  {Gordan}}, \bibinfo {author} {\bibfnamefont {D.~R.}\ \bibnamefont {Zahn}},
  \bibinfo {author} {\bibfnamefont {S.}~\bibnamefont {Michaelis~de
  Vasconcellos}},\ and\ \bibinfo {author} {\bibfnamefont {R.}~\bibnamefont
  {Bratschitsch}},\ }\bibfield  {title} {\bibinfo {title} {Photoluminescence
  emission and raman response of monolayer {MoS$_2$}, {MoSe$_2$}, and
  {WSe$_2$}},\ }\href {https://doi.org/10.1364/OE.21.004908} {\bibfield
  {journal} {\bibinfo  {journal} {Opt. Express}\ }\textbf {\bibinfo {volume}
  {21}},\ \bibinfo {pages} {4908} (\bibinfo {year} {2013})}\BibitemShut
  {NoStop}%
\bibitem [{\citenamefont {Cong}\ \emph
  {et~al.}(2023{\natexlab{a}})\citenamefont {Cong}, \citenamefont {Mohammadi},
  \citenamefont {Zheng}, \citenamefont {Watanabe}, \citenamefont {Taniguchi},
  \citenamefont {Rhodes},\ and\ \citenamefont {Zhang}}]{2023.Cong}%
  \BibitemOpen
  \bibfield  {author} {\bibinfo {author} {\bibfnamefont {X.}~\bibnamefont
  {Cong}}, \bibinfo {author} {\bibfnamefont {P.~A.}\ \bibnamefont {Mohammadi}},
  \bibinfo {author} {\bibfnamefont {M.}~\bibnamefont {Zheng}}, \bibinfo
  {author} {\bibfnamefont {K.}~\bibnamefont {Watanabe}}, \bibinfo {author}
  {\bibfnamefont {T.}~\bibnamefont {Taniguchi}}, \bibinfo {author}
  {\bibfnamefont {D.}~\bibnamefont {Rhodes}},\ and\ \bibinfo {author}
  {\bibfnamefont {X.~X.}\ \bibnamefont {Zhang}},\ }\bibfield  {title} {\bibinfo
  {title} {Interplay of valley polarized dark trion and dark exciton-polaron in
  monolayer {WSe$_2$}},\ }\href {https://doi.org/10.1038/s41467-023-41475-4}
  {\bibfield  {journal} {\bibinfo  {journal} {Nat. Commun.}\ }\textbf {\bibinfo
  {volume} {14}},\ \bibinfo {pages} {5657} (\bibinfo {year}
  {2023}{\natexlab{a}})}\BibitemShut {NoStop}%
\bibitem [{\citenamefont {Wu}\ \emph {et~al.}(2015)\citenamefont {Wu},
  \citenamefont {Qu},\ and\ \citenamefont {MacDonald}}]{Wu.2015}%
  \BibitemOpen
  \bibfield  {author} {\bibinfo {author} {\bibfnamefont {F.}~\bibnamefont
  {Wu}}, \bibinfo {author} {\bibfnamefont {F.}~\bibnamefont {Qu}},\ and\
  \bibinfo {author} {\bibfnamefont {A.~H.}\ \bibnamefont {MacDonald}},\
  }\bibfield  {title} {\bibinfo {title} {Exciton band structure of monolayer
  {MoS$_2$}},\ }\href {https://doi.org/10.1103/PhysRevB.91.075310} {\bibfield
  {journal} {\bibinfo  {journal} {Phys. Rev. B}\ }\textbf {\bibinfo {volume}
  {91}},\ \bibinfo {pages} {075310} (\bibinfo {year} {2015})}\BibitemShut
  {NoStop}%
\bibitem [{\citenamefont {Mak}\ \emph {et~al.}(2014)\citenamefont {Mak},
  \citenamefont {McGill}, \citenamefont {Park},\ and\ \citenamefont
  {McEuen}}]{Mak.2014}%
  \BibitemOpen
  \bibfield  {author} {\bibinfo {author} {\bibfnamefont {K.~F.}\ \bibnamefont
  {Mak}}, \bibinfo {author} {\bibfnamefont {K.~L.}\ \bibnamefont {McGill}},
  \bibinfo {author} {\bibfnamefont {J.}~\bibnamefont {Park}},\ and\ \bibinfo
  {author} {\bibfnamefont {P.~L.}\ \bibnamefont {McEuen}},\ }\bibfield  {title}
  {\bibinfo {title} {Valleytronics. the valley hall effect in {MoS$_2$}
  transistors},\ }\href {https://doi.org/10.1126/science.1250140} {\bibfield
  {journal} {\bibinfo  {journal} {Science}\ }\textbf {\bibinfo {volume}
  {344}},\ \bibinfo {pages} {1489} (\bibinfo {year} {2014})}\BibitemShut
  {NoStop}%
\bibitem [{\citenamefont {Qu}\ \emph {et~al.}(2017)\citenamefont {Qu},
  \citenamefont {Dias}, \citenamefont {Fu}, \citenamefont {Villegas-Lelovsky},\
  and\ \citenamefont {Azevedo}}]{Qu.2017}%
  \BibitemOpen
  \bibfield  {author} {\bibinfo {author} {\bibfnamefont {F.}~\bibnamefont
  {Qu}}, \bibinfo {author} {\bibfnamefont {A.~C.}\ \bibnamefont {Dias}},
  \bibinfo {author} {\bibfnamefont {J.}~\bibnamefont {Fu}}, \bibinfo {author}
  {\bibfnamefont {L.}~\bibnamefont {Villegas-Lelovsky}},\ and\ \bibinfo
  {author} {\bibfnamefont {D.~L.}\ \bibnamefont {Azevedo}},\ }\bibfield
  {title} {\bibinfo {title} {Tunable spin and valley dependent magneto-optical
  absorption in molybdenum disulfide quantum dots},\ }\href
  {https://doi.org/10.1038/srep41044} {\bibfield  {journal} {\bibinfo
  {journal} {Sci. Rep.}\ }\textbf {\bibinfo {volume} {7}},\ \bibinfo {pages}
  {41044} (\bibinfo {year} {2017})}\BibitemShut {NoStop}%
\bibitem [{\citenamefont {Mak}\ \emph {et~al.}(2010)\citenamefont {Mak},
  \citenamefont {Lee}, \citenamefont {Hone}, \citenamefont {Shan},\ and\
  \citenamefont {Heinz}}]{2010.Mak}%
  \BibitemOpen
  \bibfield  {author} {\bibinfo {author} {\bibfnamefont {K.~F.}\ \bibnamefont
  {Mak}}, \bibinfo {author} {\bibfnamefont {C.}~\bibnamefont {Lee}}, \bibinfo
  {author} {\bibfnamefont {J.}~\bibnamefont {Hone}}, \bibinfo {author}
  {\bibfnamefont {J.}~\bibnamefont {Shan}},\ and\ \bibinfo {author}
  {\bibfnamefont {T.~F.}\ \bibnamefont {Heinz}},\ }\bibfield  {title} {\bibinfo
  {title} {Atomically thin {MoS$_2$}: A new direct-gap semiconductor},\ }\href
  {https://doi.org/10.1103/PhysRevLett.105.136805} {\bibfield  {journal}
  {\bibinfo  {journal} {Phys. Rev. Lett.}\ }\textbf {\bibinfo {volume} {105}},\
  \bibinfo {pages} {136805} (\bibinfo {year} {2010})}\BibitemShut {NoStop}%
\bibitem [{\citenamefont {Zhao}\ \emph {et~al.}(2013)\citenamefont {Zhao},
  \citenamefont {Ghorannevis}, \citenamefont {Chu}, \citenamefont {Toh},
  \citenamefont {Kloc}, \citenamefont {Tan},\ and\ \citenamefont
  {Eda}}]{2013.Zhao}%
  \BibitemOpen
  \bibfield  {author} {\bibinfo {author} {\bibfnamefont {W.}~\bibnamefont
  {Zhao}}, \bibinfo {author} {\bibfnamefont {Z.}~\bibnamefont {Ghorannevis}},
  \bibinfo {author} {\bibfnamefont {L.}~\bibnamefont {Chu}}, \bibinfo {author}
  {\bibfnamefont {M.}~\bibnamefont {Toh}}, \bibinfo {author} {\bibfnamefont
  {C.}~\bibnamefont {Kloc}}, \bibinfo {author} {\bibfnamefont {P.~H.}\
  \bibnamefont {Tan}},\ and\ \bibinfo {author} {\bibfnamefont {G.}~\bibnamefont
  {Eda}},\ }\bibfield  {title} {\bibinfo {title} {Evolution of electronic
  structure in atomically thin sheets of {WS$_2$} and {WSe$_2$}},\ }\href
  {https://doi.org/10.1021/nn305275h} {\bibfield  {journal} {\bibinfo
  {journal} {ACS Nano}\ }\textbf {\bibinfo {volume} {7}},\ \bibinfo {pages}
  {791} (\bibinfo {year} {2013})}\BibitemShut {NoStop}%
\bibitem [{\citenamefont {Splendiani}\ \emph {et~al.}(2010)\citenamefont
  {Splendiani}, \citenamefont {Sun}, \citenamefont {Zhang}, \citenamefont {Li},
  \citenamefont {Kim}, \citenamefont {Chim}, \citenamefont {Galli},\ and\
  \citenamefont {Wang}}]{2010.Splendiani}%
  \BibitemOpen
  \bibfield  {author} {\bibinfo {author} {\bibfnamefont {A.}~\bibnamefont
  {Splendiani}}, \bibinfo {author} {\bibfnamefont {L.}~\bibnamefont {Sun}},
  \bibinfo {author} {\bibfnamefont {Y.}~\bibnamefont {Zhang}}, \bibinfo
  {author} {\bibfnamefont {T.}~\bibnamefont {Li}}, \bibinfo {author}
  {\bibfnamefont {J.}~\bibnamefont {Kim}}, \bibinfo {author} {\bibfnamefont
  {C.~Y.}\ \bibnamefont {Chim}}, \bibinfo {author} {\bibfnamefont
  {G.}~\bibnamefont {Galli}},\ and\ \bibinfo {author} {\bibfnamefont
  {F.}~\bibnamefont {Wang}},\ }\bibfield  {title} {\bibinfo {title} {Emerging
  photoluminescence in monolayer {MoS$_2$}},\ }\href
  {https://doi.org/10.1021/nl903868w} {\bibfield  {journal} {\bibinfo
  {journal} {Nano Lett.}\ }\textbf {\bibinfo {volume} {10}},\ \bibinfo {pages}
  {1271} (\bibinfo {year} {2010})}\BibitemShut {NoStop}%
\bibitem [{\citenamefont {Cheiwchanchamnangij}\ and\ \citenamefont
  {Lambrecht}(2012)}]{2012.Cheiwchanchamnangij}%
  \BibitemOpen
  \bibfield  {author} {\bibinfo {author} {\bibfnamefont {T.}~\bibnamefont
  {Cheiwchanchamnangij}}\ and\ \bibinfo {author} {\bibfnamefont {W.~R.~L.}\
  \bibnamefont {Lambrecht}},\ }\bibfield  {title} {\bibinfo {title}
  {Quasiparticle band structure calculation of monolayer, bilayer, and bulk
  {MoS$_2$}},\ }\href {https://doi.org/10.1103/PhysRevB.85.205302} {\bibfield
  {journal} {\bibinfo  {journal} {Phys. Rev. B}\ }\textbf {\bibinfo {volume}
  {85}},\ \bibinfo {pages} {205302} (\bibinfo {year} {2012})}\BibitemShut
  {NoStop}%
\bibitem [{\citenamefont {Ramasubramaniam}(2012)}]{2012.Ramasubramaniam}%
  \BibitemOpen
  \bibfield  {author} {\bibinfo {author} {\bibfnamefont {A.}~\bibnamefont
  {Ramasubramaniam}},\ }\bibfield  {title} {\bibinfo {title} {Large excitonic
  effects in monolayers of molybdenum and tungsten dichalcogenides},\ }\href
  {https://doi.org/10.1103/PhysRevB.86.115409} {\bibfield  {journal} {\bibinfo
  {journal} {Phys. Rev. B}\ }\textbf {\bibinfo {volume} {86}},\ \bibinfo
  {pages} {115409} (\bibinfo {year} {2012})}\BibitemShut {NoStop}%
\bibitem [{\citenamefont {Chernikov}\ \emph {et~al.}(2014)\citenamefont
  {Chernikov}, \citenamefont {Berkelbach}, \citenamefont {Hill}, \citenamefont
  {Rigosi}, \citenamefont {Li}, \citenamefont {Aslan}, \citenamefont
  {Reichman}, \citenamefont {Hybertsen},\ and\ \citenamefont
  {Heinz}}]{Chernikov.2014}%
  \BibitemOpen
  \bibfield  {author} {\bibinfo {author} {\bibfnamefont {A.}~\bibnamefont
  {Chernikov}}, \bibinfo {author} {\bibfnamefont {T.~C.}\ \bibnamefont
  {Berkelbach}}, \bibinfo {author} {\bibfnamefont {H.~M.}\ \bibnamefont
  {Hill}}, \bibinfo {author} {\bibfnamefont {A.}~\bibnamefont {Rigosi}},
  \bibinfo {author} {\bibfnamefont {Y.}~\bibnamefont {Li}}, \bibinfo {author}
  {\bibfnamefont {O.~B.}\ \bibnamefont {Aslan}}, \bibinfo {author}
  {\bibfnamefont {D.~R.}\ \bibnamefont {Reichman}}, \bibinfo {author}
  {\bibfnamefont {M.~S.}\ \bibnamefont {Hybertsen}},\ and\ \bibinfo {author}
  {\bibfnamefont {T.~F.}\ \bibnamefont {Heinz}},\ }\bibfield  {title} {\bibinfo
  {title} {Exciton binding energy and nonhydrogenic rydberg series in monolayer
  {WS$_2$}},\ }\href {https://doi.org/10.1103/PhysRevLett.113.076802}
  {\bibfield  {journal} {\bibinfo  {journal} {Phys. Rev. Lett.}\ }\textbf
  {\bibinfo {volume} {113}},\ \bibinfo {pages} {076802} (\bibinfo {year}
  {2014})}\BibitemShut {NoStop}%
\bibitem [{\citenamefont {Ye}\ \emph {et~al.}(2014)\citenamefont {Ye},
  \citenamefont {Cao}, \citenamefont {O'Brien}, \citenamefont {Zhu},
  \citenamefont {Yin}, \citenamefont {Wang}, \citenamefont {Louie},\ and\
  \citenamefont {Zhang}}]{Ye.2014}%
  \BibitemOpen
  \bibfield  {author} {\bibinfo {author} {\bibfnamefont {Z.}~\bibnamefont
  {Ye}}, \bibinfo {author} {\bibfnamefont {T.}~\bibnamefont {Cao}}, \bibinfo
  {author} {\bibfnamefont {K.}~\bibnamefont {O'Brien}}, \bibinfo {author}
  {\bibfnamefont {H.}~\bibnamefont {Zhu}}, \bibinfo {author} {\bibfnamefont
  {X.}~\bibnamefont {Yin}}, \bibinfo {author} {\bibfnamefont {Y.}~\bibnamefont
  {Wang}}, \bibinfo {author} {\bibfnamefont {S.~G.}\ \bibnamefont {Louie}},\
  and\ \bibinfo {author} {\bibfnamefont {X.}~\bibnamefont {Zhang}},\ }\bibfield
   {title} {\bibinfo {title} {Probing excitonic dark states in single-layer
  tungsten disulphide},\ }\href {https://doi.org/10.1038/nature13734}
  {\bibfield  {journal} {\bibinfo  {journal} {Nature}\ }\textbf {\bibinfo
  {volume} {513}},\ \bibinfo {pages} {214} (\bibinfo {year}
  {2014})}\BibitemShut {NoStop}%
\bibitem [{\citenamefont {He}\ \emph {et~al.}(2014)\citenamefont {He},
  \citenamefont {Kumar}, \citenamefont {Zhao}, \citenamefont {Wang},
  \citenamefont {Mak}, \citenamefont {Zhao},\ and\ \citenamefont
  {Shan}}]{He.2014}%
  \BibitemOpen
  \bibfield  {author} {\bibinfo {author} {\bibfnamefont {K.}~\bibnamefont
  {He}}, \bibinfo {author} {\bibfnamefont {N.}~\bibnamefont {Kumar}}, \bibinfo
  {author} {\bibfnamefont {L.}~\bibnamefont {Zhao}}, \bibinfo {author}
  {\bibfnamefont {Z.}~\bibnamefont {Wang}}, \bibinfo {author} {\bibfnamefont
  {K.~F.}\ \bibnamefont {Mak}}, \bibinfo {author} {\bibfnamefont
  {H.}~\bibnamefont {Zhao}},\ and\ \bibinfo {author} {\bibfnamefont
  {J.}~\bibnamefont {Shan}},\ }\bibfield  {title} {\bibinfo {title} {Tightly
  bound excitons in monolayer {WSe$_2$}},\ }\href
  {https://doi.org/10.1103/PhysRevLett.113.026803} {\bibfield  {journal}
  {\bibinfo  {journal} {Phys. Rev. Lett.}\ }\textbf {\bibinfo {volume} {113}},\
  \bibinfo {pages} {026803} (\bibinfo {year} {2014})}\BibitemShut {NoStop}%
\bibitem [{\citenamefont {Ugeda}\ \emph {et~al.}(2014)\citenamefont {Ugeda},
  \citenamefont {Bradley}, \citenamefont {Shi}, \citenamefont {da~Jornada},
  \citenamefont {Zhang}, \citenamefont {Qiu}, \citenamefont {Ruan},
  \citenamefont {Mo}, \citenamefont {Hussain}, \citenamefont {Shen},
  \citenamefont {Wang}, \citenamefont {Louie},\ and\ \citenamefont
  {Crommie}}]{Ugeda.2014}%
  \BibitemOpen
  \bibfield  {author} {\bibinfo {author} {\bibfnamefont {M.~M.}\ \bibnamefont
  {Ugeda}}, \bibinfo {author} {\bibfnamefont {A.~J.}\ \bibnamefont {Bradley}},
  \bibinfo {author} {\bibfnamefont {S.~F.}\ \bibnamefont {Shi}}, \bibinfo
  {author} {\bibfnamefont {F.~H.}\ \bibnamefont {da~Jornada}}, \bibinfo
  {author} {\bibfnamefont {Y.}~\bibnamefont {Zhang}}, \bibinfo {author}
  {\bibfnamefont {D.~Y.}\ \bibnamefont {Qiu}}, \bibinfo {author} {\bibfnamefont
  {W.}~\bibnamefont {Ruan}}, \bibinfo {author} {\bibfnamefont {S.~K.}\
  \bibnamefont {Mo}}, \bibinfo {author} {\bibfnamefont {Z.}~\bibnamefont
  {Hussain}}, \bibinfo {author} {\bibfnamefont {Z.~X.}\ \bibnamefont {Shen}},
  \bibinfo {author} {\bibfnamefont {F.}~\bibnamefont {Wang}}, \bibinfo {author}
  {\bibfnamefont {S.~G.}\ \bibnamefont {Louie}},\ and\ \bibinfo {author}
  {\bibfnamefont {M.~F.}\ \bibnamefont {Crommie}},\ }\bibfield  {title}
  {\bibinfo {title} {Giant bandgap renormalization and excitonic effects in a
  monolayer transition metal dichalcogenide semiconductor},\ }\href
  {https://doi.org/10.1038/nmat4061} {\bibfield  {journal} {\bibinfo  {journal}
  {Nat. Mater.}\ }\textbf {\bibinfo {volume} {13}},\ \bibinfo {pages} {1091}
  (\bibinfo {year} {2014})}\BibitemShut {NoStop}%
\bibitem [{\citenamefont {Robert}\ \emph {et~al.}(2016)\citenamefont {Robert},
  \citenamefont {Lagarde}, \citenamefont {Cadiz}, \citenamefont {Wang},
  \citenamefont {Lassagne}, \citenamefont {Amand}, \citenamefont {Balocchi},
  \citenamefont {Renucci}, \citenamefont {Tongay}, \citenamefont {Urbaszek},\
  and\ \citenamefont {Marie}}]{Robert.2016}%
  \BibitemOpen
  \bibfield  {author} {\bibinfo {author} {\bibfnamefont {C.}~\bibnamefont
  {Robert}}, \bibinfo {author} {\bibfnamefont {D.}~\bibnamefont {Lagarde}},
  \bibinfo {author} {\bibfnamefont {F.}~\bibnamefont {Cadiz}}, \bibinfo
  {author} {\bibfnamefont {G.}~\bibnamefont {Wang}}, \bibinfo {author}
  {\bibfnamefont {B.}~\bibnamefont {Lassagne}}, \bibinfo {author}
  {\bibfnamefont {T.}~\bibnamefont {Amand}}, \bibinfo {author} {\bibfnamefont
  {A.}~\bibnamefont {Balocchi}}, \bibinfo {author} {\bibfnamefont
  {P.}~\bibnamefont {Renucci}}, \bibinfo {author} {\bibfnamefont
  {S.}~\bibnamefont {Tongay}}, \bibinfo {author} {\bibfnamefont
  {B.}~\bibnamefont {Urbaszek}},\ and\ \bibinfo {author} {\bibfnamefont
  {X.}~\bibnamefont {Marie}},\ }\bibfield  {title} {\bibinfo {title} {Exciton
  radiative lifetime in transition metal dichalcogenide monolayers},\ }\href
  {https://doi.org/10.1103/PhysRevB.93.205423} {\bibfield  {journal} {\bibinfo
  {journal} {Phys. Rev. B}\ }\textbf {\bibinfo {volume} {93}},\ \bibinfo
  {pages} {205423} (\bibinfo {year} {2016})}\BibitemShut {NoStop}%
\bibitem [{\citenamefont {Plechinger}\ \emph {et~al.}(2016)\citenamefont
  {Plechinger}, \citenamefont {Nagler}, \citenamefont {Arora}, \citenamefont
  {Schmidt}, \citenamefont {Chernikov}, \citenamefont {Del~Aguila},
  \citenamefont {Christianen}, \citenamefont {Bratschitsch}, \citenamefont
  {Schuller},\ and\ \citenamefont {Korn}}]{Plechinger.2016}%
  \BibitemOpen
  \bibfield  {author} {\bibinfo {author} {\bibfnamefont {G.}~\bibnamefont
  {Plechinger}}, \bibinfo {author} {\bibfnamefont {P.}~\bibnamefont {Nagler}},
  \bibinfo {author} {\bibfnamefont {A.}~\bibnamefont {Arora}}, \bibinfo
  {author} {\bibfnamefont {R.}~\bibnamefont {Schmidt}}, \bibinfo {author}
  {\bibfnamefont {A.}~\bibnamefont {Chernikov}}, \bibinfo {author}
  {\bibfnamefont {A.~G.}\ \bibnamefont {Del~Aguila}}, \bibinfo {author}
  {\bibfnamefont {P.~C.}\ \bibnamefont {Christianen}}, \bibinfo {author}
  {\bibfnamefont {R.}~\bibnamefont {Bratschitsch}}, \bibinfo {author}
  {\bibfnamefont {C.}~\bibnamefont {Schuller}},\ and\ \bibinfo {author}
  {\bibfnamefont {T.}~\bibnamefont {Korn}},\ }\bibfield  {title} {\bibinfo
  {title} {Trion fine structure and coupled spin-valley dynamics in monolayer
  tungsten disulfide},\ }\href {https://doi.org/10.1038/ncomms12715} {\bibfield
   {journal} {\bibinfo  {journal} {Nat. Commun.}\ }\textbf {\bibinfo {volume}
  {7}},\ \bibinfo {pages} {12715} (\bibinfo {year} {2016})}\BibitemShut
  {NoStop}%
\bibitem [{\citenamefont {Godde}\ \emph {et~al.}(2016)\citenamefont {Godde},
  \citenamefont {Schmidt}, \citenamefont {Schmutzler}, \citenamefont
  {A{\ss}mann}, \citenamefont {Debus}, \citenamefont {Withers}, \citenamefont
  {Alexeev}, \citenamefont {Del Pozo-Zamudio}, \citenamefont {Skrypka},
  \citenamefont {Novoselov}, \citenamefont {Bayer},\ and\ \citenamefont
  {Tartakovskii}}]{Godde.2016}%
  \BibitemOpen
  \bibfield  {author} {\bibinfo {author} {\bibfnamefont {T.}~\bibnamefont
  {Godde}}, \bibinfo {author} {\bibfnamefont {D.}~\bibnamefont {Schmidt}},
  \bibinfo {author} {\bibfnamefont {J.}~\bibnamefont {Schmutzler}}, \bibinfo
  {author} {\bibfnamefont {M.}~\bibnamefont {A{\ss}mann}}, \bibinfo {author}
  {\bibfnamefont {J.}~\bibnamefont {Debus}}, \bibinfo {author} {\bibfnamefont
  {F.}~\bibnamefont {Withers}}, \bibinfo {author} {\bibfnamefont {E.~M.}\
  \bibnamefont {Alexeev}}, \bibinfo {author} {\bibfnamefont {O.}~\bibnamefont
  {Del Pozo-Zamudio}}, \bibinfo {author} {\bibfnamefont {O.~V.}\ \bibnamefont
  {Skrypka}}, \bibinfo {author} {\bibfnamefont {K.~S.}\ \bibnamefont
  {Novoselov}}, \bibinfo {author} {\bibfnamefont {M.}~\bibnamefont {Bayer}},\
  and\ \bibinfo {author} {\bibfnamefont {A.~I.}\ \bibnamefont {Tartakovskii}},\
  }\bibfield  {title} {\bibinfo {title} {Exciton and trion dynamics in
  atomically thin {MoSe$_2$} and {WSe$_2$}: Effect of localization},\ }\href
  {https://doi.org/10.1103/PhysRevB.94.165301} {\bibfield  {journal} {\bibinfo
  {journal} {Phys. Rev. B}\ }\textbf {\bibinfo {volume} {94}},\ \bibinfo
  {pages} {165301} (\bibinfo {year} {2016})}\BibitemShut {NoStop}%
\bibitem [{\citenamefont {Gao}\ \emph {et~al.}(2016)\citenamefont {Gao},
  \citenamefont {Gong}, \citenamefont {Titze}, \citenamefont {Almeida},
  \citenamefont {Ajayan},\ and\ \citenamefont {Li}}]{Gao.2016}%
  \BibitemOpen
  \bibfield  {author} {\bibinfo {author} {\bibfnamefont {F.}~\bibnamefont
  {Gao}}, \bibinfo {author} {\bibfnamefont {Y.}~\bibnamefont {Gong}}, \bibinfo
  {author} {\bibfnamefont {M.}~\bibnamefont {Titze}}, \bibinfo {author}
  {\bibfnamefont {R.}~\bibnamefont {Almeida}}, \bibinfo {author} {\bibfnamefont
  {P.~M.}\ \bibnamefont {Ajayan}},\ and\ \bibinfo {author} {\bibfnamefont
  {H.}~\bibnamefont {Li}},\ }\bibfield  {title} {\bibinfo {title} {Valley trion
  dynamics in monolayer {MoSe$_2$}},\ }\href
  {https://doi.org/10.1103/PhysRevB.94.245413} {\bibfield  {journal} {\bibinfo
  {journal} {Phys. Rev. B}\ }\textbf {\bibinfo {volume} {94}},\ \bibinfo
  {pages} {245413} (\bibinfo {year} {2016})}\BibitemShut {NoStop}%
\bibitem [{\citenamefont {Zhang}\ \emph {et~al.}(2017)\citenamefont {Zhang},
  \citenamefont {Cao}, \citenamefont {Lu}, \citenamefont {Lin}, \citenamefont
  {Zhang}, \citenamefont {Wang}, \citenamefont {Li}, \citenamefont {Hone},
  \citenamefont {Robinson}, \citenamefont {Smirnov}, \citenamefont {Louie},\
  and\ \citenamefont {Heinz}}]{Zhang.2017}%
  \BibitemOpen
  \bibfield  {author} {\bibinfo {author} {\bibfnamefont {X.~X.}\ \bibnamefont
  {Zhang}}, \bibinfo {author} {\bibfnamefont {T.}~\bibnamefont {Cao}}, \bibinfo
  {author} {\bibfnamefont {Z.}~\bibnamefont {Lu}}, \bibinfo {author}
  {\bibfnamefont {Y.~C.}\ \bibnamefont {Lin}}, \bibinfo {author} {\bibfnamefont
  {F.}~\bibnamefont {Zhang}}, \bibinfo {author} {\bibfnamefont
  {Y.}~\bibnamefont {Wang}}, \bibinfo {author} {\bibfnamefont {Z.}~\bibnamefont
  {Li}}, \bibinfo {author} {\bibfnamefont {J.~C.}\ \bibnamefont {Hone}},
  \bibinfo {author} {\bibfnamefont {J.~A.}\ \bibnamefont {Robinson}}, \bibinfo
  {author} {\bibfnamefont {D.}~\bibnamefont {Smirnov}}, \bibinfo {author}
  {\bibfnamefont {S.~G.}\ \bibnamefont {Louie}},\ and\ \bibinfo {author}
  {\bibfnamefont {T.~F.}\ \bibnamefont {Heinz}},\ }\bibfield  {title} {\bibinfo
  {title} {Magnetic brightening and control of dark excitons in monolayer
  {WSe$_2$}},\ }\href {https://doi.org/10.1038/nnano.2017.105} {\bibfield
  {journal} {\bibinfo  {journal} {Nat. Nanotechnol.}\ }\textbf {\bibinfo
  {volume} {12}},\ \bibinfo {pages} {883} (\bibinfo {year} {2017})}\BibitemShut
  {NoStop}%
\bibitem [{\citenamefont {Xiao}\ \emph {et~al.}(2012)\citenamefont {Xiao},
  \citenamefont {Liu}, \citenamefont {Feng}, \citenamefont {Xu},\ and\
  \citenamefont {Yao}}]{Xiao.2012}%
  \BibitemOpen
  \bibfield  {author} {\bibinfo {author} {\bibfnamefont {D.}~\bibnamefont
  {Xiao}}, \bibinfo {author} {\bibfnamefont {G.~B.}\ \bibnamefont {Liu}},
  \bibinfo {author} {\bibfnamefont {W.}~\bibnamefont {Feng}}, \bibinfo {author}
  {\bibfnamefont {X.}~\bibnamefont {Xu}},\ and\ \bibinfo {author}
  {\bibfnamefont {W.}~\bibnamefont {Yao}},\ }\bibfield  {title} {\bibinfo
  {title} {Coupled spin and valley physics in monolayers of {MoS$_2$} and other
  group-vi dichalcogenides},\ }\href
  {https://doi.org/10.1103/PhysRevLett.108.196802} {\bibfield  {journal}
  {\bibinfo  {journal} {Phys. Rev. Lett.}\ }\textbf {\bibinfo {volume} {108}},\
  \bibinfo {pages} {196802} (\bibinfo {year} {2012})}\BibitemShut {NoStop}%
\bibitem [{\citenamefont {Liu}\ \emph {et~al.}(2013)\citenamefont {Liu},
  \citenamefont {Shan}, \citenamefont {Yao}, \citenamefont {Yao},\ and\
  \citenamefont {Xiao}}]{2013.Liu}%
  \BibitemOpen
  \bibfield  {author} {\bibinfo {author} {\bibfnamefont {G.-B.}\ \bibnamefont
  {Liu}}, \bibinfo {author} {\bibfnamefont {W.-Y.}\ \bibnamefont {Shan}},
  \bibinfo {author} {\bibfnamefont {Y.}~\bibnamefont {Yao}}, \bibinfo {author}
  {\bibfnamefont {W.}~\bibnamefont {Yao}},\ and\ \bibinfo {author}
  {\bibfnamefont {D.}~\bibnamefont {Xiao}},\ }\bibfield  {title} {\bibinfo
  {title} {Three-band tight-binding model for monolayers of group-vib
  transition metal dichalcogenides},\ }\href
  {https://doi.org/10.1103/PhysRevB.88.085433} {\bibfield  {journal} {\bibinfo
  {journal} {Phys. Rev. B}\ }\textbf {\bibinfo {volume} {88}},\ \bibinfo
  {pages} {085433} (\bibinfo {year} {2013})}\BibitemShut {NoStop}%
\bibitem [{\citenamefont {Korm{\'a}nyos}\ \emph {et~al.}(2014)\citenamefont
  {Korm{\'a}nyos}, \citenamefont {Z{\'o}lyomi}, \citenamefont {Drummond},\ and\
  \citenamefont {Burkard}}]{2014.Kormanyos}%
  \BibitemOpen
  \bibfield  {author} {\bibinfo {author} {\bibfnamefont {A.}~\bibnamefont
  {Korm{\'a}nyos}}, \bibinfo {author} {\bibfnamefont {V.}~\bibnamefont
  {Z{\'o}lyomi}}, \bibinfo {author} {\bibfnamefont {N.~D.}\ \bibnamefont
  {Drummond}},\ and\ \bibinfo {author} {\bibfnamefont {G.}~\bibnamefont
  {Burkard}},\ }\bibfield  {title} {\bibinfo {title} {Spin-orbit coupling,
  quantum dots, and qubits in monolayer transition metal dichalcogenides},\
  }\bibfield  {journal} {\bibinfo  {journal} {Phys. Rev. X}\ }\textbf {\bibinfo
  {volume} {4}},\ \href {https://doi.org/10.1103/PhysRevX.4.011034}
  {10.1103/PhysRevX.4.011034} (\bibinfo {year} {2014})\BibitemShut {NoStop}%
\bibitem [{\citenamefont {Yu}\ \emph {et~al.}(2014)\citenamefont {Yu},
  \citenamefont {Liu}, \citenamefont {Gong}, \citenamefont {Xu},\ and\
  \citenamefont {Yao}}]{Yu.2014a}%
  \BibitemOpen
  \bibfield  {author} {\bibinfo {author} {\bibfnamefont {H.}~\bibnamefont
  {Yu}}, \bibinfo {author} {\bibfnamefont {G.~B.}\ \bibnamefont {Liu}},
  \bibinfo {author} {\bibfnamefont {P.}~\bibnamefont {Gong}}, \bibinfo {author}
  {\bibfnamefont {X.}~\bibnamefont {Xu}},\ and\ \bibinfo {author}
  {\bibfnamefont {W.}~\bibnamefont {Yao}},\ }\bibfield  {title} {\bibinfo
  {title} {Dirac cones and dirac saddle points of bright excitons in monolayer
  transition metal dichalcogenides},\ }\href
  {https://doi.org/10.1038/ncomms4876} {\bibfield  {journal} {\bibinfo
  {journal} {Nat. Commun.}\ }\textbf {\bibinfo {volume} {5}},\ \bibinfo {pages}
  {3876} (\bibinfo {year} {2014})}\BibitemShut {NoStop}%
\bibitem [{\citenamefont {Li}\ \emph {et~al.}(2019{\natexlab{a}})\citenamefont
  {Li}, \citenamefont {Wang}, \citenamefont {Lu}, \citenamefont {Khatoniar},
  \citenamefont {Lian}, \citenamefont {Meng}, \citenamefont {Blei},
  \citenamefont {Taniguchi}, \citenamefont {Watanabe}, \citenamefont {McGill},
  \citenamefont {Tongay}, \citenamefont {Menon}, \citenamefont {Smirnov},\ and\
  \citenamefont {Shi}}]{Li.2019}%
  \BibitemOpen
  \bibfield  {author} {\bibinfo {author} {\bibfnamefont {Z.}~\bibnamefont
  {Li}}, \bibinfo {author} {\bibfnamefont {T.}~\bibnamefont {Wang}}, \bibinfo
  {author} {\bibfnamefont {Z.}~\bibnamefont {Lu}}, \bibinfo {author}
  {\bibfnamefont {M.}~\bibnamefont {Khatoniar}}, \bibinfo {author}
  {\bibfnamefont {Z.}~\bibnamefont {Lian}}, \bibinfo {author} {\bibfnamefont
  {Y.}~\bibnamefont {Meng}}, \bibinfo {author} {\bibfnamefont {M.}~\bibnamefont
  {Blei}}, \bibinfo {author} {\bibfnamefont {T.}~\bibnamefont {Taniguchi}},
  \bibinfo {author} {\bibfnamefont {K.}~\bibnamefont {Watanabe}}, \bibinfo
  {author} {\bibfnamefont {S.~A.}\ \bibnamefont {McGill}}, \bibinfo {author}
  {\bibfnamefont {S.}~\bibnamefont {Tongay}}, \bibinfo {author} {\bibfnamefont
  {V.~M.}\ \bibnamefont {Menon}}, \bibinfo {author} {\bibfnamefont
  {D.}~\bibnamefont {Smirnov}},\ and\ \bibinfo {author} {\bibfnamefont {S.~F.}\
  \bibnamefont {Shi}},\ }\bibfield  {title} {\bibinfo {title} {Direct
  observation of gate-tunable dark trions in monolayer {WSe$_2$}},\ }\href
  {https://doi.org/10.1021/acs.nanolett.9b02132} {\bibfield  {journal}
  {\bibinfo  {journal} {Nano Lett.}\ }\textbf {\bibinfo {volume} {19}},\
  \bibinfo {pages} {6886} (\bibinfo {year} {2019}{\natexlab{a}})}\BibitemShut
  {NoStop}%
\bibitem [{\citenamefont {Mak}\ and\ \citenamefont {Shan}(2016)}]{Mak.2016}%
  \BibitemOpen
  \bibfield  {author} {\bibinfo {author} {\bibfnamefont {K.~F.}\ \bibnamefont
  {Mak}}\ and\ \bibinfo {author} {\bibfnamefont {J.}~\bibnamefont {Shan}},\
  }\bibfield  {title} {\bibinfo {title} {Photonics and optoelectronics of 2d
  semiconductor transition metal dichalcogenides},\ }\href
  {https://doi.org/10.1038/nphoton.2015.282} {\bibfield  {journal} {\bibinfo
  {journal} {Nat. Photonics}\ }\textbf {\bibinfo {volume} {10}},\ \bibinfo
  {pages} {216} (\bibinfo {year} {2016})}\BibitemShut {NoStop}%
\bibitem [{\citenamefont {Berkelbach}\ \emph {et~al.}(2013)\citenamefont
  {Berkelbach}, \citenamefont {Hybertsen},\ and\ \citenamefont
  {Reichman}}]{Berkelbach.2013}%
  \BibitemOpen
  \bibfield  {author} {\bibinfo {author} {\bibfnamefont {T.~C.}\ \bibnamefont
  {Berkelbach}}, \bibinfo {author} {\bibfnamefont {M.~S.}\ \bibnamefont
  {Hybertsen}},\ and\ \bibinfo {author} {\bibfnamefont {D.~R.}\ \bibnamefont
  {Reichman}},\ }\bibfield  {title} {\bibinfo {title} {Theory of neutral and
  charged excitons in monolayer transition metal dichalcogenides},\ }\href
  {https://doi.org/10.1103/PhysRevB.88.045318} {\bibfield  {journal} {\bibinfo
  {journal} {Phys. Rev. B}\ }\textbf {\bibinfo {volume} {88}},\ \bibinfo
  {pages} {045318} (\bibinfo {year} {2013})}\BibitemShut {NoStop}%
\bibitem [{\citenamefont {Zhou}\ \emph {et~al.}(2017)\citenamefont {Zhou},
  \citenamefont {Scuri}, \citenamefont {Wild}, \citenamefont {High},
  \citenamefont {Dibos}, \citenamefont {Jauregui}, \citenamefont {Shu},
  \citenamefont {De~Greve}, \citenamefont {Pistunova}, \citenamefont {Joe},
  \citenamefont {Taniguchi}, \citenamefont {Watanabe}, \citenamefont {Kim},
  \citenamefont {Lukin},\ and\ \citenamefont {Park}}]{Zhou.2017}%
  \BibitemOpen
  \bibfield  {author} {\bibinfo {author} {\bibfnamefont {Y.}~\bibnamefont
  {Zhou}}, \bibinfo {author} {\bibfnamefont {G.}~\bibnamefont {Scuri}},
  \bibinfo {author} {\bibfnamefont {D.~S.}\ \bibnamefont {Wild}}, \bibinfo
  {author} {\bibfnamefont {A.~A.}\ \bibnamefont {High}}, \bibinfo {author}
  {\bibfnamefont {A.}~\bibnamefont {Dibos}}, \bibinfo {author} {\bibfnamefont
  {L.~A.}\ \bibnamefont {Jauregui}}, \bibinfo {author} {\bibfnamefont
  {C.}~\bibnamefont {Shu}}, \bibinfo {author} {\bibfnamefont {K.}~\bibnamefont
  {De~Greve}}, \bibinfo {author} {\bibfnamefont {K.}~\bibnamefont {Pistunova}},
  \bibinfo {author} {\bibfnamefont {A.~Y.}\ \bibnamefont {Joe}}, \bibinfo
  {author} {\bibfnamefont {T.}~\bibnamefont {Taniguchi}}, \bibinfo {author}
  {\bibfnamefont {K.}~\bibnamefont {Watanabe}}, \bibinfo {author}
  {\bibfnamefont {P.}~\bibnamefont {Kim}}, \bibinfo {author} {\bibfnamefont
  {M.~D.}\ \bibnamefont {Lukin}},\ and\ \bibinfo {author} {\bibfnamefont
  {H.}~\bibnamefont {Park}},\ }\bibfield  {title} {\bibinfo {title} {Probing
  dark excitons in atomically thin semiconductors via near-field coupling to
  surface plasmon polaritons},\ }\href
  {https://doi.org/https://doi.org/10.1038/nnano.2017.106} {\bibfield
  {journal} {\bibinfo  {journal} {Nat. Nanotechnol.}\ }\textbf {\bibinfo
  {volume} {12}},\ \bibinfo {pages} {856} (\bibinfo {year} {2017})}\BibitemShut
  {NoStop}%
\bibitem [{\citenamefont {Molas}\ \emph {et~al.}(2017)\citenamefont {Molas},
  \citenamefont {Faugeras}, \citenamefont {Slobodeniuk}, \citenamefont
  {Nogajewski}, \citenamefont {Bartos}, \citenamefont {Basko},\ and\
  \citenamefont {Potemski}}]{Molas.2017}%
  \BibitemOpen
  \bibfield  {author} {\bibinfo {author} {\bibfnamefont {M.~R.}\ \bibnamefont
  {Molas}}, \bibinfo {author} {\bibfnamefont {C.}~\bibnamefont {Faugeras}},
  \bibinfo {author} {\bibfnamefont {A.~O.}\ \bibnamefont {Slobodeniuk}},
  \bibinfo {author} {\bibfnamefont {K.}~\bibnamefont {Nogajewski}}, \bibinfo
  {author} {\bibfnamefont {M.}~\bibnamefont {Bartos}}, \bibinfo {author}
  {\bibfnamefont {D.~M.}\ \bibnamefont {Basko}},\ and\ \bibinfo {author}
  {\bibfnamefont {M.}~\bibnamefont {Potemski}},\ }\bibfield  {title} {\bibinfo
  {title} {Brightening of dark excitons in monolayers of semiconducting
  transition metal dichalcogenides},\ }\href
  {https://doi.org/10.1088/2053-1583/aa5521} {\bibfield  {journal} {\bibinfo
  {journal} {2D Mater.}\ }\textbf {\bibinfo {volume} {4}},\ \bibinfo {pages}
  {021003} (\bibinfo {year} {2017})}\BibitemShut {NoStop}%
\bibitem [{\citenamefont {Mapara}\ \emph {et~al.}(2022)\citenamefont {Mapara},
  \citenamefont {Barua}, \citenamefont {Turkowski}, \citenamefont {Trinh},
  \citenamefont {Stevens}, \citenamefont {Liu}, \citenamefont {Nugera},
  \citenamefont {Kapuruge}, \citenamefont {Gutierrez}, \citenamefont {Liu},
  \citenamefont {Zhu}, \citenamefont {Semenov}, \citenamefont {McGill},
  \citenamefont {Pradhan}, \citenamefont {Hilton},\ and\ \citenamefont
  {Karaiskaj}}]{Mapara:2022}%
  \BibitemOpen
  \bibfield  {author} {\bibinfo {author} {\bibfnamefont {V.}~\bibnamefont
  {Mapara}}, \bibinfo {author} {\bibfnamefont {A.}~\bibnamefont {Barua}},
  \bibinfo {author} {\bibfnamefont {V.}~\bibnamefont {Turkowski}}, \bibinfo
  {author} {\bibfnamefont {M.~T.}\ \bibnamefont {Trinh}}, \bibinfo {author}
  {\bibfnamefont {C.}~\bibnamefont {Stevens}}, \bibinfo {author} {\bibfnamefont
  {H.}~\bibnamefont {Liu}}, \bibinfo {author} {\bibfnamefont {F.~A.}\
  \bibnamefont {Nugera}}, \bibinfo {author} {\bibfnamefont {N.}~\bibnamefont
  {Kapuruge}}, \bibinfo {author} {\bibfnamefont {H.~R.}\ \bibnamefont
  {Gutierrez}}, \bibinfo {author} {\bibfnamefont {F.}~\bibnamefont {Liu}},
  \bibinfo {author} {\bibfnamefont {X.}~\bibnamefont {Zhu}}, \bibinfo {author}
  {\bibfnamefont {D.}~\bibnamefont {Semenov}}, \bibinfo {author} {\bibfnamefont
  {S.~A.}\ \bibnamefont {McGill}}, \bibinfo {author} {\bibfnamefont
  {N.}~\bibnamefont {Pradhan}}, \bibinfo {author} {\bibfnamefont {D.~J.}\
  \bibnamefont {Hilton}},\ and\ \bibinfo {author} {\bibfnamefont
  {D.}~\bibnamefont {Karaiskaj}},\ }\bibfield  {title} {\bibinfo {title}
  {Bright and dark exciton coherent coupling and hybridization enabled by
  external magnetic fields},\ }\href
  {https://doi.org/10.1021/acs.nanolett.1c04667} {\bibfield  {journal}
  {\bibinfo  {journal} {Nano Lett.}\ }\textbf {\bibinfo {volume} {22}},\
  \bibinfo {pages} {1680} (\bibinfo {year} {2022})}\BibitemShut {NoStop}%
\bibitem [{\citenamefont {Jindal}\ \emph
  {et~al.}(2025{\natexlab{a}})\citenamefont {Jindal}, \citenamefont
  {Mourzidis}, \citenamefont {Balocchi}, \citenamefont {Robert}, \citenamefont
  {Li}, \citenamefont {Van~Tuan}, \citenamefont {Lombez}, \citenamefont
  {Lagarde}, \citenamefont {Renucci}, \citenamefont {Taniguchi}, \citenamefont
  {Watanabe}, \citenamefont {Dery},\ and\ \citenamefont {Marie}}]{Jindal:2025}%
  \BibitemOpen
  \bibfield  {author} {\bibinfo {author} {\bibfnamefont {V.}~\bibnamefont
  {Jindal}}, \bibinfo {author} {\bibfnamefont {K.}~\bibnamefont {Mourzidis}},
  \bibinfo {author} {\bibfnamefont {A.}~\bibnamefont {Balocchi}}, \bibinfo
  {author} {\bibfnamefont {C.}~\bibnamefont {Robert}}, \bibinfo {author}
  {\bibfnamefont {P.}~\bibnamefont {Li}}, \bibinfo {author} {\bibfnamefont
  {D.}~\bibnamefont {Van~Tuan}}, \bibinfo {author} {\bibfnamefont
  {L.}~\bibnamefont {Lombez}}, \bibinfo {author} {\bibfnamefont
  {D.}~\bibnamefont {Lagarde}}, \bibinfo {author} {\bibfnamefont
  {P.}~\bibnamefont {Renucci}}, \bibinfo {author} {\bibfnamefont
  {T.}~\bibnamefont {Taniguchi}}, \bibinfo {author} {\bibfnamefont
  {K.}~\bibnamefont {Watanabe}}, \bibinfo {author} {\bibfnamefont
  {H.}~\bibnamefont {Dery}},\ and\ \bibinfo {author} {\bibfnamefont
  {X.}~\bibnamefont {Marie}},\ }\bibfield  {title} {\bibinfo {title}
  {Brightened emission of dark trions in transition metal dichalcogenide
  monolayers},\ }\href {https://doi.org/10.1103/PhysRevB.111.155409} {\bibfield
   {journal} {\bibinfo  {journal} {Phys. Rev. B}\ }\textbf {\bibinfo {volume}
  {111}},\ \bibinfo {pages} {155409} (\bibinfo {year}
  {2025}{\natexlab{a}})}\BibitemShut {NoStop}%
\bibitem [{\citenamefont {Bergh{\"a}user}\ \emph {et~al.}(2018)\citenamefont
  {Bergh{\"a}user}, \citenamefont {Steinleitner}, \citenamefont {Merkl},
  \citenamefont {Huber}, \citenamefont {Knorr},\ and\ \citenamefont
  {Malic}}]{Berghaeuser.2018}%
  \BibitemOpen
  \bibfield  {author} {\bibinfo {author} {\bibfnamefont {G.}~\bibnamefont
  {Bergh{\"a}user}}, \bibinfo {author} {\bibfnamefont {P.}~\bibnamefont
  {Steinleitner}}, \bibinfo {author} {\bibfnamefont {P.}~\bibnamefont {Merkl}},
  \bibinfo {author} {\bibfnamefont {R.}~\bibnamefont {Huber}}, \bibinfo
  {author} {\bibfnamefont {A.}~\bibnamefont {Knorr}},\ and\ \bibinfo {author}
  {\bibfnamefont {E.}~\bibnamefont {Malic}},\ }\bibfield  {title} {\bibinfo
  {title} {Mapping of the dark exciton landscape in transition metal
  dichalcogenides},\ }\href {https://doi.org/10.1103/PhysRevB.98.020301}
  {\bibfield  {journal} {\bibinfo  {journal} {Phys. Rev. B}\ }\textbf {\bibinfo
  {volume} {98}},\ \bibinfo {pages} {020301} (\bibinfo {year}
  {2018})}\BibitemShut {NoStop}%
\bibitem [{\citenamefont {Malic}\ \emph {et~al.}(2018)\citenamefont {Malic},
  \citenamefont {Selig}, \citenamefont {Feierabend}, \citenamefont {Brem},
  \citenamefont {Christiansen}, \citenamefont {Wendler}, \citenamefont
  {Knorr},\ and\ \citenamefont {Bergh{\"a}user}}]{Malic.2018}%
  \BibitemOpen
  \bibfield  {author} {\bibinfo {author} {\bibfnamefont {E.}~\bibnamefont
  {Malic}}, \bibinfo {author} {\bibfnamefont {M.}~\bibnamefont {Selig}},
  \bibinfo {author} {\bibfnamefont {M.}~\bibnamefont {Feierabend}}, \bibinfo
  {author} {\bibfnamefont {S.}~\bibnamefont {Brem}}, \bibinfo {author}
  {\bibfnamefont {D.}~\bibnamefont {Christiansen}}, \bibinfo {author}
  {\bibfnamefont {F.}~\bibnamefont {Wendler}}, \bibinfo {author} {\bibfnamefont
  {A.}~\bibnamefont {Knorr}},\ and\ \bibinfo {author} {\bibfnamefont
  {G.}~\bibnamefont {Bergh{\"a}user}},\ }\bibfield  {title} {\bibinfo {title}
  {Dark excitons in transition metal dichalcogenides},\ }\href
  {https://doi.org/10.1103/PhysRevMaterials.2.014002} {\bibfield  {journal}
  {\bibinfo  {journal} {Phys. Rev. Mater.}\ }\textbf {\bibinfo {volume} {2}},\
  \bibinfo {pages} {014002} (\bibinfo {year} {2018})}\BibitemShut {NoStop}%
\bibitem [{\citenamefont {Cong}\ \emph
  {et~al.}(2023{\natexlab{b}})\citenamefont {Cong}, \citenamefont {Mohammadi},
  \citenamefont {Zheng}, \citenamefont {Watanabe}, \citenamefont {Taniguchi},
  \citenamefont {Rhodes},\ and\ \citenamefont {Zhang}}]{Cong:2023}%
  \BibitemOpen
  \bibfield  {author} {\bibinfo {author} {\bibfnamefont {X.}~\bibnamefont
  {Cong}}, \bibinfo {author} {\bibfnamefont {P.~A.}\ \bibnamefont {Mohammadi}},
  \bibinfo {author} {\bibfnamefont {M.}~\bibnamefont {Zheng}}, \bibinfo
  {author} {\bibfnamefont {K.}~\bibnamefont {Watanabe}}, \bibinfo {author}
  {\bibfnamefont {T.}~\bibnamefont {Taniguchi}}, \bibinfo {author}
  {\bibfnamefont {D.}~\bibnamefont {Rhodes}},\ and\ \bibinfo {author}
  {\bibfnamefont {X.~X.}\ \bibnamefont {Zhang}},\ }\bibfield  {title} {\bibinfo
  {title} {Interplay of valley polarized dark trion and dark exciton-polaron in
  monolayer {WSe$_2$}},\ }\href {https://doi.org/10.1038/s41467-023-41475-4}
  {\bibfield  {journal} {\bibinfo  {journal} {Nat. Commun.}\ }\textbf {\bibinfo
  {volume} {14}},\ \bibinfo {pages} {5657} (\bibinfo {year}
  {2023}{\natexlab{b}})}\BibitemShut {NoStop}%
\bibitem [{\citenamefont {Zhang}\ \emph {et~al.}(2015)\citenamefont {Zhang},
  \citenamefont {You}, \citenamefont {Zhao},\ and\ \citenamefont
  {Heinz}}]{Zhang.2015}%
  \BibitemOpen
  \bibfield  {author} {\bibinfo {author} {\bibfnamefont {X.~X.}\ \bibnamefont
  {Zhang}}, \bibinfo {author} {\bibfnamefont {Y.}~\bibnamefont {You}}, \bibinfo
  {author} {\bibfnamefont {S.~Y.}\ \bibnamefont {Zhao}},\ and\ \bibinfo
  {author} {\bibfnamefont {T.~F.}\ \bibnamefont {Heinz}},\ }\bibfield  {title}
  {\bibinfo {title} {Experimental evidence for dark excitons in monolayer
  {WSe$_2$}},\ }\href {https://doi.org/10.1103/PhysRevLett.115.257403}
  {\bibfield  {journal} {\bibinfo  {journal} {Phys. Rev. Lett.}\ }\textbf
  {\bibinfo {volume} {115}},\ \bibinfo {pages} {257403} (\bibinfo {year}
  {2015})}\BibitemShut {NoStop}%
\bibitem [{\citenamefont {Shan}\ \emph {et~al.}(2022)\citenamefont {Shan},
  \citenamefont {Iorsh}, \citenamefont {Han}, \citenamefont {Rupprecht},
  \citenamefont {Knopf}, \citenamefont {Eilenberger}, \citenamefont {Esmann},
  \citenamefont {Yumigeta}, \citenamefont {Watanabe}, \citenamefont
  {Taniguchi}, \citenamefont {Klembt}, \citenamefont {Hofling}, \citenamefont
  {Tongay}, \citenamefont {Anton-Solanas}, \citenamefont {Shelykh},\ and\
  \citenamefont {Schneider}}]{Shan:2022}%
  \BibitemOpen
  \bibfield  {author} {\bibinfo {author} {\bibfnamefont {H.}~\bibnamefont
  {Shan}}, \bibinfo {author} {\bibfnamefont {I.}~\bibnamefont {Iorsh}},
  \bibinfo {author} {\bibfnamefont {B.}~\bibnamefont {Han}}, \bibinfo {author}
  {\bibfnamefont {C.}~\bibnamefont {Rupprecht}}, \bibinfo {author}
  {\bibfnamefont {H.}~\bibnamefont {Knopf}}, \bibinfo {author} {\bibfnamefont
  {F.}~\bibnamefont {Eilenberger}}, \bibinfo {author} {\bibfnamefont
  {M.}~\bibnamefont {Esmann}}, \bibinfo {author} {\bibfnamefont
  {K.}~\bibnamefont {Yumigeta}}, \bibinfo {author} {\bibfnamefont
  {K.}~\bibnamefont {Watanabe}}, \bibinfo {author} {\bibfnamefont
  {T.}~\bibnamefont {Taniguchi}}, \bibinfo {author} {\bibfnamefont
  {S.}~\bibnamefont {Klembt}}, \bibinfo {author} {\bibfnamefont
  {S.}~\bibnamefont {Hofling}}, \bibinfo {author} {\bibfnamefont
  {S.}~\bibnamefont {Tongay}}, \bibinfo {author} {\bibfnamefont
  {C.}~\bibnamefont {Anton-Solanas}}, \bibinfo {author} {\bibfnamefont {I.~A.}\
  \bibnamefont {Shelykh}},\ and\ \bibinfo {author} {\bibfnamefont
  {C.}~\bibnamefont {Schneider}},\ }\bibfield  {title} {\bibinfo {title}
  {Brightening of a dark monolayer semiconductor via strong light-matter
  coupling in a cavity},\ }\href {https://doi.org/10.1038/s41467-022-30645-5}
  {\bibfield  {journal} {\bibinfo  {journal} {Nat. Commun.}\ }\textbf {\bibinfo
  {volume} {13}},\ \bibinfo {pages} {3001} (\bibinfo {year}
  {2022})}\BibitemShut {NoStop}%
\bibitem [{\citenamefont {Chowdhury}\ \emph {et~al.}(2024)\citenamefont
  {Chowdhury}, \citenamefont {Chatterjee}, \citenamefont {Das}, \citenamefont
  {Timokhin}, \citenamefont {N{\'u}{\~n}ez}, \citenamefont {A}, \citenamefont
  {Chatterjee}, \citenamefont {Majumdar}, \citenamefont {Ghosh}, \citenamefont
  {Mishchenko},\ and\ \citenamefont {Rahman}}]{Chowdhury:2024}%
  \BibitemOpen
  \bibfield  {author} {\bibinfo {author} {\bibfnamefont {T.}~\bibnamefont
  {Chowdhury}}, \bibinfo {author} {\bibfnamefont {S.}~\bibnamefont
  {Chatterjee}}, \bibinfo {author} {\bibfnamefont {D.}~\bibnamefont {Das}},
  \bibinfo {author} {\bibfnamefont {I.}~\bibnamefont {Timokhin}}, \bibinfo
  {author} {\bibfnamefont {P.~D.}\ \bibnamefont {N{\'u}{\~n}ez}}, \bibinfo
  {author} {\bibfnamefont {G.~M.}\ \bibnamefont {A}}, \bibinfo {author}
  {\bibfnamefont {S.}~\bibnamefont {Chatterjee}}, \bibinfo {author}
  {\bibfnamefont {K.}~\bibnamefont {Majumdar}}, \bibinfo {author}
  {\bibfnamefont {P.}~\bibnamefont {Ghosh}}, \bibinfo {author} {\bibfnamefont
  {A.}~\bibnamefont {Mishchenko}},\ and\ \bibinfo {author} {\bibfnamefont
  {A.}~\bibnamefont {Rahman}},\ }\bibfield  {title} {\bibinfo {title}
  {Brightening of dark excitons in {WSe$_2$} via tensile strain-induced
  excitonic valley convergence},\ }\href
  {https://doi.org/10.1103/PhysRevB.110.L081405} {\bibfield  {journal}
  {\bibinfo  {journal} {Phys. Rev. B}\ }\textbf {\bibinfo {volume} {110}},\
  \bibinfo {pages} {L081405} (\bibinfo {year} {2024})}\BibitemShut {NoStop}%
\bibitem [{\citenamefont {Arora}\ \emph {et~al.}(2020)\citenamefont {Arora},
  \citenamefont {Wessling}, \citenamefont {Deilmann}, \citenamefont
  {Reichenauer}, \citenamefont {Steeger}, \citenamefont {Kossacki},
  \citenamefont {Potemski}, \citenamefont {Michaelis~de Vasconcellos},
  \citenamefont {Rohlfing},\ and\ \citenamefont {Bratschitsch}}]{Arora:2020}%
  \BibitemOpen
  \bibfield  {author} {\bibinfo {author} {\bibfnamefont {A.}~\bibnamefont
  {Arora}}, \bibinfo {author} {\bibfnamefont {N.~K.}\ \bibnamefont {Wessling}},
  \bibinfo {author} {\bibfnamefont {T.}~\bibnamefont {Deilmann}}, \bibinfo
  {author} {\bibfnamefont {T.}~\bibnamefont {Reichenauer}}, \bibinfo {author}
  {\bibfnamefont {P.}~\bibnamefont {Steeger}}, \bibinfo {author} {\bibfnamefont
  {P.}~\bibnamefont {Kossacki}}, \bibinfo {author} {\bibfnamefont
  {M.}~\bibnamefont {Potemski}}, \bibinfo {author} {\bibfnamefont
  {S.}~\bibnamefont {Michaelis~de Vasconcellos}}, \bibinfo {author}
  {\bibfnamefont {M.}~\bibnamefont {Rohlfing}},\ and\ \bibinfo {author}
  {\bibfnamefont {R.}~\bibnamefont {Bratschitsch}},\ }\bibfield  {title}
  {\bibinfo {title} {Dark trions govern the temperature-dependent optical
  absorption and emission of doped atomically thin semiconductors},\ }\href
  {https://doi.org/10.1103/PhysRevB.101.241413} {\bibfield  {journal} {\bibinfo
   {journal} {Phys. Rev. B}\ }\textbf {\bibinfo {volume} {101}},\ \bibinfo
  {pages} {241413} (\bibinfo {year} {2020})}\BibitemShut {NoStop}%
\bibitem [{\citenamefont {Ma}\ \emph {et~al.}(2021)\citenamefont {Ma},
  \citenamefont {Wang}, \citenamefont {Han}, \citenamefont {Qu},\ and\
  \citenamefont {Fu}}]{Ma.2021}%
  \BibitemOpen
  \bibfield  {author} {\bibinfo {author} {\bibfnamefont {Y.~L.}\ \bibnamefont
  {Ma}}, \bibinfo {author} {\bibfnamefont {Q.~X.}\ \bibnamefont {Wang}},
  \bibinfo {author} {\bibfnamefont {S.~X.}\ \bibnamefont {Han}}, \bibinfo
  {author} {\bibfnamefont {F.~Y.}\ \bibnamefont {Qu}},\ and\ \bibinfo {author}
  {\bibfnamefont {J.~Y.}\ \bibnamefont {Fu}},\ }\bibfield  {title} {\bibinfo
  {title} {Fine structure mediated magnetic response of trion valley
  polarization in monolayer {WSe$_2$}},\ }\href {https://doi.org/ARTN 195424
  10.1103/PhysRevB.104.195424} {\bibfield  {journal} {\bibinfo  {journal}
  {Phys. Rev. B}\ }\textbf {\bibinfo {volume} {104}},\ \bibinfo {pages}
  {195424} (\bibinfo {year} {2021})}\BibitemShut {NoStop}%
\bibitem [{\citenamefont {Robert}\ \emph
  {et~al.}(2020{\natexlab{a}})\citenamefont {Robert}, \citenamefont {Han},
  \citenamefont {Kapuscinski}, \citenamefont {Delhomme}, \citenamefont
  {Faugeras}, \citenamefont {Amand}, \citenamefont {Molas}, \citenamefont
  {Bartos}, \citenamefont {Watanabe}, \citenamefont {Taniguchi}, \citenamefont
  {Urbaszek}, \citenamefont {Potemski},\ and\ \citenamefont
  {Marie}}]{Robert.2020}%
  \BibitemOpen
  \bibfield  {author} {\bibinfo {author} {\bibfnamefont {C.}~\bibnamefont
  {Robert}}, \bibinfo {author} {\bibfnamefont {B.}~\bibnamefont {Han}},
  \bibinfo {author} {\bibfnamefont {P.}~\bibnamefont {Kapuscinski}}, \bibinfo
  {author} {\bibfnamefont {A.}~\bibnamefont {Delhomme}}, \bibinfo {author}
  {\bibfnamefont {C.}~\bibnamefont {Faugeras}}, \bibinfo {author}
  {\bibfnamefont {T.}~\bibnamefont {Amand}}, \bibinfo {author} {\bibfnamefont
  {M.~R.}\ \bibnamefont {Molas}}, \bibinfo {author} {\bibfnamefont
  {M.}~\bibnamefont {Bartos}}, \bibinfo {author} {\bibfnamefont
  {K.}~\bibnamefont {Watanabe}}, \bibinfo {author} {\bibfnamefont
  {T.}~\bibnamefont {Taniguchi}}, \bibinfo {author} {\bibfnamefont
  {B.}~\bibnamefont {Urbaszek}}, \bibinfo {author} {\bibfnamefont
  {M.}~\bibnamefont {Potemski}},\ and\ \bibinfo {author} {\bibfnamefont
  {X.}~\bibnamefont {Marie}},\ }\bibfield  {title} {\bibinfo {title}
  {Measurement of the spin-forbidden dark excitons in {MoS$_2$} and {MoSe$_2$}
  monolayers},\ }\href {https://doi.org/10.1038/s41467-020-17608-4} {\bibfield
  {journal} {\bibinfo  {journal} {Nat. Commun.}\ }\textbf {\bibinfo {volume}
  {11}},\ \bibinfo {pages} {4037} (\bibinfo {year}
  {2020}{\natexlab{a}})}\BibitemShut {NoStop}%
\bibitem [{\citenamefont {Jindal}\ \emph
  {et~al.}(2025{\natexlab{b}})\citenamefont {Jindal}, \citenamefont
  {Mourzidis}, \citenamefont {Balocchi}, \citenamefont {Robert}, \citenamefont
  {Li}, \citenamefont {Van~Tuan}, \citenamefont {Lombez}, \citenamefont
  {Lagarde}, \citenamefont {Renucci}, \citenamefont {Taniguchi}, \citenamefont
  {Watanabe}, \citenamefont {Dery},\ and\ \citenamefont {Marie}}]{2025.Jindal}%
  \BibitemOpen
  \bibfield  {author} {\bibinfo {author} {\bibfnamefont {V.}~\bibnamefont
  {Jindal}}, \bibinfo {author} {\bibfnamefont {K.}~\bibnamefont {Mourzidis}},
  \bibinfo {author} {\bibfnamefont {A.}~\bibnamefont {Balocchi}}, \bibinfo
  {author} {\bibfnamefont {C.}~\bibnamefont {Robert}}, \bibinfo {author}
  {\bibfnamefont {P.}~\bibnamefont {Li}}, \bibinfo {author} {\bibfnamefont
  {D.}~\bibnamefont {Van~Tuan}}, \bibinfo {author} {\bibfnamefont
  {L.}~\bibnamefont {Lombez}}, \bibinfo {author} {\bibfnamefont
  {D.}~\bibnamefont {Lagarde}}, \bibinfo {author} {\bibfnamefont
  {P.}~\bibnamefont {Renucci}}, \bibinfo {author} {\bibfnamefont
  {T.}~\bibnamefont {Taniguchi}}, \bibinfo {author} {\bibfnamefont
  {K.}~\bibnamefont {Watanabe}}, \bibinfo {author} {\bibfnamefont
  {H.}~\bibnamefont {Dery}},\ and\ \bibinfo {author} {\bibfnamefont
  {X.}~\bibnamefont {Marie}},\ }\bibfield  {title} {\bibinfo {title}
  {Brightened emission of dark trions in transition metal dichalcogenide
  monolayers},\ }\href {https://doi.org/10.1103/PhysRevB.111.155409} {\bibfield
   {journal} {\bibinfo  {journal} {Phys. Rev. B}\ }\textbf {\bibinfo {volume}
  {111}},\ \bibinfo {pages} {155409} (\bibinfo {year}
  {2025}{\natexlab{b}})}\BibitemShut {NoStop}%
\bibitem [{\citenamefont {Kipczak}\ \emph {et~al.}(2024)\citenamefont
  {Kipczak}, \citenamefont {Zawadzka}, \citenamefont {Jana}, \citenamefont
  {Antoniazzi}, \citenamefont {Grzeszczyk}, \citenamefont {Zinkiewicz},
  \citenamefont {Watanabe}, \citenamefont {Taniguchi}, \citenamefont
  {Potemski}, \citenamefont {Faugeras}, \citenamefont {Babi{\'n}ski},\ and\
  \citenamefont {Molas}}]{2024.Kipcza}%
  \BibitemOpen
  \bibfield  {author} {\bibinfo {author} {\bibfnamefont {{\L}.}~\bibnamefont
  {Kipczak}}, \bibinfo {author} {\bibfnamefont {N.}~\bibnamefont {Zawadzka}},
  \bibinfo {author} {\bibfnamefont {D.}~\bibnamefont {Jana}}, \bibinfo {author}
  {\bibfnamefont {I.}~\bibnamefont {Antoniazzi}}, \bibinfo {author}
  {\bibfnamefont {M.}~\bibnamefont {Grzeszczyk}}, \bibinfo {author}
  {\bibfnamefont {M.}~\bibnamefont {Zinkiewicz}}, \bibinfo {author}
  {\bibfnamefont {K.}~\bibnamefont {Watanabe}}, \bibinfo {author}
  {\bibfnamefont {T.}~\bibnamefont {Taniguchi}}, \bibinfo {author}
  {\bibfnamefont {M.}~\bibnamefont {Potemski}}, \bibinfo {author}
  {\bibfnamefont {C.}~\bibnamefont {Faugeras}}, \bibinfo {author}
  {\bibfnamefont {A.}~\bibnamefont {Babi{\'n}ski}},\ and\ \bibinfo {author}
  {\bibfnamefont {M.~R.}\ \bibnamefont {Molas}},\ }\bibfield  {title} {\bibinfo
  {title} {Impact of temperature on the brightening of neutral and charged dark
  excitons in {WSe$_2$} monolayer},\ }\href
  {https://doi.org/10.1515/nanoph-2024-0385} {\bibfield  {journal} {\bibinfo
  {journal} {Nanophotonics}\ }\textbf {\bibinfo {volume} {13}},\ \bibinfo
  {pages} {4743} (\bibinfo {year} {2024})}\BibitemShut {NoStop}%
\bibitem [{\citenamefont {Krasucki}\ \emph {et~al.}(2026)\citenamefont
  {Krasucki}, \citenamefont {Slobodeniuk}, \citenamefont {Walczyk},
  \citenamefont {Olkowska-Pucko}, \citenamefont {Watanabe}, \citenamefont
  {Taniguchi}, \citenamefont {Babi{\'n}ski},\ and\ \citenamefont
  {Molas}}]{2026.krasucki}%
  \BibitemOpen
  \bibfield  {author} {\bibinfo {author} {\bibfnamefont {G.}~\bibnamefont
  {Krasucki}}, \bibinfo {author} {\bibfnamefont {A.~O.}\ \bibnamefont
  {Slobodeniuk}}, \bibinfo {author} {\bibfnamefont {K.}~\bibnamefont
  {Walczyk}}, \bibinfo {author} {\bibfnamefont {K.}~\bibnamefont
  {Olkowska-Pucko}}, \bibinfo {author} {\bibfnamefont {K.}~\bibnamefont
  {Watanabe}}, \bibinfo {author} {\bibfnamefont {T.}~\bibnamefont {Taniguchi}},
  \bibinfo {author} {\bibfnamefont {A.}~\bibnamefont {Babi{\'n}ski}},\ and\
  \bibinfo {author} {\bibfnamefont {M.~R.}\ \bibnamefont {Molas}},\ }\href
  {https://arxiv.org/abs/2604.25553} {\bibinfo {title} {Doping-induced
  brightening of dark excitons and trions in a {WSe$_2$} monolayer}} (\bibinfo
  {year} {2026}),\ \Eprint {https://arxiv.org/abs/2604.25553} {arXiv:2604.25553
  [cond-mat.mes-hall]} \BibitemShut {NoStop}%
\bibitem [{\citenamefont {Lan}\ \emph {et~al.}(2026)\citenamefont {Lan},
  \citenamefont {Cai}, \citenamefont {Man}, \citenamefont {Xie}, \citenamefont
  {Hao}, \citenamefont {Zhang},\ and\ \citenamefont {Fu}}]{2026.Lan}%
  \BibitemOpen
  \bibfield  {author} {\bibinfo {author} {\bibfnamefont {K.}~\bibnamefont
  {Lan}}, \bibinfo {author} {\bibfnamefont {X.}~\bibnamefont {Cai}}, \bibinfo
  {author} {\bibfnamefont {Z.}~\bibnamefont {Man}}, \bibinfo {author}
  {\bibfnamefont {S.}~\bibnamefont {Xie}}, \bibinfo {author} {\bibfnamefont
  {N.}~\bibnamefont {Hao}}, \bibinfo {author} {\bibfnamefont {P.}~\bibnamefont
  {Zhang}},\ and\ \bibinfo {author} {\bibfnamefont {J.}~\bibnamefont {Fu}},\
  }\bibfield  {title} {\bibinfo {title} {Ellipticity-controlled bright-dark
  coherence transition in monolayer {WSe$_2$}},\ }\href
  {https://doi.org/10.1103/lk5d-8qb5} {\bibfield  {journal} {\bibinfo
  {journal} {Phys. Rev. Lett.}\ }\textbf {\bibinfo {volume} {137}},\ \bibinfo
  {pages} {036202} (\bibinfo {year} {2026})}\BibitemShut {NoStop}%
\bibitem [{\citenamefont {Wang}\ \emph {et~al.}(2026)\citenamefont {Wang},
  \citenamefont {Grzeszczyk}, \citenamefont {Trushin}, \citenamefont
  {Verzhbitskiy}, \citenamefont {Litvinov}, \citenamefont {Ho}, \citenamefont
  {Chen}, \citenamefont {Wu}, \citenamefont {Telychko}, \citenamefont {Zhang},
  \citenamefont {Granados~del Aguila}, \citenamefont {Goh}, \citenamefont {Li},
  \citenamefont {Eda}, \citenamefont {Adam}, \citenamefont {Koperski},\ and\
  \citenamefont {Loh}}]{2026.Wang}%
  \BibitemOpen
  \bibfield  {author} {\bibinfo {author} {\bibfnamefont {X.}~\bibnamefont
  {Wang}}, \bibinfo {author} {\bibfnamefont {M.}~\bibnamefont {Grzeszczyk}},
  \bibinfo {author} {\bibfnamefont {M.}~\bibnamefont {Trushin}}, \bibinfo
  {author} {\bibfnamefont {I.}~\bibnamefont {Verzhbitskiy}}, \bibinfo {author}
  {\bibfnamefont {D.}~\bibnamefont {Litvinov}}, \bibinfo {author}
  {\bibfnamefont {Y.~W.}\ \bibnamefont {Ho}}, \bibinfo {author} {\bibfnamefont
  {Y.}~\bibnamefont {Chen}}, \bibinfo {author} {\bibfnamefont {Z.}~\bibnamefont
  {Wu}}, \bibinfo {author} {\bibfnamefont {M.}~\bibnamefont {Telychko}},
  \bibinfo {author} {\bibfnamefont {C.}~\bibnamefont {Zhang}}, \bibinfo
  {author} {\bibfnamefont {A.}~\bibnamefont {Granados~del Aguila}}, \bibinfo
  {author} {\bibfnamefont {K.~E.~J.}\ \bibnamefont {Goh}}, \bibinfo {author}
  {\bibfnamefont {X.}~\bibnamefont {Li}}, \bibinfo {author} {\bibfnamefont
  {G.}~\bibnamefont {Eda}}, \bibinfo {author} {\bibfnamefont {S.}~\bibnamefont
  {Adam}}, \bibinfo {author} {\bibfnamefont {M.}~\bibnamefont {Koperski}},\
  and\ \bibinfo {author} {\bibfnamefont {K.~P.}\ \bibnamefont {Loh}},\
  }\bibfield  {title} {\bibinfo {title} {Ferroelectric brightening of
  spin-forbidden dark excitons in a {WSe$_2$}/hybrid-perovskite
  heterostructure},\ }\href {https://doi.org/10.1038/s41467-026-72143-y}
  {\bibfield  {journal} {\bibinfo  {journal} {Nat. Commun.}\ ,\ \bibinfo
  {pages} {6285}} (\bibinfo {year} {2026})}\BibitemShut {NoStop}%
\bibitem [{\citenamefont {M{\o}rch~Nielsen}\ \emph {et~al.}(2025)\citenamefont
  {M{\o}rch~Nielsen}, \citenamefont {Fischer},\ and\ \citenamefont
  {Bester}}]{2025.Nielsen}%
  \BibitemOpen
  \bibfield  {author} {\bibinfo {author} {\bibfnamefont {C.~E.}\ \bibnamefont
  {M{\o}rch~Nielsen}}, \bibinfo {author} {\bibfnamefont {F.}~\bibnamefont
  {Fischer}},\ and\ \bibinfo {author} {\bibfnamefont {G.}~\bibnamefont
  {Bester}},\ }\bibfield  {title} {\bibinfo {title} {Beyond the {K}-valley:
  exploring unique trion states in indirect band gap monolayer {WSe$_2$}},\
  }\href {https://doi.org/10.1038/s41699-025-00532-w} {\bibfield  {journal}
  {\bibinfo  {journal} {npj 2D Mater. Appl.}\ }\textbf {\bibinfo {volume}
  {9}},\ \bibinfo {pages} {11} (\bibinfo {year} {2025})}\BibitemShut {NoStop}%
\bibitem [{\citenamefont {Katsch}\ and\ \citenamefont
  {Knorr}(2022)}]{2022.Katsch}%
  \BibitemOpen
  \bibfield  {author} {\bibinfo {author} {\bibfnamefont {F.}~\bibnamefont
  {Katsch}}\ and\ \bibinfo {author} {\bibfnamefont {A.}~\bibnamefont {Knorr}},\
  }\bibfield  {title} {\bibinfo {title} {Excitonic theory of doping-dependent
  optical response in atomically thin semiconductors},\ }\href
  {https://doi.org/10.1103/PhysRevB.105.045301} {\bibfield  {journal} {\bibinfo
   {journal} {Phys. Rev. B}\ }\textbf {\bibinfo {volume} {105}},\ \bibinfo
  {pages} {045301} (\bibinfo {year} {2022})}\BibitemShut {NoStop}%
\bibitem [{\citenamefont {Combescot}(2003)}]{2003.Combescot}%
  \BibitemOpen
  \bibfield  {author} {\bibinfo {author} {\bibfnamefont {M.}~\bibnamefont
  {Combescot}},\ }\bibfield  {title} {\bibinfo {title} {Trions in first and
  second quantizations},\ }\href {https://doi.org/10.1140/epjb/e2003-00171-x}
  {\bibfield  {journal} {\bibinfo  {journal} {Eur. Phys. J. B}\ }\textbf
  {\bibinfo {volume} {33}},\ \bibinfo {pages} {311} (\bibinfo {year}
  {2003})}\BibitemShut {NoStop}%
\bibitem [{\citenamefont {Wang}\ \emph {et~al.}(2018)\citenamefont {Wang},
  \citenamefont {Chernikov}, \citenamefont {Glazov}, \citenamefont {Heinz},
  \citenamefont {Marie}, \citenamefont {Amand},\ and\ \citenamefont
  {Urbaszek}}]{2018.Wang}%
  \BibitemOpen
  \bibfield  {author} {\bibinfo {author} {\bibfnamefont {G.}~\bibnamefont
  {Wang}}, \bibinfo {author} {\bibfnamefont {A.}~\bibnamefont {Chernikov}},
  \bibinfo {author} {\bibfnamefont {M.~M.}\ \bibnamefont {Glazov}}, \bibinfo
  {author} {\bibfnamefont {T.~F.}\ \bibnamefont {Heinz}}, \bibinfo {author}
  {\bibfnamefont {X.}~\bibnamefont {Marie}}, \bibinfo {author} {\bibfnamefont
  {T.}~\bibnamefont {Amand}},\ and\ \bibinfo {author} {\bibfnamefont
  {B.}~\bibnamefont {Urbaszek}},\ }\bibfield  {title} {\bibinfo {title}
  {Excitons in atomically thin transition metal dichalcogenides},\ }\href
  {https://doi.org/10.1103/RevModPhys.90.021001} {\bibfield  {journal}
  {\bibinfo  {journal} {Rev. Mod. Phys.}\ }\textbf {\bibinfo {volume} {90}},\
  \bibinfo {pages} {021001} (\bibinfo {year} {2018})}\BibitemShut {NoStop}%
\bibitem [{\citenamefont {Feierabend}\ \emph {et~al.}(2020)\citenamefont
  {Feierabend}, \citenamefont {Brem}, \citenamefont {Ekman},\ and\
  \citenamefont {Malic}}]{2020.Feierabend}%
  \BibitemOpen
  \bibfield  {author} {\bibinfo {author} {\bibfnamefont {M.}~\bibnamefont
  {Feierabend}}, \bibinfo {author} {\bibfnamefont {S.}~\bibnamefont {Brem}},
  \bibinfo {author} {\bibfnamefont {A.}~\bibnamefont {Ekman}},\ and\ \bibinfo
  {author} {\bibfnamefont {E.}~\bibnamefont {Malic}},\ }\bibfield  {title}
  {\bibinfo {title} {Brightening of spin- and momentum-dark excitons in
  transition metal dichalcogenides},\ }\href
  {https://doi.org/10.1088/2053-1583/abb876} {\bibfield  {journal} {\bibinfo
  {journal} {2D Mater.}\ }\textbf {\bibinfo {volume} {8}},\ \bibinfo {pages}
  {015013} (\bibinfo {year} {2020})}\BibitemShut {NoStop}%
\bibitem [{\citenamefont {Brem}\ \emph {et~al.}(2020)\citenamefont {Brem},
  \citenamefont {Ekman}, \citenamefont {Christiansen}, \citenamefont {Katsch},
  \citenamefont {Selig}, \citenamefont {Robert}, \citenamefont {Marie},
  \citenamefont {Urbaszek}, \citenamefont {Knorr},\ and\ \citenamefont
  {Malic}}]{2020.Brem}%
  \BibitemOpen
  \bibfield  {author} {\bibinfo {author} {\bibfnamefont {S.}~\bibnamefont
  {Brem}}, \bibinfo {author} {\bibfnamefont {A.}~\bibnamefont {Ekman}},
  \bibinfo {author} {\bibfnamefont {D.}~\bibnamefont {Christiansen}}, \bibinfo
  {author} {\bibfnamefont {F.}~\bibnamefont {Katsch}}, \bibinfo {author}
  {\bibfnamefont {M.}~\bibnamefont {Selig}}, \bibinfo {author} {\bibfnamefont
  {C.}~\bibnamefont {Robert}}, \bibinfo {author} {\bibfnamefont
  {X.}~\bibnamefont {Marie}}, \bibinfo {author} {\bibfnamefont
  {B.}~\bibnamefont {Urbaszek}}, \bibinfo {author} {\bibfnamefont
  {A.}~\bibnamefont {Knorr}},\ and\ \bibinfo {author} {\bibfnamefont
  {E.}~\bibnamefont {Malic}},\ }\bibfield  {title} {\bibinfo {title}
  {Phonon-assisted photoluminescence from indirect excitons in monolayers of
  transition-metal dichalcogenides},\ }\href
  {https://doi.org/10.1021/acs.nanolett.0c00633} {\bibfield  {journal}
  {\bibinfo  {journal} {Nano Lett.}\ }\textbf {\bibinfo {volume} {20}},\
  \bibinfo {pages} {2849} (\bibinfo {year} {2020})}\BibitemShut {NoStop}%
\bibitem [{\citenamefont {Li}\ \emph {et~al.}(2019{\natexlab{b}})\citenamefont
  {Li}, \citenamefont {Wang}, \citenamefont {Jin}, \citenamefont {Lu},
  \citenamefont {Lian}, \citenamefont {Meng}, \citenamefont {Blei},
  \citenamefont {Gao}, \citenamefont {Taniguchi}, \citenamefont {Watanabe},
  \citenamefont {Ren}, \citenamefont {Cao}, \citenamefont {Tongay},
  \citenamefont {Smirnov}, \citenamefont {Zhang},\ and\ \citenamefont
  {Shi}}]{2019.Li}%
  \BibitemOpen
  \bibfield  {author} {\bibinfo {author} {\bibfnamefont {Z.}~\bibnamefont
  {Li}}, \bibinfo {author} {\bibfnamefont {T.}~\bibnamefont {Wang}}, \bibinfo
  {author} {\bibfnamefont {C.}~\bibnamefont {Jin}}, \bibinfo {author}
  {\bibfnamefont {Z.}~\bibnamefont {Lu}}, \bibinfo {author} {\bibfnamefont
  {Z.}~\bibnamefont {Lian}}, \bibinfo {author} {\bibfnamefont {Y.}~\bibnamefont
  {Meng}}, \bibinfo {author} {\bibfnamefont {M.}~\bibnamefont {Blei}}, \bibinfo
  {author} {\bibfnamefont {M.}~\bibnamefont {Gao}}, \bibinfo {author}
  {\bibfnamefont {T.}~\bibnamefont {Taniguchi}}, \bibinfo {author}
  {\bibfnamefont {K.}~\bibnamefont {Watanabe}}, \bibinfo {author}
  {\bibfnamefont {T.}~\bibnamefont {Ren}}, \bibinfo {author} {\bibfnamefont
  {T.}~\bibnamefont {Cao}}, \bibinfo {author} {\bibfnamefont {S.}~\bibnamefont
  {Tongay}}, \bibinfo {author} {\bibfnamefont {D.}~\bibnamefont {Smirnov}},
  \bibinfo {author} {\bibfnamefont {L.}~\bibnamefont {Zhang}},\ and\ \bibinfo
  {author} {\bibfnamefont {S.~F.}\ \bibnamefont {Shi}},\ }\bibfield  {title}
  {\bibinfo {title} {Momentum-dark intervalley exciton in monolayer tungsten
  diselenide brightened via chiral phonon},\ }\href
  {https://doi.org/10.1021/acsnano.9b06682} {\bibfield  {journal} {\bibinfo
  {journal} {ACS Nano}\ }\textbf {\bibinfo {volume} {13}},\ \bibinfo {pages}
  {14107} (\bibinfo {year} {2019}{\natexlab{b}})}\BibitemShut {NoStop}%
\bibitem [{\citenamefont {Lindlau}\ \emph {et~al.}(2018)\citenamefont
  {Lindlau}, \citenamefont {Selig}, \citenamefont {Neumann}, \citenamefont
  {Colombier}, \citenamefont {Forste}, \citenamefont {Funk}, \citenamefont
  {Forg}, \citenamefont {Kim}, \citenamefont {Berghauser}, \citenamefont
  {Taniguchi}, \citenamefont {Watanabe}, \citenamefont {Wang}, \citenamefont
  {Malic},\ and\ \citenamefont {Hogele}}]{2018.Lindlau}%
  \BibitemOpen
  \bibfield  {author} {\bibinfo {author} {\bibfnamefont {J.}~\bibnamefont
  {Lindlau}}, \bibinfo {author} {\bibfnamefont {M.}~\bibnamefont {Selig}},
  \bibinfo {author} {\bibfnamefont {A.}~\bibnamefont {Neumann}}, \bibinfo
  {author} {\bibfnamefont {L.}~\bibnamefont {Colombier}}, \bibinfo {author}
  {\bibfnamefont {J.}~\bibnamefont {Forste}}, \bibinfo {author} {\bibfnamefont
  {V.}~\bibnamefont {Funk}}, \bibinfo {author} {\bibfnamefont {M.}~\bibnamefont
  {Forg}}, \bibinfo {author} {\bibfnamefont {J.}~\bibnamefont {Kim}}, \bibinfo
  {author} {\bibfnamefont {G.}~\bibnamefont {Berghauser}}, \bibinfo {author}
  {\bibfnamefont {T.}~\bibnamefont {Taniguchi}}, \bibinfo {author}
  {\bibfnamefont {K.}~\bibnamefont {Watanabe}}, \bibinfo {author}
  {\bibfnamefont {F.}~\bibnamefont {Wang}}, \bibinfo {author} {\bibfnamefont
  {E.}~\bibnamefont {Malic}},\ and\ \bibinfo {author} {\bibfnamefont
  {A.}~\bibnamefont {Hogele}},\ }\bibfield  {title} {\bibinfo {title} {The role
  of momentum-dark excitons in the elementary optical response of bilayer
  {WSe$_2$}},\ }\href {https://doi.org/10.1038/s41467-018-04877-3} {\bibfield
  {journal} {\bibinfo  {journal} {Nat. Commun.}\ }\textbf {\bibinfo {volume}
  {9}},\ \bibinfo {pages} {2586} (\bibinfo {year} {2018})}\BibitemShut
  {NoStop}%
\bibitem [{\citenamefont {Rosati}\ \emph {et~al.}(2020)\citenamefont {Rosati},
  \citenamefont {Wagner}, \citenamefont {Brem}, \citenamefont
  {Perea-Caus{\'i}n}, \citenamefont {Wietek}, \citenamefont {Zipfel},
  \citenamefont {Ziegler}, \citenamefont {Selig}, \citenamefont {Taniguchi},
  \citenamefont {Watanabe}, \citenamefont {Knorr}, \citenamefont {Chernikov},\
  and\ \citenamefont {Malic}}]{2020.Rosati}%
  \BibitemOpen
  \bibfield  {author} {\bibinfo {author} {\bibfnamefont {R.}~\bibnamefont
  {Rosati}}, \bibinfo {author} {\bibfnamefont {K.}~\bibnamefont {Wagner}},
  \bibinfo {author} {\bibfnamefont {S.}~\bibnamefont {Brem}}, \bibinfo {author}
  {\bibfnamefont {R.}~\bibnamefont {Perea-Caus{\'i}n}}, \bibinfo {author}
  {\bibfnamefont {E.}~\bibnamefont {Wietek}}, \bibinfo {author} {\bibfnamefont
  {J.}~\bibnamefont {Zipfel}}, \bibinfo {author} {\bibfnamefont {J.~D.}\
  \bibnamefont {Ziegler}}, \bibinfo {author} {\bibfnamefont {M.}~\bibnamefont
  {Selig}}, \bibinfo {author} {\bibfnamefont {T.}~\bibnamefont {Taniguchi}},
  \bibinfo {author} {\bibfnamefont {K.}~\bibnamefont {Watanabe}}, \bibinfo
  {author} {\bibfnamefont {A.}~\bibnamefont {Knorr}}, \bibinfo {author}
  {\bibfnamefont {A.}~\bibnamefont {Chernikov}},\ and\ \bibinfo {author}
  {\bibfnamefont {E.}~\bibnamefont {Malic}},\ }\bibfield  {title} {\bibinfo
  {title} {Temporal evolution of low-temperature phonon sidebands in transition
  metal dichalcogenides},\ }\href
  {https://doi.org/10.1021/acsphotonics.0c00866} {\bibfield  {journal}
  {\bibinfo  {journal} {ACS Photonics}\ }\textbf {\bibinfo {volume} {7}},\
  \bibinfo {pages} {2756} (\bibinfo {year} {2020})}\BibitemShut {NoStop}%
\bibitem [{\citenamefont {Wagner}\ \emph {et~al.}(2021)\citenamefont {Wagner},
  \citenamefont {Zipfel}, \citenamefont {Rosati}, \citenamefont {Wietek},
  \citenamefont {Ziegler}, \citenamefont {Brem}, \citenamefont {Perea-Causin},
  \citenamefont {Taniguchi}, \citenamefont {Watanabe}, \citenamefont {Glazov},
  \citenamefont {Malic},\ and\ \citenamefont {Chernikov}}]{2021.Wagner}%
  \BibitemOpen
  \bibfield  {author} {\bibinfo {author} {\bibfnamefont {K.}~\bibnamefont
  {Wagner}}, \bibinfo {author} {\bibfnamefont {J.}~\bibnamefont {Zipfel}},
  \bibinfo {author} {\bibfnamefont {R.}~\bibnamefont {Rosati}}, \bibinfo
  {author} {\bibfnamefont {E.}~\bibnamefont {Wietek}}, \bibinfo {author}
  {\bibfnamefont {J.~D.}\ \bibnamefont {Ziegler}}, \bibinfo {author}
  {\bibfnamefont {S.}~\bibnamefont {Brem}}, \bibinfo {author} {\bibfnamefont
  {R.}~\bibnamefont {Perea-Causin}}, \bibinfo {author} {\bibfnamefont
  {T.}~\bibnamefont {Taniguchi}}, \bibinfo {author} {\bibfnamefont
  {K.}~\bibnamefont {Watanabe}}, \bibinfo {author} {\bibfnamefont {M.~M.}\
  \bibnamefont {Glazov}}, \bibinfo {author} {\bibfnamefont {E.}~\bibnamefont
  {Malic}},\ and\ \bibinfo {author} {\bibfnamefont {A.}~\bibnamefont
  {Chernikov}},\ }\bibfield  {title} {\bibinfo {title} {Nonclassical exciton
  diffusion in monolayer {WSe$_2$}},\ }\href
  {https://doi.org/10.1103/PhysRevLett.127.076801} {\bibfield  {journal}
  {\bibinfo  {journal} {Phys. Rev. Lett.}\ }\textbf {\bibinfo {volume} {127}},\
  \bibinfo {pages} {076801} (\bibinfo {year} {2021})}\BibitemShut {NoStop}%
\bibitem [{\citenamefont {Stier}\ \emph {et~al.}(2016)\citenamefont {Stier},
  \citenamefont {McCreary}, \citenamefont {Jonker}, \citenamefont {Kono},\ and\
  \citenamefont {Crooker}}]{2016.Stier}%
  \BibitemOpen
  \bibfield  {author} {\bibinfo {author} {\bibfnamefont {A.~V.}\ \bibnamefont
  {Stier}}, \bibinfo {author} {\bibfnamefont {K.~M.}\ \bibnamefont {McCreary}},
  \bibinfo {author} {\bibfnamefont {B.~T.}\ \bibnamefont {Jonker}}, \bibinfo
  {author} {\bibfnamefont {J.}~\bibnamefont {Kono}},\ and\ \bibinfo {author}
  {\bibfnamefont {S.~A.}\ \bibnamefont {Crooker}},\ }\bibfield  {title}
  {\bibinfo {title} {Exciton diamagnetic shifts and valley zeeman effects in
  monolayer {WS$_2$} and {MoS$_2$} to 65 tesla},\ }\href
  {https://doi.org/10.1038/ncomms10643} {\bibfield  {journal} {\bibinfo
  {journal} {Nat. Commun.}\ }\textbf {\bibinfo {volume} {7}},\ \bibinfo {pages}
  {10643} (\bibinfo {year} {2016})}\BibitemShut {NoStop}%
\bibitem [{\citenamefont {Lyons}\ \emph {et~al.}(2019)\citenamefont {Lyons},
  \citenamefont {Dufferwiel}, \citenamefont {Brooks}, \citenamefont {Withers},
  \citenamefont {Taniguchi}, \citenamefont {Watanabe}, \citenamefont
  {Novoselov}, \citenamefont {Burkard},\ and\ \citenamefont
  {Tartakovskii}}]{Lyons.2019}%
  \BibitemOpen
  \bibfield  {author} {\bibinfo {author} {\bibfnamefont {T.~P.}\ \bibnamefont
  {Lyons}}, \bibinfo {author} {\bibfnamefont {S.}~\bibnamefont {Dufferwiel}},
  \bibinfo {author} {\bibfnamefont {M.}~\bibnamefont {Brooks}}, \bibinfo
  {author} {\bibfnamefont {F.}~\bibnamefont {Withers}}, \bibinfo {author}
  {\bibfnamefont {T.}~\bibnamefont {Taniguchi}}, \bibinfo {author}
  {\bibfnamefont {K.}~\bibnamefont {Watanabe}}, \bibinfo {author}
  {\bibfnamefont {K.~S.}\ \bibnamefont {Novoselov}}, \bibinfo {author}
  {\bibfnamefont {G.}~\bibnamefont {Burkard}},\ and\ \bibinfo {author}
  {\bibfnamefont {A.~I.}\ \bibnamefont {Tartakovskii}},\ }\bibfield  {title}
  {\bibinfo {title} {The valley zeeman effect in inter- and intra-valley trions
  in monolayer {WSe$_2$}},\ }\href {https://doi.org/10.1038/s41467-019-10228-7}
  {\bibfield  {journal} {\bibinfo  {journal} {Nat. Commun.}\ }\textbf {\bibinfo
  {volume} {10}},\ \bibinfo {pages} {2330} (\bibinfo {year}
  {2019})}\BibitemShut {NoStop}%
\bibitem [{\citenamefont {Yu}\ and\ \citenamefont {Wu}(2014)}]{Yu.2014}%
  \BibitemOpen
  \bibfield  {author} {\bibinfo {author} {\bibfnamefont {T.}~\bibnamefont
  {Yu}}\ and\ \bibinfo {author} {\bibfnamefont {M.~W.}\ \bibnamefont {Wu}},\
  }\bibfield  {title} {\bibinfo {title} {Valley depolarization due to
  intervalley and intravalley electron-hole exchange interactions in monolayer
  {MoS$_2$}},\ }\href {https://doi.org/10.1103/PhysRevB.89.205303} {\bibfield
  {journal} {\bibinfo  {journal} {Phys. Rev. B}\ }\textbf {\bibinfo {volume}
  {89}},\ \bibinfo {pages} {205303} (\bibinfo {year} {2014})}\BibitemShut
  {NoStop}%
\bibitem [{\citenamefont {Vasconcelos}\ \emph {et~al.}(2018)\citenamefont
  {Vasconcelos}, \citenamefont {Bragan{\c{c}}a}, \citenamefont {Qu},\ and\
  \citenamefont {Fu}}]{Vasconcelos.2018}%
  \BibitemOpen
  \bibfield  {author} {\bibinfo {author} {\bibfnamefont {R.}~\bibnamefont
  {Vasconcelos}}, \bibinfo {author} {\bibfnamefont {H.}~\bibnamefont
  {Bragan{\c{c}}a}}, \bibinfo {author} {\bibfnamefont {F.}~\bibnamefont {Qu}},\
  and\ \bibinfo {author} {\bibfnamefont {J.}~\bibnamefont {Fu}},\ }\bibfield
  {title} {\bibinfo {title} {Dark exciton brightening and its engaged valley
  dynamics in monolayer {WSe$_2$}},\ }\href
  {https://doi.org/10.1103/PhysRevB.98.195302} {\bibfield  {journal} {\bibinfo
  {journal} {Phys. Rev. B}\ }\textbf {\bibinfo {volume} {98}},\ \bibinfo
  {pages} {195302} (\bibinfo {year} {2018})}\BibitemShut {NoStop}%
\bibitem [{\citenamefont {Lu}\ \emph {et~al.}(2019)\citenamefont {Lu},
  \citenamefont {Rhodes}, \citenamefont {Li}, \citenamefont {Van~Tuan},
  \citenamefont {Jiang}, \citenamefont {Ludwig}, \citenamefont {Jiang},
  \citenamefont {Lian}, \citenamefont {Shi}, \citenamefont {Hone},
  \citenamefont {Dery},\ and\ \citenamefont {Smirnov}}]{2019.Lu}%
  \BibitemOpen
  \bibfield  {author} {\bibinfo {author} {\bibfnamefont {Z.}~\bibnamefont
  {Lu}}, \bibinfo {author} {\bibfnamefont {D.}~\bibnamefont {Rhodes}}, \bibinfo
  {author} {\bibfnamefont {Z.}~\bibnamefont {Li}}, \bibinfo {author}
  {\bibfnamefont {D.}~\bibnamefont {Van~Tuan}}, \bibinfo {author}
  {\bibfnamefont {Y.}~\bibnamefont {Jiang}}, \bibinfo {author} {\bibfnamefont
  {J.}~\bibnamefont {Ludwig}}, \bibinfo {author} {\bibfnamefont
  {Z.}~\bibnamefont {Jiang}}, \bibinfo {author} {\bibfnamefont
  {Z.}~\bibnamefont {Lian}}, \bibinfo {author} {\bibfnamefont {S.-F.}\
  \bibnamefont {Shi}}, \bibinfo {author} {\bibfnamefont {J.}~\bibnamefont
  {Hone}}, \bibinfo {author} {\bibfnamefont {H.}~\bibnamefont {Dery}},\ and\
  \bibinfo {author} {\bibfnamefont {D.}~\bibnamefont {Smirnov}},\ }\bibfield
  {title} {\bibinfo {title} {Magnetic field mixing and splitting of bright and
  dark excitons in monolayer {MoSe$_2$}},\ }\href
  {https://doi.org/10.1088/2053-1583/ab5614} {\bibfield  {journal} {\bibinfo
  {journal} {2D Mater.}\ }\textbf {\bibinfo {volume} {7}},\ \bibinfo {pages}
  {015017} (\bibinfo {year} {2019})}\BibitemShut {NoStop}%
\bibitem [{\citenamefont {Robert}\ \emph
  {et~al.}(2020{\natexlab{b}})\citenamefont {Robert}, \citenamefont {Han},
  \citenamefont {Kapuscinski}, \citenamefont {Delhomme}, \citenamefont
  {Faugeras}, \citenamefont {Amand}, \citenamefont {Molas}, \citenamefont
  {Bartos}, \citenamefont {Watanabe}, \citenamefont {Taniguchi}, \citenamefont
  {Urbaszek}, \citenamefont {Potemski},\ and\ \citenamefont
  {Marie}}]{2020.Robert}%
  \BibitemOpen
  \bibfield  {author} {\bibinfo {author} {\bibfnamefont {C.}~\bibnamefont
  {Robert}}, \bibinfo {author} {\bibfnamefont {B.}~\bibnamefont {Han}},
  \bibinfo {author} {\bibfnamefont {P.}~\bibnamefont {Kapuscinski}}, \bibinfo
  {author} {\bibfnamefont {A.}~\bibnamefont {Delhomme}}, \bibinfo {author}
  {\bibfnamefont {C.}~\bibnamefont {Faugeras}}, \bibinfo {author}
  {\bibfnamefont {T.}~\bibnamefont {Amand}}, \bibinfo {author} {\bibfnamefont
  {M.~R.}\ \bibnamefont {Molas}}, \bibinfo {author} {\bibfnamefont
  {M.}~\bibnamefont {Bartos}}, \bibinfo {author} {\bibfnamefont
  {K.}~\bibnamefont {Watanabe}}, \bibinfo {author} {\bibfnamefont
  {T.}~\bibnamefont {Taniguchi}}, \bibinfo {author} {\bibfnamefont
  {B.}~\bibnamefont {Urbaszek}}, \bibinfo {author} {\bibfnamefont
  {M.}~\bibnamefont {Potemski}},\ and\ \bibinfo {author} {\bibfnamefont
  {X.}~\bibnamefont {Marie}},\ }\bibfield  {title} {\bibinfo {title}
  {Measurement of the spin-forbidden dark excitons in {MoS$_2$} and {MoSe$_2$}
  monolayers},\ }\href {https://doi.org/10.1038/s41467-020-17608-4} {\bibfield
  {journal} {\bibinfo  {journal} {Nat. Commun.}\ }\textbf {\bibinfo {volume}
  {11}},\ \bibinfo {pages} {4037} (\bibinfo {year}
  {2020}{\natexlab{b}})}\BibitemShut {NoStop}%
\bibitem [{\citenamefont {Xuan}\ and\ \citenamefont {Quek}(2021)}]{2021.Xuan}%
  \BibitemOpen
  \bibfield  {author} {\bibinfo {author} {\bibfnamefont {F.}~\bibnamefont
  {Xuan}}\ and\ \bibinfo {author} {\bibfnamefont {S.~Y.}\ \bibnamefont
  {Quek}},\ }\bibfield  {title} {\bibinfo {title} {Valley-filling instability
  and critical magnetic field for interaction-enhanced zeeman response in doped
  {WSe$_2$} monolayers},\ }\href {https://doi.org/10.1038/s41524-021-00665-8}
  {\bibfield  {journal} {\bibinfo  {journal} {npj Comput. Mater.}\ }\textbf
  {\bibinfo {volume} {7}},\ \bibinfo {pages} {198} (\bibinfo {year}
  {2021})}\BibitemShut {NoStop}%
\bibitem [{\citenamefont {Riche}\ \emph {et~al.}(2020)\citenamefont {Riche},
  \citenamefont {Braganca}, \citenamefont {Qu}, \citenamefont {Lopez-Richard},
  \citenamefont {Xie}, \citenamefont {Dias},\ and\ \citenamefont
  {Marques}}]{Riche.2020}%
  \BibitemOpen
  \bibfield  {author} {\bibinfo {author} {\bibfnamefont {F.}~\bibnamefont
  {Riche}}, \bibinfo {author} {\bibfnamefont {H.}~\bibnamefont {Braganca}},
  \bibinfo {author} {\bibfnamefont {F.}~\bibnamefont {Qu}}, \bibinfo {author}
  {\bibfnamefont {V.}~\bibnamefont {Lopez-Richard}}, \bibinfo {author}
  {\bibfnamefont {S.~J.}\ \bibnamefont {Xie}}, \bibinfo {author} {\bibfnamefont
  {A.~C.}\ \bibnamefont {Dias}},\ and\ \bibinfo {author} {\bibfnamefont
  {G.~E.}\ \bibnamefont {Marques}},\ }\bibfield  {title} {\bibinfo {title}
  {Robust room temperature emissions of trion in darkish {WSe$_2$} monolayers:
  effects of dark neutral and charged excitonic states},\ }\href
  {https://doi.org/10.1088/1361-648X/ab8fd4} {\bibfield  {journal} {\bibinfo
  {journal} {J. Phys.: Condens. Matter}\ }\textbf {\bibinfo {volume} {32}},\
  \bibinfo {pages} {365702} (\bibinfo {year} {2020})}\BibitemShut {NoStop}%
\bibitem [{\citenamefont {You}\ \emph {et~al.}(2015)\citenamefont {You},
  \citenamefont {Zhang}, \citenamefont {Berkelbach}, \citenamefont {Hybertsen},
  \citenamefont {Reichman},\ and\ \citenamefont {Heinz}}]{You.2015}%
  \BibitemOpen
  \bibfield  {author} {\bibinfo {author} {\bibfnamefont {Y.}~\bibnamefont
  {You}}, \bibinfo {author} {\bibfnamefont {X.-X.}\ \bibnamefont {Zhang}},
  \bibinfo {author} {\bibfnamefont {T.~C.}\ \bibnamefont {Berkelbach}},
  \bibinfo {author} {\bibfnamefont {M.~S.}\ \bibnamefont {Hybertsen}}, \bibinfo
  {author} {\bibfnamefont {D.~R.}\ \bibnamefont {Reichman}},\ and\ \bibinfo
  {author} {\bibfnamefont {T.~F.}\ \bibnamefont {Heinz}},\ }\bibfield  {title}
  {\bibinfo {title} {Observation of biexcitons in monolayer {WSe$_2$}},\ }\href
  {https://doi.org/10.1038/nphys3324} {\bibfield  {journal} {\bibinfo
  {journal} {Nat. Phys.}\ }\textbf {\bibinfo {volume} {11}},\ \bibinfo {pages}
  {477} (\bibinfo {year} {2015})}\BibitemShut {NoStop}%
\bibitem [{\citenamefont {Liu}\ \emph {et~al.}(2019)\citenamefont {Liu},
  \citenamefont {van Baren}, \citenamefont {Lu}, \citenamefont {Altaiary},
  \citenamefont {Taniguchi}, \citenamefont {Watanabe}, \citenamefont
  {Smirnov},\ and\ \citenamefont {Lui}}]{Liu.2019}%
  \BibitemOpen
  \bibfield  {author} {\bibinfo {author} {\bibfnamefont {E.}~\bibnamefont
  {Liu}}, \bibinfo {author} {\bibfnamefont {J.}~\bibnamefont {van Baren}},
  \bibinfo {author} {\bibfnamefont {Z.}~\bibnamefont {Lu}}, \bibinfo {author}
  {\bibfnamefont {M.~M.}\ \bibnamefont {Altaiary}}, \bibinfo {author}
  {\bibfnamefont {T.}~\bibnamefont {Taniguchi}}, \bibinfo {author}
  {\bibfnamefont {K.}~\bibnamefont {Watanabe}}, \bibinfo {author}
  {\bibfnamefont {D.}~\bibnamefont {Smirnov}},\ and\ \bibinfo {author}
  {\bibfnamefont {C.~H.}\ \bibnamefont {Lui}},\ }\bibfield  {title} {\bibinfo
  {title} {Gate tunable dark trions in monolayer {WSe$_2$}},\ }\href
  {https://doi.org/10.1103/PhysRevLett.123.027401} {\bibfield  {journal}
  {\bibinfo  {journal} {Phys. Rev. Lett.}\ }\textbf {\bibinfo {volume} {123}},\
  \bibinfo {pages} {027401} (\bibinfo {year} {2019})}\BibitemShut {NoStop}%
\bibitem [{\citenamefont {Volmer}\ \emph {et~al.}(2017)\citenamefont {Volmer},
  \citenamefont {Pissinger}, \citenamefont {Ersfeld}, \citenamefont {Kuhlen},
  \citenamefont {Stampfer},\ and\ \citenamefont {Beschoten}}]{Volmer.2017}%
  \BibitemOpen
  \bibfield  {author} {\bibinfo {author} {\bibfnamefont {F.}~\bibnamefont
  {Volmer}}, \bibinfo {author} {\bibfnamefont {S.}~\bibnamefont {Pissinger}},
  \bibinfo {author} {\bibfnamefont {M.}~\bibnamefont {Ersfeld}}, \bibinfo
  {author} {\bibfnamefont {S.}~\bibnamefont {Kuhlen}}, \bibinfo {author}
  {\bibfnamefont {C.}~\bibnamefont {Stampfer}},\ and\ \bibinfo {author}
  {\bibfnamefont {B.}~\bibnamefont {Beschoten}},\ }\bibfield  {title} {\bibinfo
  {title} {Intervalley dark trion states with spin lifetimes of 150 ns in
  {WSe$_2$}},\ }\href {https://doi.org/10.1103/PhysRevB.95.235408} {\bibfield
  {journal} {\bibinfo  {journal} {Phys. Rev. B}\ }\textbf {\bibinfo {volume}
  {95}},\ \bibinfo {pages} {235408} (\bibinfo {year} {2017})}\BibitemShut
  {NoStop}%
\bibitem [{\citenamefont {He}\ \emph {et~al.}(2020)\citenamefont {He},
  \citenamefont {Rivera}, \citenamefont {Van~Tuan}, \citenamefont {Wilson},
  \citenamefont {Yang}, \citenamefont {Taniguchi}, \citenamefont {Watanabe},
  \citenamefont {Yan}, \citenamefont {Mandrus}, \citenamefont {Yu},
  \citenamefont {Dery}, \citenamefont {Yao},\ and\ \citenamefont
  {Xu}}]{He.2020}%
  \BibitemOpen
  \bibfield  {author} {\bibinfo {author} {\bibfnamefont {M.}~\bibnamefont
  {He}}, \bibinfo {author} {\bibfnamefont {P.}~\bibnamefont {Rivera}}, \bibinfo
  {author} {\bibfnamefont {D.}~\bibnamefont {Van~Tuan}}, \bibinfo {author}
  {\bibfnamefont {N.~P.}\ \bibnamefont {Wilson}}, \bibinfo {author}
  {\bibfnamefont {M.}~\bibnamefont {Yang}}, \bibinfo {author} {\bibfnamefont
  {T.}~\bibnamefont {Taniguchi}}, \bibinfo {author} {\bibfnamefont
  {K.}~\bibnamefont {Watanabe}}, \bibinfo {author} {\bibfnamefont
  {J.}~\bibnamefont {Yan}}, \bibinfo {author} {\bibfnamefont {D.~G.}\
  \bibnamefont {Mandrus}}, \bibinfo {author} {\bibfnamefont {H.}~\bibnamefont
  {Yu}}, \bibinfo {author} {\bibfnamefont {H.}~\bibnamefont {Dery}}, \bibinfo
  {author} {\bibfnamefont {W.}~\bibnamefont {Yao}},\ and\ \bibinfo {author}
  {\bibfnamefont {X.}~\bibnamefont {Xu}},\ }\bibfield  {title} {\bibinfo
  {title} {Valley phonons and exciton complexes in a monolayer semiconductor},\
  }\href {https://doi.org/10.1038/s41467-020-14472-0} {\bibfield  {journal}
  {\bibinfo  {journal} {Nat. Commun.}\ }\textbf {\bibinfo {volume} {11}},\
  \bibinfo {pages} {618} (\bibinfo {year} {2020})}\BibitemShut {NoStop}%
\bibitem [{\citenamefont {Yang}\ \emph {et~al.}(2022)\citenamefont {Yang},
  \citenamefont {Ren}, \citenamefont {Robert}, \citenamefont {Van~Tuan},
  \citenamefont {Lombez}, \citenamefont {Urbaszek}, \citenamefont {Marie},\
  and\ \citenamefont {Dery}}]{Yang.2022}%
  \BibitemOpen
  \bibfield  {author} {\bibinfo {author} {\bibfnamefont {M.}~\bibnamefont
  {Yang}}, \bibinfo {author} {\bibfnamefont {L.}~\bibnamefont {Ren}}, \bibinfo
  {author} {\bibfnamefont {C.}~\bibnamefont {Robert}}, \bibinfo {author}
  {\bibfnamefont {D.}~\bibnamefont {Van~Tuan}}, \bibinfo {author}
  {\bibfnamefont {L.}~\bibnamefont {Lombez}}, \bibinfo {author} {\bibfnamefont
  {B.}~\bibnamefont {Urbaszek}}, \bibinfo {author} {\bibfnamefont
  {X.}~\bibnamefont {Marie}},\ and\ \bibinfo {author} {\bibfnamefont
  {H.}~\bibnamefont {Dery}},\ }\bibfield  {title} {\bibinfo {title} {Relaxation
  and darkening of excitonic complexes in electrostatically doped monolayer
  {WSe$_2$} : Roles of exciton-electron and trion-electron interactions},\
  }\href {https://doi.org/10.1103/PhysRevB.105.085302} {\bibfield  {journal}
  {\bibinfo  {journal} {Phys. Rev. B}\ }\textbf {\bibinfo {volume} {105}},\
  \bibinfo {pages} {085302} (\bibinfo {year} {2022})}\BibitemShut {NoStop}%
\bibitem [{\citenamefont {Maialle}\ \emph {et~al.}(1993)\citenamefont
  {Maialle}, \citenamefont {de~Andrada~e Silva},\ and\ \citenamefont
  {Sham}}]{Maialle.1993}%
  \BibitemOpen
  \bibfield  {author} {\bibinfo {author} {\bibfnamefont {M.~Z.}\ \bibnamefont
  {Maialle}}, \bibinfo {author} {\bibfnamefont {E.~A.}\ \bibnamefont
  {de~Andrada~e Silva}},\ and\ \bibinfo {author} {\bibfnamefont {L.~J.}\
  \bibnamefont {Sham}},\ }\bibfield  {title} {\bibinfo {title} {Exciton spin
  dynamics in quantum wells},\ }\href
  {https://doi.org/10.1103/physrevb.47.15776} {\bibfield  {journal} {\bibinfo
  {journal} {Phys. Rev. B}\ }\textbf {\bibinfo {volume} {47}},\ \bibinfo
  {pages} {15776} (\bibinfo {year} {1993})}\BibitemShut {NoStop}%
\bibitem [{\citenamefont {Vinattieri}\ \emph {et~al.}(1994)\citenamefont
  {Vinattieri}, \citenamefont {Shah}, \citenamefont {Damen}, \citenamefont
  {Kim}, \citenamefont {Pfeiffer}, \citenamefont {Maialle},\ and\ \citenamefont
  {Sham}}]{Vinattieri.1994}%
  \BibitemOpen
  \bibfield  {author} {\bibinfo {author} {\bibfnamefont {A.}~\bibnamefont
  {Vinattieri}}, \bibinfo {author} {\bibfnamefont {J.}~\bibnamefont {Shah}},
  \bibinfo {author} {\bibfnamefont {T.~C.}\ \bibnamefont {Damen}}, \bibinfo
  {author} {\bibfnamefont {D.~S.}\ \bibnamefont {Kim}}, \bibinfo {author}
  {\bibfnamefont {L.~N.}\ \bibnamefont {Pfeiffer}}, \bibinfo {author}
  {\bibfnamefont {M.~Z.}\ \bibnamefont {Maialle}},\ and\ \bibinfo {author}
  {\bibfnamefont {L.~J.}\ \bibnamefont {Sham}},\ }\bibfield  {title} {\bibinfo
  {title} {Exciton dynamics in gaas quantum wells under resonant excitation},\
  }\href {https://doi.org/10.1103/physrevb.50.10868} {\bibfield  {journal}
  {\bibinfo  {journal} {Phys. Rev. B}\ }\textbf {\bibinfo {volume} {50}},\
  \bibinfo {pages} {10868} (\bibinfo {year} {1994})}\BibitemShut {NoStop}%
\bibitem [{\citenamefont {Singh}\ \emph {et~al.}(2016)\citenamefont {Singh},
  \citenamefont {Tran}, \citenamefont {Kolarczik}, \citenamefont {Seifert},
  \citenamefont {Wang}, \citenamefont {Hao}, \citenamefont {Pleskot},
  \citenamefont {Gabor}, \citenamefont {Helmrich}, \citenamefont {Owschimikow},
  \citenamefont {Woggon},\ and\ \citenamefont {Li}}]{Singh.2016}%
  \BibitemOpen
  \bibfield  {author} {\bibinfo {author} {\bibfnamefont {A.}~\bibnamefont
  {Singh}}, \bibinfo {author} {\bibfnamefont {K.}~\bibnamefont {Tran}},
  \bibinfo {author} {\bibfnamefont {M.}~\bibnamefont {Kolarczik}}, \bibinfo
  {author} {\bibfnamefont {J.}~\bibnamefont {Seifert}}, \bibinfo {author}
  {\bibfnamefont {Y.}~\bibnamefont {Wang}}, \bibinfo {author} {\bibfnamefont
  {K.}~\bibnamefont {Hao}}, \bibinfo {author} {\bibfnamefont {D.}~\bibnamefont
  {Pleskot}}, \bibinfo {author} {\bibfnamefont {N.~M.}\ \bibnamefont {Gabor}},
  \bibinfo {author} {\bibfnamefont {S.}~\bibnamefont {Helmrich}}, \bibinfo
  {author} {\bibfnamefont {N.}~\bibnamefont {Owschimikow}}, \bibinfo {author}
  {\bibfnamefont {U.}~\bibnamefont {Woggon}},\ and\ \bibinfo {author}
  {\bibfnamefont {X.}~\bibnamefont {Li}},\ }\bibfield  {title} {\bibinfo
  {title} {Long-lived valley polarization of intravalley trions in monolayer
  {WSe$_2$}},\ }\href {https://doi.org/10.1103/PhysRevLett.117.257402}
  {\bibfield  {journal} {\bibinfo  {journal} {Phys. Rev. Lett.}\ }\textbf
  {\bibinfo {volume} {117}},\ \bibinfo {pages} {257402} (\bibinfo {year}
  {2016})}\BibitemShut {NoStop}%
\bibitem [{\citenamefont {Fu}\ \emph {et~al.}(2018)\citenamefont {Fu},
  \citenamefont {Bezerra},\ and\ \citenamefont {Qu}}]{fu2018}%
  \BibitemOpen
  \bibfield  {author} {\bibinfo {author} {\bibfnamefont {J.}~\bibnamefont
  {Fu}}, \bibinfo {author} {\bibfnamefont {A.}~\bibnamefont {Bezerra}},\ and\
  \bibinfo {author} {\bibfnamefont {F.}~\bibnamefont {Qu}},\ }\bibfield
  {title} {\bibinfo {title} {Valley dynamics of intravalley and intervalley
  multiexcitonic states in monolayer {WS$_2$}},\ }\href
  {https://doi.org/10.1103/PhysRevB.97.115425} {\bibfield  {journal} {\bibinfo
  {journal} {Phys. Rev. B}\ }\textbf {\bibinfo {volume} {97}},\ \bibinfo
  {pages} {115425} (\bibinfo {year} {2018})}\BibitemShut {NoStop}%
\bibitem [{\citenamefont {Baranowski}\ \emph {et~al.}(2017)\citenamefont
  {Baranowski}, \citenamefont {Surrente}, \citenamefont {Maude}, \citenamefont
  {Ballottin}, \citenamefont {Mitioglu}, \citenamefont {Christianen},
  \citenamefont {Kung}, \citenamefont {Dumcenco}, \citenamefont {Kis},\ and\
  \citenamefont {Plochocka}}]{baranowski:2017}%
  \BibitemOpen
  \bibfield  {author} {\bibinfo {author} {\bibfnamefont {M.}~\bibnamefont
  {Baranowski}}, \bibinfo {author} {\bibfnamefont {A.}~\bibnamefont
  {Surrente}}, \bibinfo {author} {\bibfnamefont {D.~K.}\ \bibnamefont {Maude}},
  \bibinfo {author} {\bibfnamefont {M.}~\bibnamefont {Ballottin}}, \bibinfo
  {author} {\bibfnamefont {A.~A.}\ \bibnamefont {Mitioglu}}, \bibinfo {author}
  {\bibfnamefont {P.~C.~M.}\ \bibnamefont {Christianen}}, \bibinfo {author}
  {\bibfnamefont {Y.~C.}\ \bibnamefont {Kung}}, \bibinfo {author}
  {\bibfnamefont {D.}~\bibnamefont {Dumcenco}}, \bibinfo {author}
  {\bibfnamefont {A.}~\bibnamefont {Kis}},\ and\ \bibinfo {author}
  {\bibfnamefont {P.}~\bibnamefont {Plochocka}},\ }\bibfield  {title} {\bibinfo
  {title} {Dark excitons and the elusive valley polarization in transition
  metal dichalcogenides},\ }\href
  {https://doi.org/https://doi.org/10.1088/2053-1583/aa58a0} {\bibfield
  {journal} {\bibinfo  {journal} {2D Mater.}\ }\textbf {\bibinfo {volume}
  {4}},\ \bibinfo {pages} {025016} (\bibinfo {year} {2017})}\BibitemShut
  {NoStop}%
\bibitem [{\citenamefont {Zhang}\ \emph {et~al.}(2018)\citenamefont {Zhang},
  \citenamefont {Fu}, \citenamefont {Dias},\ and\ \citenamefont
  {Qu}}]{Zhang.2018}%
  \BibitemOpen
  \bibfield  {author} {\bibinfo {author} {\bibfnamefont {M.}~\bibnamefont
  {Zhang}}, \bibinfo {author} {\bibfnamefont {J.}~\bibnamefont {Fu}}, \bibinfo
  {author} {\bibfnamefont {A.~C.}\ \bibnamefont {Dias}},\ and\ \bibinfo
  {author} {\bibfnamefont {F.}~\bibnamefont {Qu}},\ }\bibfield  {title}
  {\bibinfo {title} {Optically dark excitonic states mediated exciton and
  biexciton valley dynamics in monolayer {WSe$_2$}},\ }\href
  {https://doi.org/10.1088/1361-648X/aac61a} {\bibfield  {journal} {\bibinfo
  {journal} {J. Phys. Condens. Matter}\ }\textbf {\bibinfo {volume} {30}},\
  \bibinfo {pages} {265502} (\bibinfo {year} {2018})}\BibitemShut {NoStop}%
\bibitem [{\citenamefont {Wang}\ \emph {et~al.}(2024)\citenamefont {Wang},
  \citenamefont {Chen}, \citenamefont {Niu}, \citenamefont {Lou},\ and\
  \citenamefont {Chang}}]{2024.Wang}%
  \BibitemOpen
  \bibfield  {author} {\bibinfo {author} {\bibfnamefont {D.}~\bibnamefont
  {Wang}}, \bibinfo {author} {\bibfnamefont {Y.}~\bibnamefont {Chen}}, \bibinfo
  {author} {\bibfnamefont {Z.-C.}\ \bibnamefont {Niu}}, \bibinfo {author}
  {\bibfnamefont {W.-K.}\ \bibnamefont {Lou}},\ and\ \bibinfo {author}
  {\bibfnamefont {K.}~\bibnamefont {Chang}},\ }\bibfield  {title} {\bibinfo
  {title} {Exciton bose--einstein condensation in transition metal
  dichalcogenide monolayer under in-plane magnetic fields},\ }\href
  {https://doi.org/10.1088/0256-307x/41/8/087101} {\bibfield  {journal}
  {\bibinfo  {journal} {Chin. Phys. Lett.}\ }\textbf {\bibinfo {volume} {41}},\
  \bibinfo {pages} {087101} (\bibinfo {year} {2024})}\BibitemShut {NoStop}%
\bibitem [{\citenamefont {Chen}\ \emph {et~al.}(2026)\citenamefont {Chen},
  \citenamefont {Lou}, \citenamefont {Cai}, \citenamefont {Han},\ and\
  \citenamefont {Chang}}]{2026.Chen}%
  \BibitemOpen
  \bibfield  {author} {\bibinfo {author} {\bibfnamefont {Y.}~\bibnamefont
  {Chen}}, \bibinfo {author} {\bibfnamefont {W.-K.}\ \bibnamefont {Lou}},
  \bibinfo {author} {\bibfnamefont {Y.}~\bibnamefont {Cai}}, \bibinfo {author}
  {\bibfnamefont {Y.}~\bibnamefont {Han}},\ and\ \bibinfo {author}
  {\bibfnamefont {K.}~\bibnamefont {Chang}},\ }\bibfield  {title} {\bibinfo
  {title} {Universal dark-selective control in stationary bright-dark exciton
  condensates},\ }\href {https://doi.org/10.1103/78zs-9f9w} {\bibfield
  {journal} {\bibinfo  {journal} {Phys. Rev. B}\ }\textbf {\bibinfo {volume}
  {114}},\ \bibinfo {pages} {125303} (\bibinfo {year} {2026})}\BibitemShut
  {NoStop}%
\bibitem [{\citenamefont {Chen}\ \emph {et~al.}(2025)\citenamefont {Chen},
  \citenamefont {Lou},\ and\ \citenamefont {Chang}}]{2025.Chen}%
  \BibitemOpen
  \bibfield  {author} {\bibinfo {author} {\bibfnamefont {Y.}~\bibnamefont
  {Chen}}, \bibinfo {author} {\bibfnamefont {W.-K.}\ \bibnamefont {Lou}},\ and\
  \bibinfo {author} {\bibfnamefont {K.}~\bibnamefont {Chang}},\ }\bibfield
  {title} {\bibinfo {title} {Tunable roton-like exciton states via magnetic
  fields in two-dimensional layered systems},\ }\href
  {https://doi.org/10.1103/km2j-4qfp} {\bibfield  {journal} {\bibinfo
  {journal} {Phys. Rev. B}\ }\textbf {\bibinfo {volume} {112}},\ \bibinfo
  {pages} {195304} (\bibinfo {year} {2025})}\BibitemShut {NoStop}%
\end{thebibliography}
%

\end{document}